\documentclass[12pt]{article}

\usepackage{xr-hyper}
\usepackage{amssymb,amsmath,amsthm,amsfonts,eurosym,geometry,ulem,graphicx,caption,setspace,sectsty,comment,footmisc,natbib,pdflscape,array,hyperref,mathrsfs,mathtools,enumerate,enumitem,todonotes,bm,cleveref,scalerel,stackengine,booktabs,threeparttable,multirow,float,xcolor,soul,tcolorbox,makecell,subcaption}

\stackMath
\newcommand\What[1]{%
\savestack{\tmpbox}{\stretchto{%
  \scaleto{%
    \scalerel*[\widthof{\ensuremath{#1}}]{\kern-.6pt\bigwedge\kern-.6pt}%
    {\rule[-\textheight/2]{1ex}{\textheight}}
  }{\textheight}%
}{0.5ex}}%
\stackon[1pt]{#1}{\tmpbox}%
}
\let\footnotesize\normalsize

\usepackage[toc,page]{appendix}

\allowdisplaybreaks[1]

\newcounter{question}
\def\sym#1{\ifmmode^{#1}\else\(^{#1}\)\fi}

\newcommand{\eps}{\varepsilon}

\newcommand{\argmin}{\operatornamewithlimits{argmin}}
\newcommand{\argmax}{\operatornamewithlimits{argmax}}

\newtheorem{theorem}{Theorem}
\newtheorem{assumption}{Assumption}
\newtheorem{proposition}{Proposition}
\newtheorem{corollary}{Corollary}
\newtheorem{lemma}{Lemma}
\newtheorem{definition}{Definition}

\theoremstyle{definition}

\newlist{assumptionitems}{enumerate}{1}
\setlist[assumptionitems]{label=(\roman*), ref=\theassumption(\roman*), align=left, leftmargin=*}
\Crefname{assumption}{Assumption}{Assumptions}
\crefname{assumptionitemsi}{assumption}{assumptions}
\Crefname{equation}{Equation}{Equations}
\crefname{equation}{equation}{equations}

\newlist{lemmaitems}{enumerate}{1}
\setlist[lemmaitems]{label=(\roman*), ref=\thelemma(\roman*), align=left, leftmargin=*}
\Crefname{lemma}{Lemma}{Lemmas}
\crefname{lemmaitemsi}{lemma}{lemmas}

\newlist{propositionitems}{enumerate}{1}
\setlist[propositionitems]{label=(\roman*), ref=\theproposition(\roman*), align=left, leftmargin=*}
\Crefname{proposition}{Proposition}{Propositions}
\crefname{propositionitemsi}{proposition}{propositions}

\newlist{theoremitems}{enumerate}{1}
\setlist[theoremitems]{label=(\roman*), ref=\thetheorem(\roman*), align=left, leftmargin=*}
\Crefname{theorem}{Theorem}{Theorems}
\crefname{theoremitemsi}{theorem}{theorems}

\newlist{definitionitems}{enumerate}{1}
\setlist[definitionitems]{label=(\roman*), ref=\thedefinition(\roman*), align=left, leftmargin=*}
\Crefname{definition}{Definition}{Definitions}
\crefname{definitionitemsi}{definition}{definitions}

\theoremstyle{definition}

\newcolumntype{L}[1]{>{\raggedright\let\newline\\arraybackslash\hspace{0pt}}m{#1}}
\newcolumntype{C}[1]{>{\centering\let\newline\\arraybackslash\hspace{0pt}}m{#1}}
\newcolumntype{R}[1]{>{\raggedleft\let\newline\\arraybackslash\hspace{0pt}}m{#1}}

\newcommand{\continuation}{??}

\hypersetup{colorlinks=true,linkcolor=black,citecolor=blue,urlcolor=blue}

\newcommand{\blueref}[1]{\hyperref[#1]{\textcolor{blue}{\ref*{#1}}}}

\begin{document}

\begin{titlepage}
\title{Regularized Demand Inversion with Sampling Zeros}
\author{%
  Ertian Chen\\[3pt]
  \normalsize School of Economics and Paula and Gregory Chow Institute for Studies in Economics\\
  \normalsize Xiamen University\\
  \normalsize Institute for Fiscal Studies\\[14pt]
  Lars Nesheim\thanks{Corresponding author: \href{mailto:l.nesheim@ucl.ac.uk}{l.nesheim@ucl.ac.uk}.}\\[3pt]
  \normalsize Department of Economics, University College London\\
  \normalsize Centre for Microdata Methods and Practice\\
  \normalsize Institute for Fiscal Studies}
\date{December 30, 2026}
\maketitle

\vspace{-1cm}

\begin{abstract}
\normalsize\onehalfspacing
\noindent Demand estimation often requires inversion of a demand system to recover unobserved product-specific demand shocks. Zero observed market shares make standard inversion undefined. We propose regularized demand inversion, which subtracts a quadratic demand shock penalty from the multinomial log-likelihood. The regularized inverse exists even with sampling zeros and is computationally fast. We establish finite-sample recovery bounds that guide the choice of the regularization parameter. We show that the resulting generalized method of moments (GMM) estimator is first-order asymptotically equivalent to the feasible observed-share GMM estimator defined when observed shares are strictly positive. Monte Carlo simulations show that the estimator performs well even when most observed market shares are zero. In the London beer market, accounting for sampling zeros increases the magnitude of the estimated mean own-price elasticity from 1.28 to 3.28.



\bigskip
\end{abstract}
\thispagestyle{plain}
\end{titlepage}
\setcounter{page}{2}

\newpage
\onehalfspacing
\clearpage
\section{Introduction}\label{sec:intro}

Sampling zeros arise when products with positive population market shares have zero shares in finite samples. Such sampling zeros are prevalent in granular demand datasets including large-scale consumer scanner panels, online retail samples, and automobile registration databases \citep[see, e.g.,][]{quan2018product,d2019automobile,li2023compatibility}. Even in very large samples, zeros arise because often there are many products and purchases are spread thinly across many products.

When zeros are present, conventional discrete-choice demand estimation methods with product-specific unobserved demand shocks fail. Following \citet{berry1994} and \citet*[hereafter BLP]{berry1995automobile}, these methods substitute observed market shares into demand systems, invert to recover demand shocks, and then use the recovered shocks in GMM moment conditions to estimate structural parameters. Sampling zeros make the usual inversion undefined, leaving an important gap in the BLP framework.

We address this gap with regularized demand inversion (RDI). RDI replaces demand system inversion with regularized maximum likelihood estimation, maximizing a multinomial log likelihood regularized by a quadratic penalty. When observed shares are strictly positive, maximizing the unpenalized multinomial log-likelihood while holding structural parameters fixed is equivalent to BLP inversion. When some shares are zero, the multinomial log-likelihood remains well-defined, but does not have a finite maximizer. Subtracting the quadratic penalty ensures that the regularized maximization problem has a finite solution for every observed share vector, including those with zeros. Importantly, the regularization acts on the latent demand shocks not on the observed shares, imposing structure on the economic primitives of the demand model not on endogenous equilibrium market shares. Because the shocks enter a joint demand system, the resulting shrinkage applied to each product's demand shock reflects substitution patterns as well as observed market shares.

To analyze the RDI procedure, we first establish finite-sample existence, uniqueness, and recovery results. In the simplest cases, the RDI objective function has a unique maximizer, for example when model-implied market shares are log-concave in the demand shocks, as in simple logit or random-coefficient logit or nested logit with normal or bounded log-concave tastes. More generally, the RDI objective function need not have a unique maximizer. Nonetheless, in the general case, under share and likelihood regularity conditions, we bound the mean squared distance between every regularized maximizer and the BLP inverse evaluated at population shares. The bound is uniform over product characteristics and structural parameters. The bound gives a rate-balancing choice of the regularization parameter. It balances the effect of shrinkage against the risk of large recovery errors when some observed shares are very small or zero.

We then show that asymptotically, when within-market sample sizes grow sufficiently quickly relative to the numbers of products and markets, the regularized inverse is unique with probability approaching one and the regularized shocks converge uniformly to the inverse evaluated at population shares. Under the identification and limit-theory conditions for feasible BLP GMM, the RDI-based estimator is consistent and first-order asymptotically equivalent to that benchmark, and therefore has the same asymptotic normal distribution.

Computationally, implementation of the RDI estimator is simple. The inversion step can be implemented by maximizing a penalized multinomial log-likelihood within a GMM routine. The objective function is well-behaved under standard regularity conditions and standard optimization routines can be used to recover the regularized inverse.

To demonstrate the performance of our estimator, we apply the method to Monte Carlo simulations based on \citet*[hereafter GLS]{gls2023}. We consider several cases including those with exogenous and endogenous product characteristics and four different demand-shock distributions: Gaussian, Student-\(t\), contaminated normal, and bimodal. We also consider design configurations with extremely many sampling zeros. The designs test how well RDI performs under a range of settings including those that are far from the Gaussian benchmark. We find that RDI substantially reduces parameter mean squared error relative to GLS in the designs with the highest fraction of sampling zeros. The preferred regularization scale varies across designs with stronger regularization especially helpful in sparse endogenous designs. Increasing the number of markets improves parameter estimates but has little effect on the accuracy of individual demand shocks when within-market sample sizes remain fixed.

Finally, we apply RDI to data from the 2015--2019 London beer market using Worldpanel by Numerator's Take Home Purchase Panel. In this sample, on average across weekly markets, 66.8\% of products have observed zero shares. We estimate a random-coefficients nested logit model similar to that of \citet{miller2017understanding}. RDI gives a mean own-price elasticity of $-3.25$, compared with $-1.28$ after dropping zero cells, $-1.31$ with Laplace smoothing, and $-0.98$ with \citet{gls2023}. These differences show that treatment of sampling zeros has quantitatively important implications. The RDI elasticities are closer in magnitude to related beer-market studies and are more consistent with theoretical expectations. We use the RDI estimates to compare two policies. A revenue-neutral shift in duty toward stronger beers raises consumer surplus and lowers average beer strength. Pure alcohol purchases increase by 12\%. In contrast, a minimum price of 65 pence per unit of alcohol reduces pure alcohol purchases by 53\%. Households buy fewer and smaller packs, even as the average strength of the beer they buy rises.

\subsection{Related Literature} \label{sec:related}

The literature has used several approaches to address sampling zeros. \citet{d2019automobile} add a small constant to observed shares while \citet{li2023compatibility} constructs an empirical Bayes prior on population shares using information from similar markets. \citet{lieber2025demand} consider probabilistic bounds on population shares and \citet{gls2023} use share restrictions to construct bounds on demand shocks and form moment inequalities. \citet{allen2026exogeneity} shows that known bounds on population shares can restore partial identification in finite-consumer markets. \citet{adam2024machine} restrict estimation to positive-share observations and use selection-corrected GMM while \citet{hu2026three} combines a micro-data likelihood with least absolute deviations estimation to accommodate sampling zeros. RDI instead obtains finite point estimates of demand shocks by maximizing a penalized multinomial likelihood. Further, our analysis characterizes the recovery error and the effect of regularization on subsequent GMM estimation. In our application, following \citet{gls2023} and \citet{hortaccsu2023demand}, we include Laplace-smoothed BLP as a benchmark estimator.

A related group of approaches places restrictions on latent demand shocks. \citet{quan2018product} model local demand shocks as random effects and invert aggregate demand to recover national demand shocks. \citet{hortaccsu2023demand} impose distributional assumptions on demand and pricing shocks. Other approaches use sparsity \citep{lushimizu2025}, control functions \citep{stourm2025estimating}, or additive fixed effects \citep{dubois2020well,o2024optimal}. Like these approaches, RDI imposes structure on latent demand shocks. In contrast to these approaches, we use regularization to facilitate recovery of product-market-specific demand shocks in the presence of sampling zeros without requiring a parametric distribution or a particular sparsity or fixed-effects structure for these shocks.

Our procedure also relates to regularized likelihood and shrinkage methods. \citet{albert1984existence} study the existence of maximum likelihood estimates in logistic regression, while \citet{kingzeng2001} study rare-event bias. Penalized likelihood methods have been developed to reduce bias and address separation in logistic regression \citep{firth1993,heinze2002solution,kosmidis2021jeffreys}. The quadratic penalty in RDI can be interpreted as a Gaussian prior on latent demand shocks. This interpretation connects the procedure to prior-based methods for unobserved heterogeneity in panel models \citep{arellano2009robust,yan2026robust,beyhum2026approximate}. Our contribution is to analyze regularized demand inversion and its implications for structural GMM estimation.

Our paper complements the literature on BLP asymptotics. \citet{berry2004limit} study estimation with many products, \citet{armstrong2016large} studies instrument strength with many products and markets, and \citet{freyberger2015} allows sampling error in observed shares and simulation error in model-implied shares. We establish conditions under which regularization preserves the first-order distribution of feasible sample-share BLP GMM.

Finally, there is a literature developing models for empirical settings with population zero shares. These settings are beyond the scope of this paper. Models allowing the population shares to be zero include corner-solution models \citep{lewbel2019sparse}, models with alternative utility-shock distributions \citep{bp2007,lima2024} and consideration set models \citep{dhj2021}. Instead, we assume that the population shares are strictly positive and study zeros generated by finite sampling.

\noindent \textbf{Outline:} \Cref{sec:model} presents RDI and its single-market properties. \Cref{sec:large_sample} gives the GMM results. \Cref{sec:montecarlo,sec:application} present the simulations and beer application. \Cref{sec:conclusion} concludes. Appendix~\ref{sec:proofs} contains the proofs. Online Appendix~B gives results for specific logit models.

\noindent \textbf{Notation:} We use $\Delta^J = \left\{s \in \mathbb{R}_+^{J+1}: \sum_{j=0}^J s_j =1 \right\}$ to denote the $J$-dimensional unit simplex and use $\operatorname{int}(\Delta^J)$ to denote its relative interior. For a vector $v\in\mathbb{R}^K$, we write $\|v\|_2$ for its Euclidean norm and $\|v\|_\infty$ for its maximum absolute value. For a matrix $A\in\mathbb{R}^{K\times L}$, we write $\|A\|_2$ for its spectral norm and $\|A\|_\infty$ for its induced maximum-row-sum norm. We write $[A]_{j\cdot}$ for its $j$th row. For a scalar-valued function $f$, we write $\partial_\xi f$ for its gradient and $\partial_{\xi\xi'}^2f$ for its Hessian. For a vector-valued function $f$, $\partial_\xi f$ denotes its Jacobian. We use $A^{\mathsf T}$ for the transpose of a vector or matrix $A$. For a function of one scalar variable, primes denote ordinary derivatives with respect to the displayed argument. Primed comparison points, such as $s'$ and $\xi'$, denote distinct points rather than derivatives.

\section{Framework}\label{sec:model}

This section introduces regularized demand inversion for the canonical discrete-choice demand models of \citet{berry1995automobile}. We establish finite- and large-sample properties of the regularized inverse.

\subsection{Regularized Demand Inversion}

We consider a market with $J\geq2$ inside products indexed by $j \in \mathcal{J}_+ := \{1, \ldots, J\}$ and an outside option indexed by $j=0$.\footnote{All results hold for $J=1$ if $\log J$ is replaced by $\log(J\vee 2)$ and $0<\kappa\leq\frac{\min\{c,c_0\}}{16}$ in \Cref{thm:finite_sample_regularized_inverse_recovery}.} The choice set is $\mathcal{J} = \mathcal{J}_+ \cup \{0\}$. Each inside product $j$ is characterized by a vector $x_j \in \mathcal{X} \subseteq \mathbb{R}^K$ of observed product characteristics and an unobserved product characteristic $\xi_j \in \mathbb{R}$. Write $x=(x_1,\ldots,x_J)$, $\xi=(\xi_1,\ldots,\xi_J)$ and let $\theta\in\Theta\subset\mathbb R^d$ denote the structural parameters. We require uniformity in $x$ only over a specified closed set of admissible product configurations $\mathcal X_J\subseteq\mathcal X^J$. By default, $\mathcal X_J=\mathcal X^J$. Online Appendix~B restricts this set for lognormal tastes.

We first impose conditions on the market share function.

\begin{assumption}[Share-function regularity]\label{ass:market_shares}
Population market shares are given by the function $\sigma: \mathcal{X}^J \times \mathbb{R}^J \times \Theta \to \operatorname{int}(\Delta^J)$. The function $\sigma$ is three times continuously differentiable in $\xi$ and twice continuously differentiable jointly in $(x,\xi,\theta)$.
\end{assumption}
This assumption formalizes the idea that we restrict our analysis to settings with strictly positive population market shares and imposes higher-order differentiability conditions.

We next impose conditions adapted from \citet{berrygandhihaile2013connected}.  For $k\in\mathcal J_+$ and $j\in\mathcal J\setminus\{k\}$, say that product $k$ is a strict substitute for product $j$ at $(x,\xi,\theta)$ when $\frac{\partial\sigma_j(x,\xi;\theta)}{\partial\xi_k}<0$.

\begin{assumption}[Connected substitutes]\label{ass:connected_substitutes}
For every $(x,\theta)$ and $\xi\in\mathbb R^J$:
\begin{enumerate}[label=(\roman*)]
 \item $\frac{\partial\sigma_j(x,\xi;\theta)}{\partial\xi_k}\leq0$ for every $k\in\mathcal J_+$ and $j\in\mathcal J\setminus\{k\}$;
 \item for every nonempty $\mathcal K\subseteq\mathcal J_+$, there are $k\in\mathcal K$ and $j\in\mathcal J\setminus\mathcal K$ such that $\frac{\partial\sigma_j(x,\xi;\theta)}{\partial\xi_k}<0$.
\end{enumerate}
\end{assumption}

Part (i) is weak substitution.  Part (ii) is the differentiable connected strict-substitution condition (Assumption~$3^*$ of \citet{berrygandhihaile2013connected}).  Given differentiability and weak substitution, it is equivalent to nonsingularity of the inside-share Jacobian and is only slightly stronger than their qualitative connected-substitution condition.

\begin{assumption}[Share-function surjectivity]
\label{ass:market_share_surjectivity}
For every $(x,\theta)\in\mathcal X^J\times\Theta$,
\[
 \left\{\sigma(x,\xi;\theta):\xi\in\mathbb R^J\right\}
 =\operatorname{int}(\Delta^J).
\]
\end{assumption}

Under \Cref{ass:connected_substitutes}, Theorems~1--2 and Corollary~1 of \citet{berrygandhihaile2013connected} imply that the inside-share map is injective and its Jacobian is nonsingular. Together with \Cref{ass:market_share_surjectivity}, this gives a unique inverse for every $(x,\theta,s)\in\mathcal X^J\times\Theta\times\operatorname{int}(\Delta^J)$. We denote it by $\xi^{\mathrm{BLP}}(x,\theta,s)\in\mathbb R^J$, with $j$th component $\xi_j^{\mathrm{BLP}}(x,\theta,s)$, so that
\[
 \sigma(x,\xi^{\mathrm{BLP}}(x,\theta,s);\theta)=s.
\]

We start by noting that demand inversion can be interpreted as a maximum-likelihood problem. The log-likelihood of a market share vector $s$ is
\begin{equation}
    L_{s}(x,\xi;\theta):=\sum_{j\in\mathcal J} s_j\log\sigma_j(x,\xi;\theta). \label{eq:normalized_likelihood}
\end{equation}
Moreover, $\xi^{\mathrm{BLP}}(x,\theta,s)$ maximizes \eqref{eq:normalized_likelihood} over $\xi\in\mathbb R^J$ for every $s\in\operatorname{int}(\Delta^J)$.

We observe \(N\) independent consumer choices, each with choice probabilities given by the true market shares \(s^0\in\operatorname{int}(\Delta^J)\). Let $Q = (Q_0, \ldots, Q_J)$ denote the vector of counts of consumers choosing each product, with $\sum_{j\in\mathcal J} Q_j = N$. It follows that
\[
 Q\sim\operatorname{Multinomial}\!\left(N; s^0 \right).
\]
The observed market shares are $\hat{s}_j = \frac{Q_j}{N}$ for $j \in \mathcal{J}$.

When some observed market shares are zero, the log-likelihood does not have a finite maximizer. To resolve this problem, we introduce a regularization term that penalizes large values of the unobserved product characteristics $\xi$. Let $\lambda_{N,J}>0$ be a deterministic regularization parameter that may depend on $N$ and $J$.  Define the regularized criterion by
\begin{equation}
 L_s^{\mathrm R}(x,\xi;\theta,\lambda_{N,J})
   :=L_s(x,\xi;\theta)-\frac{\lambda_{N,J}}{2}\|\xi\|_2^2.
   \label{eq:regularized_likelihood}
\end{equation}
The regularization term ``shrinks'' $\xi$ toward zero and as a result, as we show below, the regularized criterion has at least one finite maximizer.\footnote{For $s=\hat s$, the regularized inverse can be interpreted as the posterior mode of $\xi$ under independent Gaussian priors $\xi_j\sim\mathcal N(0,\tau^2)$, where $\tau^2=1/(N\lambda_{N,J})$.} Larger values of $\lambda_{N,J}$ impose stronger regularization. When some shares are zero, there can be multiple maximizers but we provide bounds on the finite-sample distance between any maximizer and the BLP inverse evaluated at the true shares. Furthermore, we show that, asymptotically, the regularized inverse converges to the BLP inverse. For this asymptotic result we let $\lambda_{N,J}\to0$.

Because the argmax of the regularized criterion may not be a singleton when some sample counts are zero, we define the regularized demand inverse as follows:
\begin{definition}[Regularized demand inverse]\label{def:regularized_inverse}
The regularized demand inverse is a fixed measurable selection $\xi_N^{\mathrm R}(x,\theta,s) \in \mathcal A_N(x,\theta,s)$, where
\[
 \mathcal A_N(x,\theta,s)
 = \argmax_{\xi\in\mathbb R^J}
 L_s^{\mathrm R}(x,\xi;\theta,\lambda_{N,J}).
\]
That is, $\xi_N^{\mathrm R}$ is a Borel measurable map from $\mathcal{X}^J \times \Theta \times \Delta^J$ to $\mathbb{R}^J$ such that, for every $(x,\theta,s)$, $\xi_N^{\mathrm R}(x,\theta,s)\in\mathcal A_N(x,\theta,s)$. Write $\xi_{j,N}^{\mathrm R}(x,\theta,s)$ for its $j$th component.
\end{definition}

\subsection{Pointwise Existence and Uniqueness}

\begin{proposition}[Existence and positive-share uniqueness]
\label{prop:regularized_inverse_well_defined}
Suppose Assumptions~\ref{ass:market_shares}--\ref{ass:market_share_surjectivity} hold.
\begin{enumerate}[label=(\roman*)]
 \item For every $s\in\Delta^J$ and $\lambda_{N,J}>0$, $\mathcal A_N(x,\theta,s)$ is nonempty and compact.
 \item Fix $(x,\theta)$ and $s\in\operatorname{int}(\Delta^J)$.  There is $\bar\lambda(x,\theta,s)>0$ such that the regularized inverse is unique whenever $\lambda_{N,J}<\bar\lambda(x,\theta,s)$. If $\theta\in\operatorname{int}(\Theta)$, the regularized inverse is locally continuously differentiable in $\theta$.
\end{enumerate}
\end{proposition}

Proposition~\ref{prop:regularized_inverse_well_defined} is pointwise in $(x,\theta,s)$. Because the objective is jointly continuous and its quadratic penalty makes its upper level sets compact, the measurable maximum theorem and a standard measurable-selection result ensure that the selection in \Cref{def:regularized_inverse} exists. The results below hold for every element of the argmax correspondence, so they do not depend on the selection rule.

\subsection{Recovery of the Demand Shocks}

Theorem 1 and Corollary 1 below are established under uniform regularity conditions on the demand inverse and the likelihood. These conditions must hold uniformly over the product characteristics and structural parameters and may therefore implicitly restrict the spaces \(\mathcal X\) and \(\Theta\). We impose the following compactness assumption to facilitate verification of these conditions for the logit models considered in Online Appendix~B and to establish the GMM results in Section 3.

\begin{assumption}\label{ass:compact_parameter_spaces}
The sets $\mathcal X$ and $\Theta$ are compact.
\end{assumption}

Next we state the uniformity conditions. For constants $0<c<C<\infty$ and $c_0>0$ with $c+c_0\leq1$, define
\[
 \mathcal S_J:=\left\{s\in\Delta^J:
 \frac cJ\leq s_j\leq\frac CJ\ \forall j \in \mathcal J_+,\quad s_0\geq c_0\right\}
\]
and
\[
 \mathcal S_J^+:=\left\{s\in\Delta^J:
 \frac c{2J}\leq s_j\leq\frac{2C}J\ \forall j \in \mathcal J_+,\quad
 s_0\geq\frac{c_0}{2}\right\}.
\]

\begin{assumption}[Uniform inverse and likelihood regularity]
\label{ass:uniform_inverse_regularity}
Let the negative Hessian be $H_s(x,\xi;\theta):=-\partial_{\xi\xi'}^2L_s(x,\xi;\theta)$. There are constants $C_\star\geq1$ and $0<r_0<\frac{1}{4C_\star^2}$ such that the following conditions hold uniformly over $x\in\mathcal X_J$, $s\in\mathcal S_J^+$, and $\theta\in\Theta$.
\begin{assumptionitems}
 \item\label{ass:uniform_inverse_regularity:envelope} $\|\xi^{\mathrm{BLP}}(x,\theta,s)\|_\infty \leq C_\star\log J$;
 \item\label{ass:uniform_inverse_regularity:information} $\|H_s(x,\xi^{\mathrm{BLP}}(x,\theta,s);\theta)^{-1}\|_\infty \leq C_\star J$ and, whenever $\xi,\xi'$ are within sup-norm distance $r_0$ of this inverse,
 \[
 \|H_s(x,\xi;\theta)-H_s(x,\xi';\theta)\|_\infty
 \leq \frac{C_\star}{J}\|\xi-\xi'\|_\infty;
 \]
 \item\label{ass:uniform_inverse_regularity:separation} the regularized likelihood satisfies
 \[
 \inf_{x,\,s,\,\theta}\left[
 \sup_{\|\xi-\xi^{\mathrm{BLP}}(x,\theta,s)\|_\infty<r_0}
 L_s^{\mathrm R}(x,\xi;\theta,\lambda_{N,J}) -\sup_{\|\xi-\xi^{\mathrm{BLP}}(x,\theta,s)\|_\infty\geq r_0} L_s^{\mathrm R}(x,\xi;\theta,\lambda_{N,J})
 \right]>0.
 \]
\end{assumptionitems}
\end{assumption}

\Cref{ass:uniform_inverse_regularity:envelope} bounds the BLP inverse. \Cref{ass:uniform_inverse_regularity:information} controls local curvature. Together with Assumptions~\ref{ass:market_shares}--\ref{ass:market_share_surjectivity}, it implies the log-share derivative bounds in \Cref{lem:log_share_scores}. At the chosen regularization parameter, \Cref{ass:uniform_inverse_regularity:separation} places every global maximizer in this neighborhood. Online Appendix~B verifies these conditions for simple logit, random-coefficients logit, and random-coefficients nested logit.

The constants $C_\star$ and $r_0$ are common across $(N,J)$ along the sequences considered below. The gap in \Cref{ass:uniform_inverse_regularity:separation} must be positive for each $(N,J)$ but may tend to zero. Even without compactness, the bounds must hold uniformly over $\mathcal X_J\times\Theta$. For example, in simple logit, \Cref{ass:uniform_inverse_regularity:envelope} requires uniformly bounded $x_j^{\mathsf T}\beta$ for fixed $J$. Pointwise recovery for fixed $x$ allows the constants to depend on that configuration.

The following restriction on the penalty helps verify \Cref{ass:uniform_inverse_regularity:separation}.
\begin{assumption}\label{ass:finite_sample_tuning}
The regularization parameter satisfies $ \lambda_{N,J}\leq\frac{r_0}{4C_\star^2 J(1+\log J)}. $
\end{assumption}

When each share $\sigma_j$, including the outside share $\sigma_0$, is log-concave in $\xi$, the regularized likelihood is strictly concave and has a unique global maximizer. 
\begin{lemma}[Log-concavity and global separation]\label{lem:log_concavity_global_separation}
Suppose Assumptions~\ref{ass:market_shares}--\ref{ass:market_share_surjectivity} hold and $\xi\mapsto\log\sigma_j(x,\xi;\theta)$ is concave for every $j\in\mathcal J$. Then $L_s^{\mathrm R}$ has a unique global maximizer for every $s\in\Delta^J$ and $\lambda_{N,J}>0$. If, in addition, Assumptions~\ref{ass:uniform_inverse_regularity:envelope}--\ref{ass:uniform_inverse_regularity:information} and \ref{ass:finite_sample_tuning} hold, then Assumption~\ref{ass:uniform_inverse_regularity:separation} also holds.
\end{lemma}
Log-concavity holds for simple logit and for the random-coefficients logit and nested-logit models with log-concave taste densities. However, log-concavity is not necessary for global separation. Online Appendix~B establishes \Cref{ass:uniform_inverse_regularity:separation} for lognormal tastes and finite mixtures under the conditions of Proposition~3. More generally, we have the following result. 

\begin{theorem}[Uniform finite-sample recovery]
\label{thm:finite_sample_regularized_inverse_recovery}
Suppose Assumptions~\ref{ass:market_shares}--\ref{ass:market_share_surjectivity} and \ref{ass:uniform_inverse_regularity} hold. For any $0<\kappa\leq\frac{\min\{c,2c_0\}}{16}$, there is a constant $C_1>0$, depending only on $c,C,c_0,C_\star,r_0$, such that
\[
\begin{aligned}
&\sup_{s^0\in\mathcal S_J}
 \mathbb E\!\left[
 \sup_{x\in\mathcal X_J,\,\theta\in\Theta, \,\widetilde\xi\in\mathcal A_N(x,\theta,\hat s)}
 \frac{1}{C_1J}\|\widetilde\xi-
 \xi^{\mathrm{BLP}}(x,\theta,s^0)\|_2^2
 \;\middle|\;N,s^0\right]\\
&\quad\leq
 \frac JN+J^2\lambda_{N,J}^2\log^2 J
 +\log^2 J\min\!\left\{1,J\exp\!\left(-\frac{\kappa N}{J}\right)\right\}
 +\frac{1}{N\lambda_{N,J}}\exp\!\left(-\frac{\kappa N}{J}\right),
\end{aligned}
\]
where the expectation is taken with respect to $Q\sim\operatorname{Multinomial}(N;s^0)$.
\end{theorem}

The first term bounds the sampling error in the BLP inverse when $\hat s\in\mathcal S_J^+$. It has order $\frac JN$ because the loss averages squared errors across products. The second term bounds the squared effect of shrinking the demand shocks toward zero. The last two terms account for samples outside $\mathcal S_J^+$, including those with zero counts. The third uses the bound on the true inverse and the probability of such samples. The fourth bounds the size of the regularized inverse on these samples and increases as the penalty weakens. The constant $\kappa$ depends on the lower bounds on the true shares. Since $J\geq2$, every true share is at least $\frac{\min\{c,2c_0\}}{J}$.

Only the second and fourth terms in the bound depend on $\lambda_{N,J}$. Minimizing their sum over $\lambda_{N,J}>0$ gives the \emph{rate-balancing scale}:
\begin{equation}\label{eq:rate_balancing_scale}
 \lambda_{N,J}^{\star}
 =\left(\frac{\exp\!\left(-\frac{\kappa N}{J}\right)}{2NJ^2\log^2 J}\right)^{1/3}.
\end{equation}
At this scale, the fourth term in the bound equals twice the second. The bound applies when \Cref{ass:uniform_inverse_regularity:separation} holds at $\lambda_{N,J}^{\star}$ and the other conditions of \Cref{thm:finite_sample_regularized_inverse_recovery} hold. For fixed $\kappa>0$, if $\frac{J\log J}{N}\to0$, then $\frac NJ$ grows faster than $\log J$. The exponential factor ensures that $\lambda_{N,J}^{\star}$ eventually satisfies \Cref{ass:finite_sample_tuning} and the last three terms are $o(J/N)$. The bound is then of order $\frac JN$.

\section{Asymptotic Properties}\label{sec:large_sample}

We first study convergence of the regularized demand shocks within a single market as the number of sampled consumers, $N$, grows and the number of products, $J$, may also grow. We then consider an array of markets and establish consistency and first-order equivalence of the regularized GMM estimator with its feasible BLP counterpart.

\begin{assumption}[Asymptotic rates]\label{ass:inverse_consistency_rates}
Along the sequence $(N,J)$,
\[
 \frac{J\log J}{N}\to0,\qquad
 J\log J\,\lambda_{N,J}\to0.
\]
\end{assumption}

The first condition ensures the observed shares converge to the true shares uniformly across products within the market and implies that all observed shares are positive with probability approaching one. The second condition ensures that the regularization error vanishes. When the first condition holds, both the rate-balancing scale in \eqref{eq:rate_balancing_scale} and the choice $\lambda_{N,J}\asymp 1/N$ satisfy the second condition. The rate-balancing scale is asymptotically smaller.

\begin{corollary}[Uniform convergence]
\label{cor:regularized_inverse_rate}
Suppose Assumptions~\ref{ass:market_shares}--\ref{ass:market_share_surjectivity}, \ref{ass:uniform_inverse_regularity}, and \ref{ass:inverse_consistency_rates} hold. With probability approaching one, the regularized likelihood has a unique global maximizer in $\xi$ for every $(x,\theta)\in\mathcal X_J\times\Theta$. The resulting estimates converge to the BLP inverse evaluated at the true shares, with the following rate.
\[
 \sup_{x\in\mathcal X_J,\,\theta\in\Theta}
 \|\xi_N^{\mathrm R}(x,\theta,\hat s)-\xi^{\mathrm{BLP}}(x,\theta,s^0)\|_\infty
 =O_p\!\left(
 \sqrt{\frac{J\log J}{N}}+J\log J\lambda_{N,J}\right).
\]
Both conclusions hold uniformly over $s^0\in\mathcal S_J$.
\end{corollary}

We now allow the number of markets to grow. The conditions below ensure that the observed shares converge to the true shares uniformly across products and markets and specify how the regularization parameter may vary with market size.

There are $T$ markets. Market $t$ contains $J_t$ inside products, indexed by $\mathcal J_{t,+}:=\{1,\ldots,J_t\}$, and $N_t$ sampled consumers. The markets form a triangular array, with $J_t=J_{t,T}$ and $N_t=N_{t,T}$. We suppress the additional $T$ index throughout. Write $M_T:=\sum_{t=1}^T J_t$, $J_{\max,T}:=\max_{t\leq T}J_t$, and $N_{\min,T}:=\min_{t\leq T}N_t$. Let $s_t^0$ and $\hat s_t$ denote the true and observed share vectors, respectively. Let $z_{jt}$ denote the instrument vector and $\lambda_{N_t,J_t}>0$ the regularization parameter used in market $t$. Fix an open bounded convex neighborhood $\mathcal N_0$ of $\theta_0$ whose closure is contained in $\operatorname{int}(\Theta)$.

\begin{assumption}\label{ass:large_product_array}
The following conditions hold.
\begin{assumptionitems}
\item\label{ass:large_product_array:sampling} For each $t$, $x_t\in\mathcal X_{J_t}$ and $Q_t\mid s_t^0\sim\operatorname{Multinomial}(N_t,s_t^0)$.
\item\label{ass:large_product_array:instruments} For some $C_z<\infty$, $\sup_T\max_{t\leq T,\,j\in\mathcal J_{t,+}}\mathbb E\|z_{jt}\|_2\leq C_z$.
\item\label{ass:large_product_array:design_coverage} $ \Pr\!\left(s_t^0\in\mathcal S_{J_t}\text{ for every }t\leq T\right) \longrightarrow1 \ \text{as }T\to\infty. $
\item\label{ass:large_product_array:rate} $\frac{J_{\max,T}\log(TJ_{\max,T})}{N_{\min,T}}\to0$.
\end{assumptionitems}
\end{assumption}

\begin{assumption}\label{ass:large_sample_model}
For all sufficiently large $T$, Assumptions~\ref{ass:market_shares}--\ref{ass:uniform_inverse_regularity} hold in every market with constants $c_0,c,C,C_\star,r_0$ common to all markets.
\end{assumption}

\begin{assumption}\label{ass:regularization_sequence}
For some constant $0<C_\lambda<\infty$, one of the following holds uniformly over $t\leq T$ and $T$:
\begin{assumptionitems}
\item\label{ass:regularization_sequence:baseline} $0<\lambda_{N_t,J_t}\leq \frac{C_\lambda}{N_t}$;
\item\label{ass:regularization_sequence:balanced} $0<\lambda_{N_t,J_t}\leq C_\lambda\lambda^\star_{N_t,J_t}$, where \eqref{eq:rate_balancing_scale} uses a common $\kappa>0$. Alternatively, $\lambda_{N_t,J_t}=\frac{\bar N}{N_t}\lambda^\star_{\bar N,\bar J}$, where $\bar N$ and $\bar J$ are the market averages of $N_t$ and $J_t$.
\end{assumptionitems}
\end{assumption}

Let $ \mathcal E_T:=\{s_t^0\in\mathcal S_{J_t},\ \hat s_t\in\mathcal S_{J_t}^+ \text{ for every }t\leq T\}. $ By \Cref{lem:uniform_share_event}, $\Pr(\mathcal E_T)\to1$. Using the measurable selection in \Cref{def:regularized_inverse}, define the regularized moments for every sample as
\[
 G_T^{\mathrm R}(\theta)
 :=\frac1{M_T}\sum_{t=1}^T\sum_{j\in\mathcal J_{t,+}}
 z_{jt}\,\xi_{j,N_t}^{\mathrm R}(x_t,\theta,\hat s_t)
\]
and, given a positive-semidefinite weighting matrix $W_T$, choose $\widehat\theta_T^{\mathrm R}$ measurably from the set of minimizers whenever it is nonempty. Thus,
\begin{equation}\label{eq:regularized_gmm}
 \widehat\theta_T^{\mathrm R}\in\argmin_{\theta\in\Theta}
 G_T^{\mathrm R}(\theta)^{\mathsf T}W_TG_T^{\mathrm R}(\theta).
\end{equation}
On $\mathcal E_T$, we define the feasible BLP moment function
\[
 G_T^{\mathrm{BLP}}(\theta):=\frac1{M_T}\sum_{t=1}^T
 \sum_{j\in\mathcal J_{t,+}}z_{jt}
 \xi_j^{\mathrm{BLP}}(x_t,\theta,\hat s_t)
\]
and let $\widehat\theta_T^{\mathrm{BLP}}$ be a measurable minimizer of the corresponding criterion.

On $\mathcal E_T$, for sufficiently large $T$, the regularized maximizer is unique for every $t$ and $\theta$. Both inverses are then continuous in $\theta$, so compactness of $\Theta$ and the measurable maximum theorem ensure that both criteria admit measurable minimizers. For the asymptotic analysis, extend any undefined quantities arbitrarily and measurably to $\mathcal E_T^c$.

\begin{assumption}\label{ass:blp_an}
The following conditions hold.
\begin{assumptionitems}
\item\label{ass:blp_an:weights} $W_T\xrightarrow{p}W$ for a positive-definite matrix $W$.
\item\label{ass:blp_an:uniform_convergence} There is a deterministic continuous function $Q:\Theta\to\mathbb R$ such that
\[
 \sup_{\theta\in\Theta}
 \left|G_T^{\mathrm{BLP}}(\theta)^{\mathsf T}W_TG_T^{\mathrm{BLP}}(\theta)-Q(\theta)\right|=o_p(1).
\]
\item\label{ass:blp_an:identification} $Q(\theta)$ has a unique minimizer at $\theta_0$.
\item\label{ass:blp_an:jacobian} There is a deterministic continuous matrix-valued function $\Gamma$ on $\mathcal N_0$ such that
\[
 \sup_{\theta\in\mathcal N_0}
 \|\partial_\theta G_T^{\mathrm{BLP}}(\theta)-\Gamma(\theta)\|_2=o_p(1),
 \qquad \sqrt T\,G_T^{\mathrm{BLP}}(\theta_0)\xrightarrow{d}\mathcal N(0,\Omega).
\]
The matrix $\Omega$ is finite and positive semidefinite, and $\Gamma_0:=\Gamma(\theta_0)$ has full column rank.
\end{assumptionitems}
\end{assumption}

The moment and Jacobian conditions follow the framework of Theorem~3.2 of \citet{newey1994large}. Those conditions are used to establish the consistency and asymptotic normality of $\widehat\theta_T^{\mathrm{BLP}}$. The following theorems show that $\widehat\theta_T^{\mathrm R}$ is consistent and first-order asymptotically equivalent to $\widehat\theta_T^{\mathrm{BLP}}$.
\begin{theorem}[Consistency]\label{thm:regularized_gmm_consistency}
Suppose Assumptions~\ref{ass:large_product_array}--\ref{ass:regularization_sequence} and \ref{ass:blp_an:weights}--\ref{ass:blp_an:identification} hold. Then, $\widehat\theta_T^{\mathrm R}\xrightarrow{p}\theta_0$.
\end{theorem}

\begin{theorem}[First-order equivalence]\label{thm:regularized_gmm_normality}
Suppose Assumptions~\ref{ass:large_product_array}--\ref{ass:large_sample_model} and \ref{ass:blp_an} hold. Assume either
\begin{theoremitems}
\item\label{thm:regularized_gmm_normality:baseline} Assumption~\ref{ass:regularization_sequence:baseline} holds and $\sqrt T\,\frac{J_{\max,T}\log J_{\max,T}}{N_{\min,T}}\to0$; or
\item\label{thm:regularized_gmm_normality:balanced} Assumption~\ref{ass:regularization_sequence:balanced} holds.
\end{theoremitems}
Then
\[
 \sqrt T(\widehat\theta_T^{\mathrm R}-\widehat\theta_T^{\mathrm{BLP}})=o_p(1),
 \qquad
 \sqrt T(\widehat\theta_T^{\mathrm R}-\theta_0)
 \xrightarrow{d}\mathcal N(0,(\Gamma_0^{\mathsf T}W\Gamma_0)^{-1}
 \Gamma_0^{\mathsf T}W\Omega W\Gamma_0(\Gamma_0^{\mathsf T}W\Gamma_0)^{-1}).
\]
\end{theorem}

Under the rate-balancing scale, \Cref{ass:large_product_array:rate} suffices to make the regularization error negligible at the $\sqrt T$ rate.

\paragraph{Variance estimation.} For completeness, we describe the standard GMM sandwich variance estimator computed from the regularized moments and the BLP Jacobian evaluated at the fitted shares. Under the conditions for first-order equivalence, we show that this estimator is consistent when the corresponding feasible BLP estimator of the moment covariance $\Omega$ is consistent \citep[see, for example,][]{freyberger2015} and the additional conditions below hold.

The feasible BLP quantities below are defined on $\mathcal E_T$ and serve as theoretical benchmarks. The regularized shocks are computed from observed shares, while fitted shares are used to evaluate the BLP Jacobian.

Let $\widehat\xi_{jt}^{\mathrm R}:=\xi_{j,N_t}^{\mathrm R}(x_t,\widehat\theta_T^{\mathrm R},\hat s_t)$ and $\widehat\xi_{jt}^{\mathrm{BLP}}:=\xi_j^{\mathrm{BLP}}(x_t,\widehat\theta_T^{\mathrm{BLP}},\hat s_t)$. For $a\in\{\mathrm R,\mathrm{BLP}\}$, define
\[
 h_{t,T}^a:=\frac{T}{M_T}\sum_{j\in\mathcal J_{t,+}}z_{jt}\widehat\xi_{jt}^a,
 \qquad
 \widehat\Omega_T^a:=\frac1T\sum_{t=1}^T\sum_{u=1}^T k_{tu,T}h_{t,T}^a(h_{u,T}^a)^{\mathsf T},
\]
where $K_T=(k_{tu,T})$ is a weight matrix chosen to reflect within or cross-market dependence or to recenter the empirical moments. For example, $K_T=I_T$ clusters observations by market, and $K_T=I_T-\frac1T\mathbf1_T\mathbf1_T^{\mathsf T}$ also centers the market contributions, where $\mathbf1_T$ is a vector of ones.

Let $\widehat\xi_t^{\mathrm R}$ collect the regularized demand shocks in market $t$. The fitted shares $\widehat s_t^{\mathrm R}:=\sigma(x_t,\widehat\xi_t^{\mathrm R};\widehat\theta_T^{\mathrm R})$ are strictly positive, so $\xi^{\mathrm{BLP}}(x_t,\widehat\theta_T^{\mathrm R},\widehat s_t^{\mathrm R})=\widehat\xi_t^{\mathrm R}$ even when some observed shares are zero. Holding the fitted shares fixed, we differentiate the BLP inverse to estimate $\Gamma_0$:
\[
 \widehat\Gamma_T:=\frac1{M_T}\sum_{t=1}^T\sum_{j\in\mathcal J_{t,+}}
 z_{jt}\left[\partial_\theta\xi_j^{\mathrm{BLP}}(x_t,\widehat\theta_T^{\mathrm R},\widehat s_t^{\mathrm R})\right]^{\mathsf T}.
\]
Write $V_{\mathrm{BLP}}$ for the asymptotic variance in \Cref{thm:regularized_gmm_normality} and $\widehat V_T^{\mathrm R}$ for the matrix obtained by replacing $\Gamma_0$, $W$ and $\Omega$ by $\widehat\Gamma_T$, $W_T$ and $\widehat\Omega_T^{\mathrm R}$, respectively.

\begin{assumption}[Variance estimation]\label{ass:variance_estimation}
The following conditions hold.
\begin{assumptionitems}
\item\label{ass:variance_estimation:jacobian} For some $0<C_2<\infty$ and $r>0$, uniformly over markets, $x\in\mathcal X_J$, $s\in\mathcal S_J^+$ and $\theta\in\mathcal N_0$, $\max_{j\in\mathcal J_+}\|\partial_\theta\xi_j^{\mathrm{BLP}}(x,\theta,s)\|_2\leq C_2$. For every $s'\in\operatorname{int}(\Delta^J)$ such that $\|\xi^{\mathrm{BLP}}(x,\theta,s')-\xi^{\mathrm{BLP}}(x,\theta,s)\|_\infty\leq r$,
\[
 \max_{j\in\mathcal J_+}\|\partial_\theta\xi_j^{\mathrm{BLP}}(x,\theta,s')-\partial_\theta\xi_j^{\mathrm{BLP}}(x,\theta,s)\|_2
 \leq C_2\|\xi^{\mathrm{BLP}}(x,\theta,s')-\xi^{\mathrm{BLP}}(x,\theta,s)\|_\infty.
\]
\item\label{ass:variance_estimation:covariance} $K_T$ is symmetric and positive semidefinite, $\max_{t,u\leq T}|k_{tu,T}|=O_p(1)$, and $\widehat\Omega_T^{\mathrm{BLP}}\xrightarrow{p}\Omega$.
\end{assumptionitems}
\end{assumption}

On $\mathcal E_T$, \Cref{ass:variance_estimation:jacobian} ensures that the BLP Jacobians at the observed and fitted shares are close when the corresponding demand shocks are close. Lemma~12 in Online Appendix~B verifies this condition for three common logit models.  \Cref{ass:variance_estimation:covariance} requires a consistent estimator of $\Omega$ for feasible BLP \citep[see, for example,][]{freyberger2015}.

\begin{theorem}[Variance estimation]\label{thm:regularized_gmm_variance}
Suppose the conditions of \Cref{thm:regularized_gmm_normality} and \Cref{ass:variance_estimation:jacobian} hold. Then $\widehat\Gamma_T\xrightarrow{p}\Gamma_0$. If \Cref{ass:variance_estimation:covariance} also holds, then
\[
 \widehat\Omega_T^{\mathrm R}\xrightarrow{p}\Omega,
 \qquad \widehat V_T^{\mathrm R}\xrightarrow{p}V_{\mathrm{BLP}}.
\]
\end{theorem}
We estimate the variance of $\widehat\theta_T^{\mathrm R}$ by $\frac1T\widehat V_T^{\mathrm R}$.

\section{Monte Carlo Simulations}\label{sec:montecarlo}

This section evaluates regularized demand inversion (RDI) using Monte Carlo designs based on \citet{gls2023}. We compare RDI with the moment-inequality estimator of GLS in designs with exogenous and endogenous product characteristics. We conduct 500 replications for each design.

\subsection{Exogenous Demand Shocks}\label{sec:mc_exogenous_xi}

The first experiment follows Section~8.1 of GLS. Consumer $i$'s utility from product $j$ in market $t$ is
\[
u_{ijt}=\alpha_0+\beta_0x_{jt}+\sigma_{x,0}x_{jt}\nu_i+\xi_{jt}+\varepsilon_{ijt},\qquad j=1,\ldots,J,
\]
with outside utility $u_{i0t}=\varepsilon_{i0t}$, $\beta_0=1$, $\sigma_{x,0}=0.5$, $\nu_i\sim\mathcal N(0,1)$, Type-I extreme-value idiosyncratic shocks, and $x_{jt}=\frac{j}{10}+e_{jt}$, where $e_{jt}\sim\mathcal N(0,1)$ is independent of $\xi_{jt}$. We consider $\alpha_0 \in \{-9,-10,\ldots,-17\}$ to vary the average zero-cell fraction, and use $T\in\{50,100\}$ markets, $J=50$ products, and $N=10{,}000$ sampled consumers per market.

We consider four distributions for $\xi_{jt}$: Gaussian shocks, $\xi_{jt}\sim\mathcal N(0,1)$; Student-$t_5$ shocks; contaminated-normal shocks, $\xi_{jt}\sim0.9\mathcal N(0,1)+0.1\mathcal N(0,9)$; and bimodal shocks, $\xi_{jt}\sim0.5\mathcal N(-1,1)+0.5\mathcal N(1,1)$. In each replication, the observed count vector is drawn independently across markets from
\[
Q_t\sim\operatorname{Multinomial}(N;s^0_t).
\]

\paragraph{Estimators.} We compare GLS with the regularized GMM estimator in \eqref{eq:regularized_gmm}. We set $\lambda_{N,J}=\frac{1}{N\tau^2}$ and vary $\tau\in\{0.5,1,1.5,2,2.5\}$, labeled RDI-0.5 through RDI-2.5. A smaller $\tau$ shrinks the demand shocks more strongly toward zero. We also use the rate-balancing scale from \eqref{eq:rate_balancing_scale}, labeled Rate-Balancing, which gives
\begin{equation}\label{eq:mc_rate_balancing_tau}
 \tau=2^{1/6}\left(\frac{J\log J}{N}\right)^{1/3}\exp\!\left(\frac{\kappa N}{6J}\right).
\end{equation}
We set $\kappa=0.000625$, corresponding to $\min\{c,2c_0\}=0.01$ in \Cref{thm:finite_sample_regularized_inverse_recovery}. We use this calibration throughout the simulations and the application. With $J=50$ and $N=10{,}000$, it gives $\tau\approx0.309$.

RDI uses $z_{jt}=(1,x_{jt},x_{jt}^2-1,x_{jt}^3-3x_{jt})^{\mathsf T}$, whereas GLS uses hypercube instruments constructed from $x_{jt}$ with $\bar r_T=50$ \citep{gls2023}.

\paragraph{Results.} \Cref{fig:mc_exog_mse_all,fig:mc_exog_xi_mse_all} report mean squared error (MSE) for $\theta=(\alpha,\beta,\sigma_x)$ and for the recovered demand shocks, respectively. GLS appears only in \Cref{fig:mc_exog_mse_all} because it does not estimate the shocks. The horizontal axis shows the average zero-cell fraction at each $\alpha_0$.

\newcommand{\figurenote}[1]{\par\smallskip
  \begin{minipage}{\linewidth}\footnotesize\raggedright
  \textbf{Note.} #1\end{minipage}}
\newcommand{\mcplot}[5]{%
  \resizebox{!}{0.82\textheight}{%
    \begin{tikzpicture}[x=1bp,y=1bp]
      \begin{scope}
        \pgfseteorule\clip (0,0) rectangle (658,936)
          (0,920) rectangle (658,936)
          (0,705) rectangle (658,721)
          (0,490) rectangle (658,506)
          (0,275) rectangle (658,291);
        \node[anchor=south west,inner sep=0pt] at (0,0) {\includegraphics{figures/#1.pdf}};
      \end{scope}
      \foreach \pos/\markets in {#2/#4,#3/#5}{
        \foreach \base/\dist in {923/Gaussian,708/Student-$t_5$,493/Contaminated normal,278/Bimodal}{
          \node[anchor=base,inner sep=0pt,font=\sffamily\fontsize{14}{16}\selectfont]
            at (\pos,\base) {\dist, $T=\markets$};
        }
      }
    \end{tikzpicture}}}
\newcommand{\mcnote}[1]{\figurenote{#1Results are based on 500 replications per design. $T$ denotes the number of markets. RDI-$a$ sets $\tau=a$, and Rate-Balancing uses \eqref{eq:mc_rate_balancing_tau}.}}

\begin{figure}[p]
\centering
\mcplot{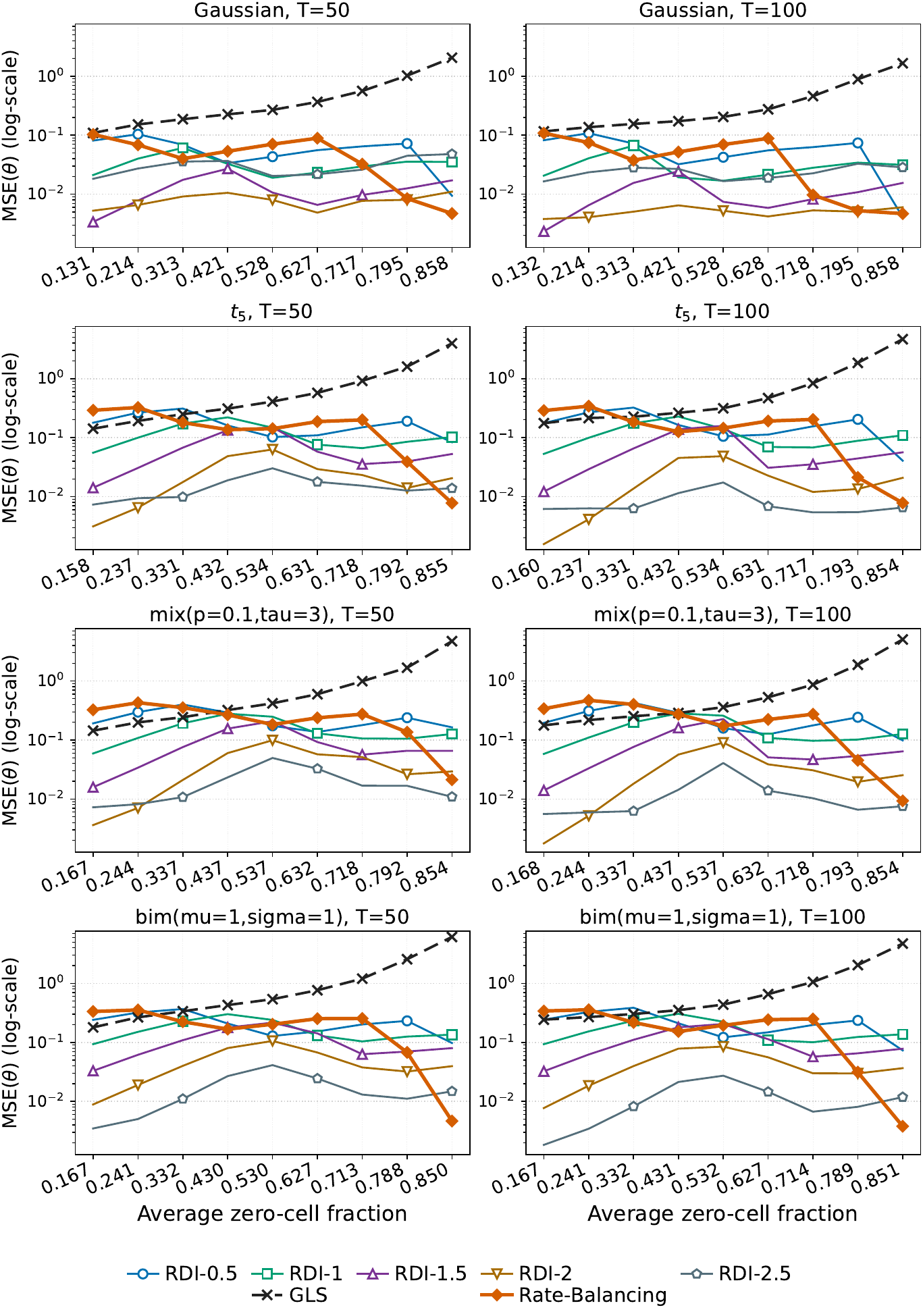}{193.7}{514.2}{50}{100}
\caption{Parameter estimation MSE with exogenous demand shocks.}
\label{fig:mc_exog_mse_all}
\mcnote{The parameter vector is $\theta=(\alpha,\beta,\sigma_x)$. }
\end{figure}

\begin{figure}[p]
\centering
\mcplot{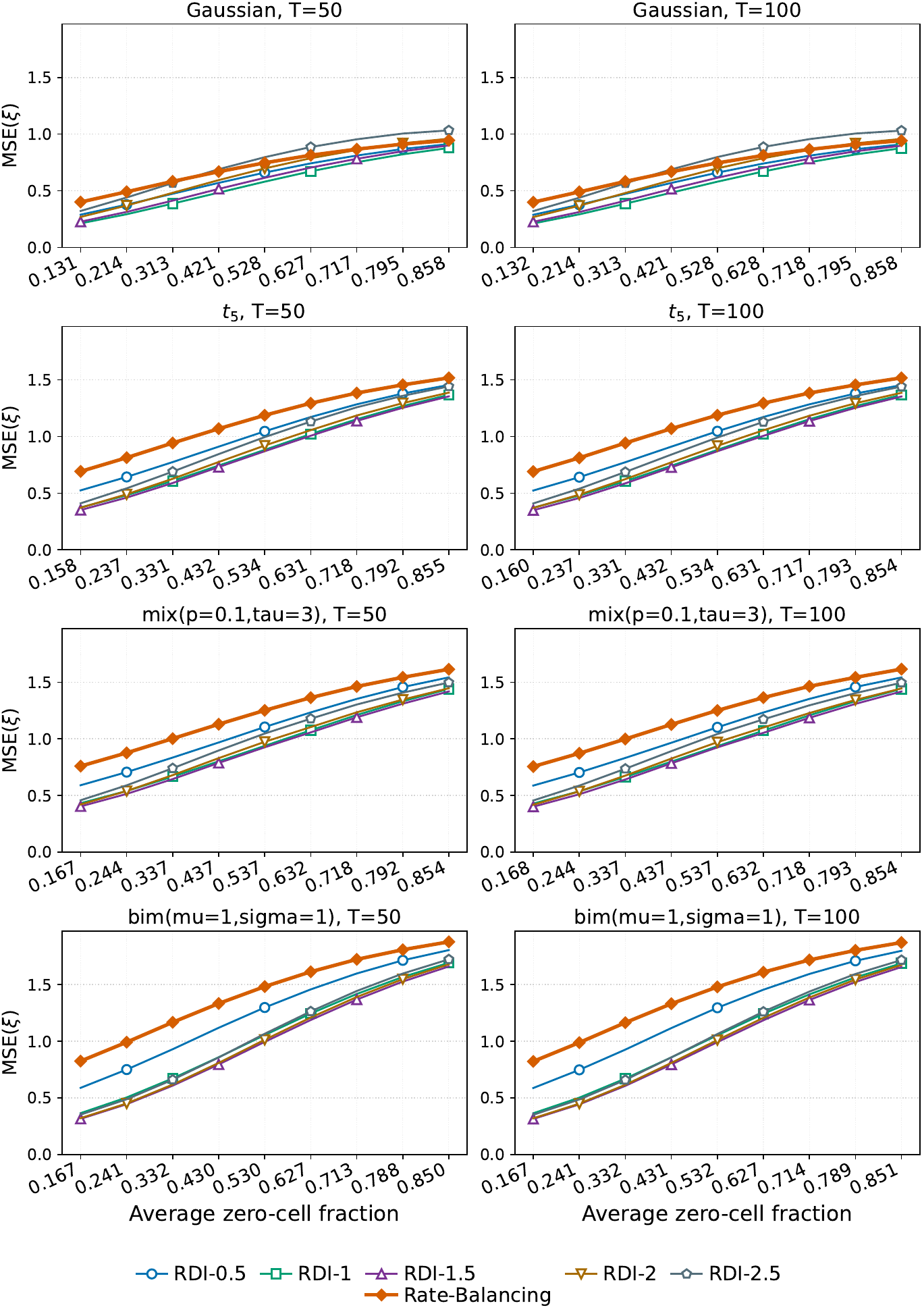}{188.3}{510.2}{50}{100}
\caption{Demand shock recovery MSE with exogenous demand shocks.}
\label{fig:mc_exog_xi_mse_all}
\mcnote{}
\end{figure}

Across all four shock distributions, the gap in parameter MSE between GLS and RDI widens as zeros become more common. At $\alpha_0=-17$, about 85\% of observed shares are zero. Parameter MSE is below 0.17 for every RDI specification and above 1.65 for GLS. Averaging equally across the four shock distributions and the two values of $T$, Rate-Balancing has the lowest parameter MSE at this value of $\alpha_0$, 0.008 compared with 4.12 for GLS.

When zeros are less common, weaker regularization generally gives more accurate parameter estimates. RDI-2 performs best in most Gaussian designs, while RDI-2.5 has the lowest parameter MSE in most Student-$t_5$, contaminated-normal, and bimodal designs. At $\alpha_0=-9$, where about 16\% of shares are zero, average parameter MSE is 0.004 for RDI-2, 0.161 for GLS, and 0.266 for Rate-Balancing.

Doubling the number of markets from 50 to 100 reduces average parameter MSE by 32\% for RDI-2.5, compared with 2\% for Rate-Balancing and 6\% for GLS.

The scale that gives the most accurate parameter estimates need not recover the demand shocks most accurately. RDI-1 has the lowest shock MSE in every Gaussian design and RDI-1.5 in every other design. When observed purchase counts are large, observed shares are informative about individual demand shocks, and strong shrinkage can pull the recovered shocks too far toward zero. At $\alpha_0=-9$, average shock MSE is 0.668 for Rate-Balancing and 0.324 for RDI-1.5. Adding markets has little effect on the MSE of the estimated demand shocks because the number of consumers sampled in each market remains fixed.

\subsection{Endogenous Demand Shocks}\label{sec:mc_endogenous_xi}

The second experiment follows the tuna-market design in Section~8.3 of GLS. Consumer utility is
\[
u_{ijt}=\delta_{jt}^{\mathrm{fix}}(\alpha_0)-\nu_ip_{jt}+\xi_{jt}+\varepsilon_{ijt},
\]
where $\delta_{jt}^{\mathrm{fix}}(\alpha_0)$ contains the observed tuna-product components, $\log \nu_i\sim\mathcal N(\mu_p,\sigma_p^2)$, and $(\mu_p,\sigma_p)=(0,0.5)$. Following GLS, we hold the coefficients in the fixed utility component at their data-generating values and estimate $(\mu_p,\sigma_p)$. We vary $\alpha_0$ over six values to change the average zero-cell fraction, and use $T\in\{80,160\}$ markets. Markets contain about 45 products and, on average, about 17,500 to 17,800 consumers.

\begin{samepage}
The demand shock is heteroskedastic. We draw a base shock $\widetilde\xi_{jt}$ from one of the four distributions in \Cref{sec:mc_exogenous_xi} and set
\[
\xi_{jt}=\begin{cases}0.5\widetilde\xi_{jt},&\delta_{jt}^{\mathrm{fix}}(\alpha_0)\ge\operatorname{med}(\delta_{jt}^{\mathrm{fix}}(\alpha_0)),\\1.5\widetilde\xi_{jt},&\delta_{jt}^{\mathrm{fix}}(\alpha_0)<\operatorname{med}(\delta_{jt}^{\mathrm{fix}}(\alpha_0)).\end{cases}
\]
The price is $p_{jt}=\min\{mc_{jt}+0.3\exp(\xi_{jt}),p_{\max}\}$, where $mc_{jt}$ is marginal cost and $p_{\max}$ is the maximum observed price in the tuna sample.
\end{samepage}

\paragraph{Estimators.} We compare the same set of RDI regularization parameter choices with GLS, setting $\lambda_{N_t,J_t}=\frac{1}{N_t\tau^2}$ in each market. For the rate-balancing scale, we evaluate \eqref{eq:mc_rate_balancing_tau} at the average product count and consumer sample size across markets. This gives a common $\tau$ of 0.249 for $T=80$ and 0.248 for $T=160$. We use the same set of IVs as GLS. Let $d_j$ denote the included UPC-indicator vector and $x_{jt}^c$ the continuous exogenous characteristic. The regularized GMM estimators use $z_{jt}=(1,d_j^{\mathsf T},mc_{jt},x_{jt}^c)^{\mathsf T}$ and one-step GMM. For GLS, we use the set of instruments labeled ``Bound-$\mathcal G_4$'' in GLS. This choice constructs hypercube instrument functions from $(mc_{jt},x_{jt}^c)$ and their interactions with the UPC indicators.

\begin{figure}[htbp]
\centering
\mcplot{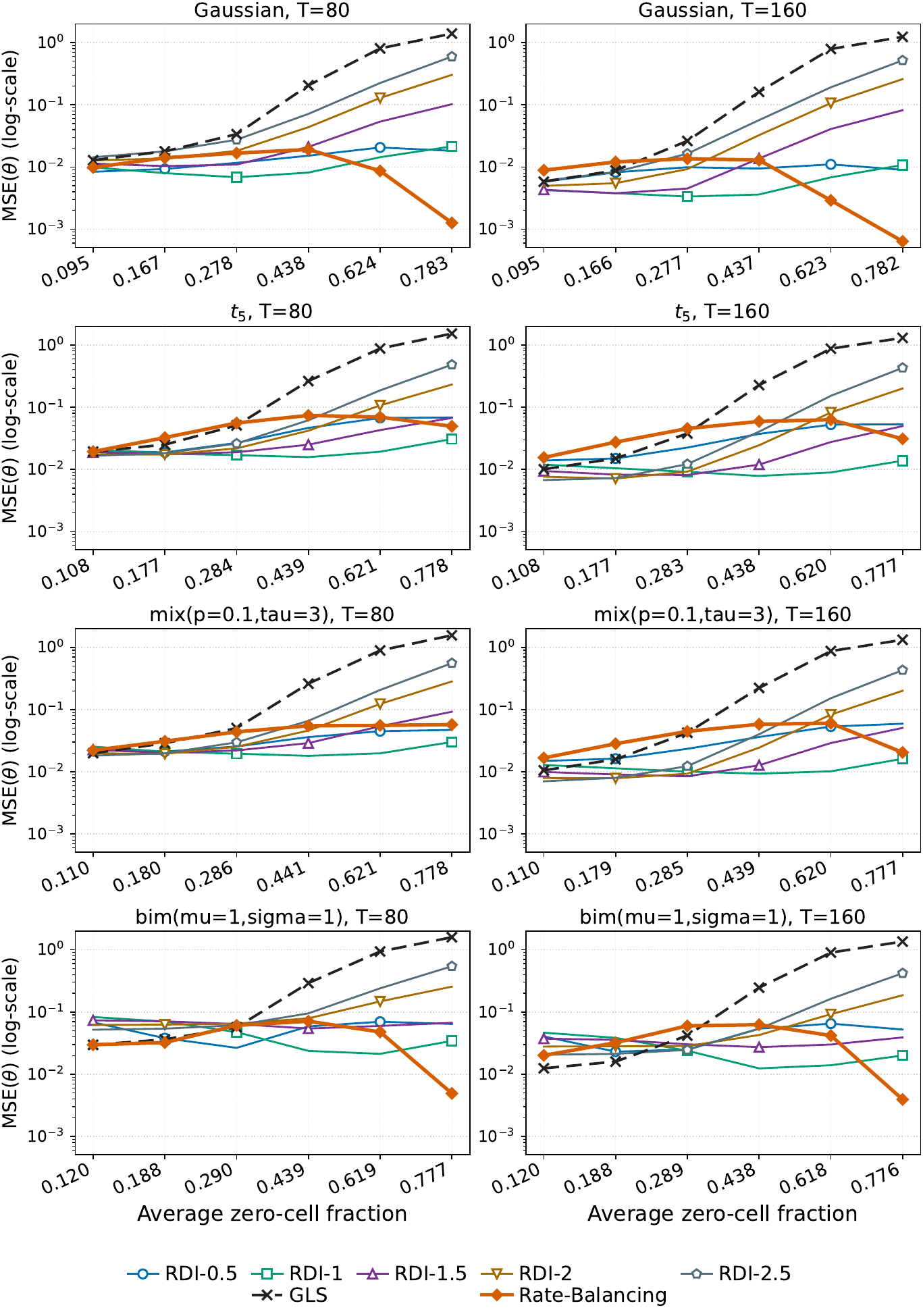}{193.7}{514.1}{80}{160}
\caption{Parameter estimation MSE with endogenous demand shocks.}
\label{fig:mc_endog_mse_all}
\mcnote{The parameter vector is $\theta=(\mu_p,\sigma_p)$. Rows identify the base shock distribution. }
\end{figure}

\begin{figure}[htbp]
\centering
\mcplot{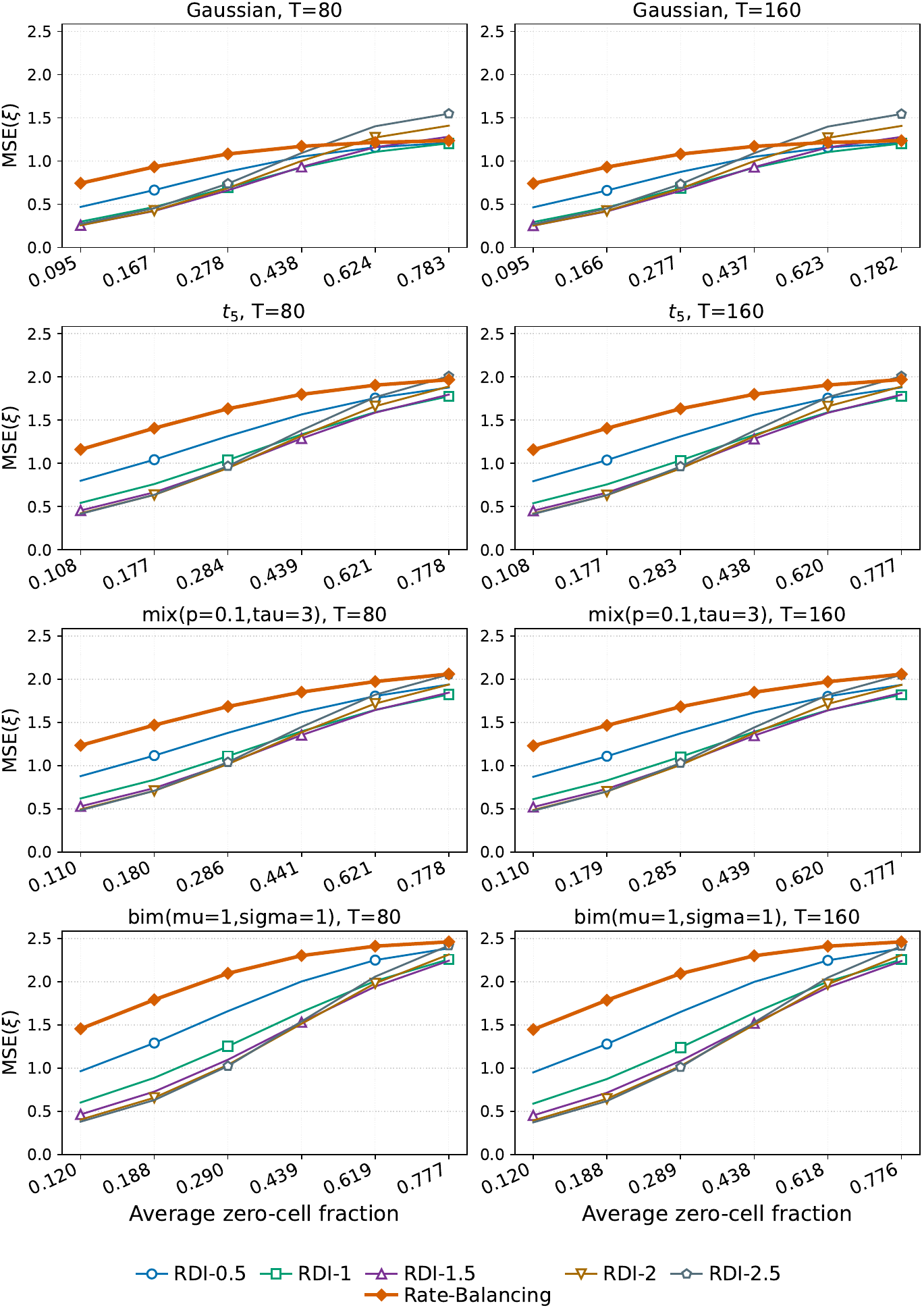}{188.3}{510.2}{80}{160}
\caption{Demand shock recovery MSE with endogenous demand shocks.}
\label{fig:mc_endog_xi_mse_all}
\mcnote{Rows identify the base shock distribution. }
\end{figure}

\begin{figure}[htbp]
\centering
\mcplot{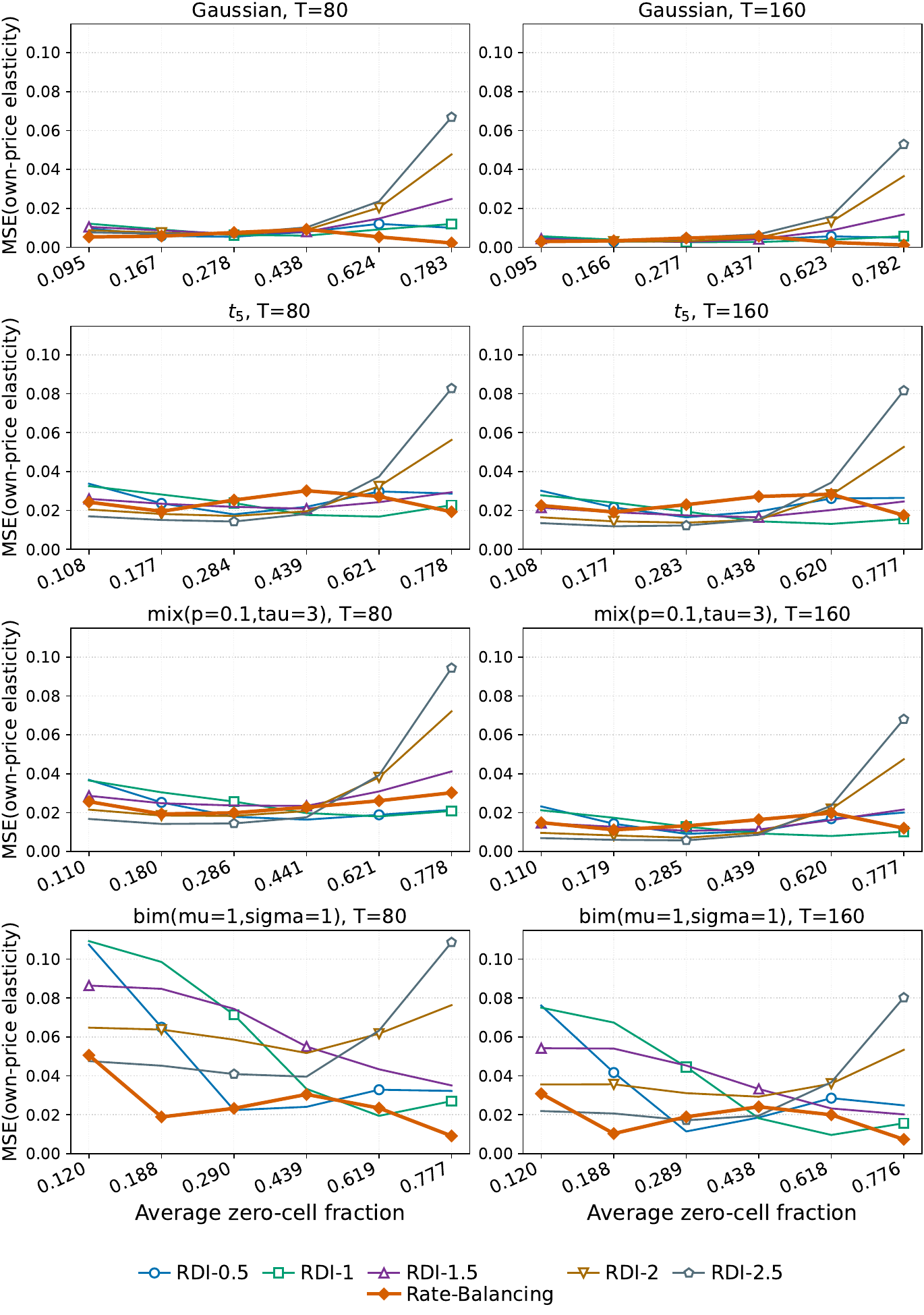}{192.3}{514.2}{80}{160}
\caption{Own-price elasticity MSE with endogenous demand shocks.}
\label{fig:mc_endog_elasticity_mse_all}
\mcnote{Rows identify the base shock distribution. }
\end{figure}

\paragraph{Results.} Figures~\ref{fig:mc_endog_mse_all}--\ref{fig:mc_endog_elasticity_mse_all} report MSE for $(\mu_p,\sigma_p)$, recovered demand shocks, and own-price elasticities, respectively. We compute elasticities using the estimated parameters and recovered shocks. GLS appears only in \Cref{fig:mc_endog_mse_all} because it does not estimate the shocks.

When few cells are zero, GLS and the best RDI specifications have similar average parameter MSE. As zeros become more common, parameter MSE rises sharply for GLS. At the highest zero-cell fraction, about 78\%, parameter MSE averages 1.411 for GLS, 0.021 for Rate-Balancing, and 0.022 for RDI-1 across distributions and market counts.

RDI-1 has the lowest parameter MSE in 25 of the 48 designs. Increasing $T$ from 80 to 160 reduces its average parameter MSE from 0.025 to 0.013.

As in the exogenous design, strong shrinkage is costly for shock recovery when few cells are zero. At the lowest zero-cell fraction, about 11\%, average shock MSE is 1.147 for Rate-Balancing and 0.386 for RDI-2.5. The gap narrows and eventually reverses as zeros become more common. At the highest zero-cell fraction, RDI-1 recovers the shocks most accurately on average.

At the highest zero-cell fraction, Rate-Balancing gives the lowest average elasticity MSE, 0.012 compared with 0.016 for RDI-1 and 0.079 for RDI-2.5.

\section{Empirical Application}\label{sec:application}

This section applies our regularized demand inversion estimator to the London beer market. We first document the prevalence of sampling zeros in household purchase data, then estimate demand and compare the implied elasticities, and finally use the estimates to study a revenue-neutral beer duty reform and minimum unit pricing.

\subsection{Data}\label{sec:application_data}
The raw data come from Worldpanel by Numerator’s Take Home Purchase Panel, a representative panel of households in Great Britain that records grocery purchases brought home. We select observations from households resident in London to construct a ``London Beer Purchase Panel''. The panel contains detailed information on product characteristics, prices, and quantities for each purchase occasion. We use the 2015--2019 panel, focus on the London market, and define a market as a calendar week indexed by $t$ in year $y$. Week 1 begins on January 1, and week 52 includes the remaining days of the year.

To highlight the prevalence of zeros in the data, we start by examining eight grocery categories in the London panel (\Cref{tab:grocery_zero_cells}). For each category, a product is a brand--pack-size-bin combination. We define the market size as the number of households in the panel that bought at least one pack in a year. We further restrict a product to be available in a year if it is purchased at least ten times in that year.

\Cref{tab:grocery_zero_cells} shows that average product counts range from 83 to 335 across categories, average household counts range from 1,021 to 2,107, and the zero-cell share ranges from 33.1\% to 66.8\%. Zero cells are prevalent in all categories and tend to be more common in categories with more products and fewer households. The beer category has the highest zero-cell share of 66.8\%.

\begin{table}[h!]
\centering
\caption{Prevalence of Sampling Zeros across London Grocery Categories}
\label{tab:grocery_zero_cells}
\begin{threeparttable}
\normalsize
\begin{tabular}{lccc}
\toprule
Category & Avg. products & Avg. households & Zero-cell share \\
\midrule
Beer & 309 & 1{,}021 & 66.8\% \\
Cola & 114 & 1{,}491 & 37.1\% \\
Flavored soft drinks & 335 & 1{,}764 & 53.8\% \\
Bottled water & 204 & 1{,}596 & 45.4\% \\
Yogurt & 241 & 2{,}107 & 40.0\% \\
Butter and spreadable butter & 83 & 1{,}610 & 33.1\% \\
Instant coffee & 184 & 1{,}474 & 50.0\% \\
Tea and infusions & 153 & 1{,}634 & 52.7\% \\
\bottomrule
\end{tabular}
\footnotesize \textbf{Note.} Annual averages for 2015--2019 using London households in Worldpanel by Numerator's Take Home Purchase Panel. Products are brand--pack-size-bin combinations. The zero-cell share is the fraction of product-week cells with no observed purchases.
\end{threeparttable}
\end{table}

Each week $t$ in year $y$ has the same $J_t=J_y$ available products. The London beer panel covers 298--319 products, 990--1,075 households and 12,403--15,808 purchases per year. Annual zero-cell shares range from 66.4\% to 67.5\%.

\subsection{Model}\label{sec:application_model}

\paragraph{Demand side.} We use a random-coefficients nested logit model similar to \citet{miller2017understanding}.\footnote{For bounded $J$, the Jacobian bounds in Online Appendix~B extend to this specification, subject to the remaining assumptions of \Cref{thm:regularized_gmm_variance}.} Define two nests as $g=0$ for the outside option and $g=1$ for all inside products. Household $i$ in market $t$ obtains indirect utility from product $j$ as
\begin{equation*}
  u_{ijt}(\theta) =
  \delta_{jt} + \mu_{ijt} + \zeta_{igt} + (1-\rho)\eps_{ijt}
\end{equation*}
with $u_{i0t} = \eps_{i0t}$ for the outside option. The error $\eps_{ijt}$ is i.i.d.\ Type-I Extreme Value and the nest-level shock $\zeta_{igt}$ is distributed such that $\zeta_{igt}+(1-\rho)\eps_{ijt}$ is itself Type-I Extreme Value. The nesting parameter $\rho \in [0,1)$ governs within-nest substitution. The mean utility is
\begin{equation*}
  \delta_{jt} = 
  \beta_0 + \alpha p_{jt} +  \beta_{\mathrm{ABV}}\mathrm{ABV}_j + \beta_{\mathrm{ale}} D^{\mathrm{ale}}_j + \beta_{\mathrm{stout}} D^{\mathrm{stout}}_j + \beta_{\mathrm{PL}} D^{\mathrm{PL}}_j + \beta_{\mathrm{vol}} \mathrm{vol}_j + \xi_{jt},
\end{equation*}
where $\xi_{jt}$ is the unobserved product-market shock, $D^{\mathrm{ale}}_j$ and $D^{\mathrm{stout}}_j$ are indicators for Ale and Stout subsectors, $D^{\mathrm{PL}}_j$ is an indicator for private-label products, $\mathrm{ABV}_j$ (alcohol by volume) measures alcohol strength, $\mathrm{vol}_j$ is the per-pack volume, and $p_{jt}$ is the price.\footnote{Price is expenditure per pack. We replace missing or zero prices with the most recent positive price for the same product within the year, using the first positive price for earlier weeks. If none exists, we use the annual mean price across products and weeks.} The observed heterogeneity in the price coefficient is captured by $\mu_{ijt} = \Pi\cdot \tilde D_i \cdot p_{jt}$ where $\Pi$ is the parameter, and $\tilde D_i$ is the demeaned income variable for household $i$.\footnote{Each household falls into one of eight income bins. We use the bin midpoint, assigning \pounds85{,}000 to the open-ended top bin (\pounds70{,}000 and above). We express income in units of \pounds10{,}000 and demean it annually across beer-buying households.}

Let $\theta := (\beta_0,\alpha,\beta_{\mathrm{ABV}},\beta_{\mathrm{ale}},\beta_{\mathrm{stout}},\beta_{\mathrm{PL}},\beta_{\mathrm{vol}},\Pi, \rho)$ collect the demand parameters. Let $D_{it}:=\sum_{k=1}^{J_t}\exp\left(\frac{\delta_{kt}+\mu_{ikt}}{1-\rho}\right)$. The model-implied conditional inside-nest share and inside-nest choice probability are
\begin{equation*}
  \sigma_{j\mid g,it}
  =
  \frac{\exp\left(\frac{\delta_{jt}+\mu_{ijt}}{1-\rho}\right)}{D_{it}},
  \qquad
  \sigma_{g,it}
  =
  \frac{D_{it}^{1-\rho}}{1+D_{it}^{1-\rho}}.
\end{equation*}
Therefore, the model-implied market share of product $j$ in market $t$ in year $y$ is
\begin{equation*}
  \sigma_{jt} = \frac{1}{N_{t}} \sum_{i=1}^{N_{t}} \sigma_{j\mid g,it}\, \sigma_{g,it},
\end{equation*}
with the outside share $\sigma_{0t} = 1 - \sum_{j=1}^{J_t} \sigma_{jt}$.

\paragraph{Supply side.} Firms simultaneously choose prices to maximize profits:
\begin{equation*}
  \sum_{j\in\mathcal F_{f,t}} (p_{jt} - mc_{jt}) \sigma_{jt}(p_t,x_t,\xi_t;\theta) \cdot N_{t},
\end{equation*}
where $x_t$ collects observed characteristics, $\xi_t$ collects demand shocks, and $\mathcal F_{f,t}$ is firm $f$'s product set. Let $\sigma_{t,+}$ collect the $J_t$ model-implied inside shares and let $O_{t,jk}$ equal one if $j$ and $k$ have the same owner and zero otherwise. The Bertrand--Nash first-order conditions imply
\begin{equation*}
  mc_{t} = p_{t} + \bigl(O_{t}\odot \left(\frac{\partial \sigma_{t,+}}{\partial p_t}\right)^{\mathsf T}\bigr)^{-1} \sigma_{t,+}
\end{equation*}
where $mc_t$ and $p_t$ collect marginal costs and prices, $\odot$ denotes the Hadamard product, and the $(j,k)$ entry of the demand Jacobian is $\partial \sigma_{jt}/\partial p_{kt}$.

\subsection{Estimation Results}\label{sec:application_estimators}
Prices are potentially correlated with \(\xi_{jt}\). We use four excluded instruments for price. The first two are the weekly mean non-London prices per liter of the same product and of other products in the same range-trading company. Following \citet{slade2004market} and \citet{pinkse2004mergers}, we use these instruments to exploit common cost variation across regions. The remaining two instruments are rival-manufacturer sums of ABV and Stout indicators. \citet{armstrong2016large} shows that BLP instruments can be weak when the number of products is large. The first-stage \(F\)-statistic for the four instruments, clustered by product, is 26.67.

\paragraph{Estimators.} We compare four estimators. The first, ``RDI'', is the regularized demand inversion estimator with $\lambda_{N_t,J_t}=\frac{1}{N_t\tau^2}$. The second, ``ES'', is the standard BLP estimator computed using empirical shares after dropping all zero cells. The third, ``LS'', applies BLP inversion to Laplace-smoothed shares. This estimator smooths the empirical shares by adding one unit to each product count and to the outside option. Thus, the smoothed shares are $\tilde s_{jt} = \frac{(Q_{jt}+1)}{(N_t+J_t+1)}$. These three estimators all use two-step GMM. The fourth estimator, ``GLS'', is the GLS moment-inequality estimator. Similar to the Monte Carlo design, we construct hypercube instrument functions for ABV, package volume, and the excluded instruments, using refinement parameter $r=30$.\footnote{Since GLS does not recover demand shocks, we compute its elasticities using a plug-in procedure. We recover $\xi_{jt}$ by inverting demand at the GLS parameter estimates using Laplace-smoothed shares.} We cluster standard errors by market for the three GMM estimators and use the variance formula in \Cref{thm:regularized_gmm_variance} for RDI.

\paragraph{Results.} \Cref{tab:estimates_rank10_pack_orprice_newstart} presents the demand estimates and the own-price elasticities. The RDI estimates have the expected signs. Holding price fixed, households prefer stronger beer, larger packs, and branded products, and they prefer lagers to ales and stouts. At the mean income, the price coefficient is $\hat\alpha=-0.968$ per pound, and each additional \pounds10{,}000 of income reduces its magnitude by $\widehat\Pi=0.188$. The nesting parameter $\hat\rho=0.575$ implies that households substitute more readily among beers than between beer and the outside option. ES and LS give price coefficients and price--income interactions of similar magnitude but smaller nesting parameters of 0.318 and 0.310, respectively, whereas GLS gives a much smaller price coefficient of $-0.350$.

\begin{table}[!htb]
\centering
\footnotesize
\caption{Demand Estimates and Own-Price Elasticities}
\label{tab:estimates_rank10_pack_orprice_newstart}
\begin{minipage}{\linewidth}
\centering
\setlength{\tabcolsep}{3pt}
\renewcommand{\arraystretch}{1.05}
\begin{tabular*}{\linewidth}{@{\extracolsep{\fill}}lcccc@{}}
\toprule
 & \textbf{RDI} & \textbf{ES} & \textbf{LS} & \textbf{GLS} \\
\midrule

\multicolumn{5}{@{}l}{\textit{Panel A: Parameter estimates}} \\
  $\beta_0$ & -3.056 (0.447) & -3.063 (2.186) & -3.042 (1.560) & -1.335 (0.245) \\
  $\alpha$ & -0.968 (0.252) & -0.865 (0.588) & -0.812 (0.350) & -0.350 (0.104) \\
  $\beta_{\text{ABV}}$ & \phantom{-}0.111 (0.015) & \phantom{-}0.054 (0.045) & \phantom{-}0.059 (0.017) & \phantom{-}0.023 (0.044) \\
  $\beta_{\text{ale}}$ & -0.360 (0.029) & -0.312 (0.074) & -0.333 (0.078) & -0.215 (0.128) \\
  $\beta_{\text{stout}}$ & -0.078 (0.015) & -0.050 (0.034) & -0.040 (0.010) & -0.055 (0.109) \\
  $\beta_{\text{PL}}$ & -0.329 (0.042) & -0.214 (0.089) & -0.175 (0.040) & -0.024 (0.201) \\
  $\beta_{\text{vol}}$ & \phantom{-}0.498 (0.084) & \phantom{-}0.220 (0.197) & \phantom{-}0.241 (0.113) & \phantom{-}0.020 (0.053) \\
  $\Pi$ & \phantom{-}0.188 (0.064) & \phantom{-}0.202 (0.150) & \phantom{-}0.204 (0.097) & \phantom{-}0.105 (0.031) \\
  $\rho$ & \phantom{-}0.575 (0.051) & \phantom{-}0.318 (0.390) & \phantom{-}0.310 (0.162) & \phantom{-}0.651 (0.033) \\

\midrule
\multicolumn{5}{@{}l}{\textit{Panel B: Own-price elasticities}} \\
  Mean & -3.255 & -1.279 & -1.309 & -0.980 \\
  Median & -3.142 & -1.449 & -1.640 & -1.646 \\
  Standard deviation & 0.894 & 0.503 & 0.804 & 1.497 \\
  Fraction above $-1$ & 0.0\% & 29.3\% & 24.4\% & 26.8\% \\
  Fraction above $0$ & 0.0\% & 0.0\% & 13.1\% & 17.6\% \\

\bottomrule
\end{tabular*}
\par\smallskip
\raggedright
\textbf{Note.} London beer purchase panel, 2015--2019. RDI uses regularized demand inversion with $\tau=1.343$. ES excludes zero-share observations, and LS uses Laplace-smoothed shares. All three use two-step GMM with standard errors clustered by market. GLS is the moment-inequality estimator of \citet{gls2023}. GLS elasticities use demand shocks recovered from Laplace-smoothed shares. Standard errors are in parentheses. Elasticities use all 80,392 product-week cells except for ES, which uses the 26,701 positive-share cells.
\end{minipage}
\end{table}

RDI implies a mean own-price elasticity of $-3.255$ and a median of $-3.142$, compared with means of $-1.279$ for ES, $-1.309$ for LS, and $-0.980$ for GLS. All 80,392 RDI elasticities are below $-1$. In contrast, 29.3\% of the ES elasticities, 24.4\% of the LS elasticities, and 26.8\% of the GLS elasticities exceed $-1$. LS and GLS also imply upward-sloping demand, with positive own-price elasticities in 13.1\% and 17.6\% of cells. Such elasticities are difficult to reconcile with the Bertrand--Nash pricing model used below. The choice of estimator therefore has quantitatively important consequences for implied price sensitivity.

Two features of the estimates help explain why RDI implies larger magnitude own-price elasticities than ES, LS, and GLS. First, holding the price coefficients fixed, the own-price elasticity of a product with a small within-nest share is approximately proportional to $1/(1-\rho)$, which equals 2.35 under RDI and about 1.46 under ES and LS.

Second, ES, LS, and GLS imply that households in the top income bin are almost insensitive to price. Averaged over years, the implied price coefficient $\hat\alpha+\widehat\Pi\tilde D_i$ for the top bin is $-0.19$ under RDI, $-0.03$ under ES, $0.03$ under LS, and $0.08$ under GLS, whereas for the lowest bin it is $-1.69$, $-1.65$, $-1.60$, and $-0.76$. This difference matters most for expensive products. Under the RDI estimates, households in the top bin make 93\% of the predicted purchases of products in the top price tercile, above \pounds3.29 per pack. In that tercile, 75.6\% of the ES elasticities and 72.5\% of the LS elasticities exceed $-1$, compared with none of the RDI elasticities. Restricting RDI to the positive-purchase cells used by ES gives a mean elasticity of \(-3.277\), close to its full-sample mean of \(-3.255\).

For comparison, \citet{slade2004market} reports mean own-price elasticities of about $-3.6$ under nested logit and $-4.6$ under a distance-metric demand system, while \citet{miller2017understanding} reports median own-price elasticities between $-4.33$ and $-6.10$ across random-coefficients nested-logit specifications. The RDI elasticities are of the same order as these estimates, whereas the ES, LS, and GLS elasticities are much smaller in magnitude. We use RDI, shown in the first column, for the supply-side inversion and counterfactual analysis.

\begin{figure}[!htb]
\centering
\resizebox{0.70\textwidth}{!}{%
  \begin{tikzpicture}[x=1bp,y=1bp]
    \clip (0,0) -- (640,0) -- (640,340) -- (100,340) -- (100,349) -- (0,349) -- cycle;
    \node[anchor=south west,inner sep=0pt] at (0,0) {\includegraphics{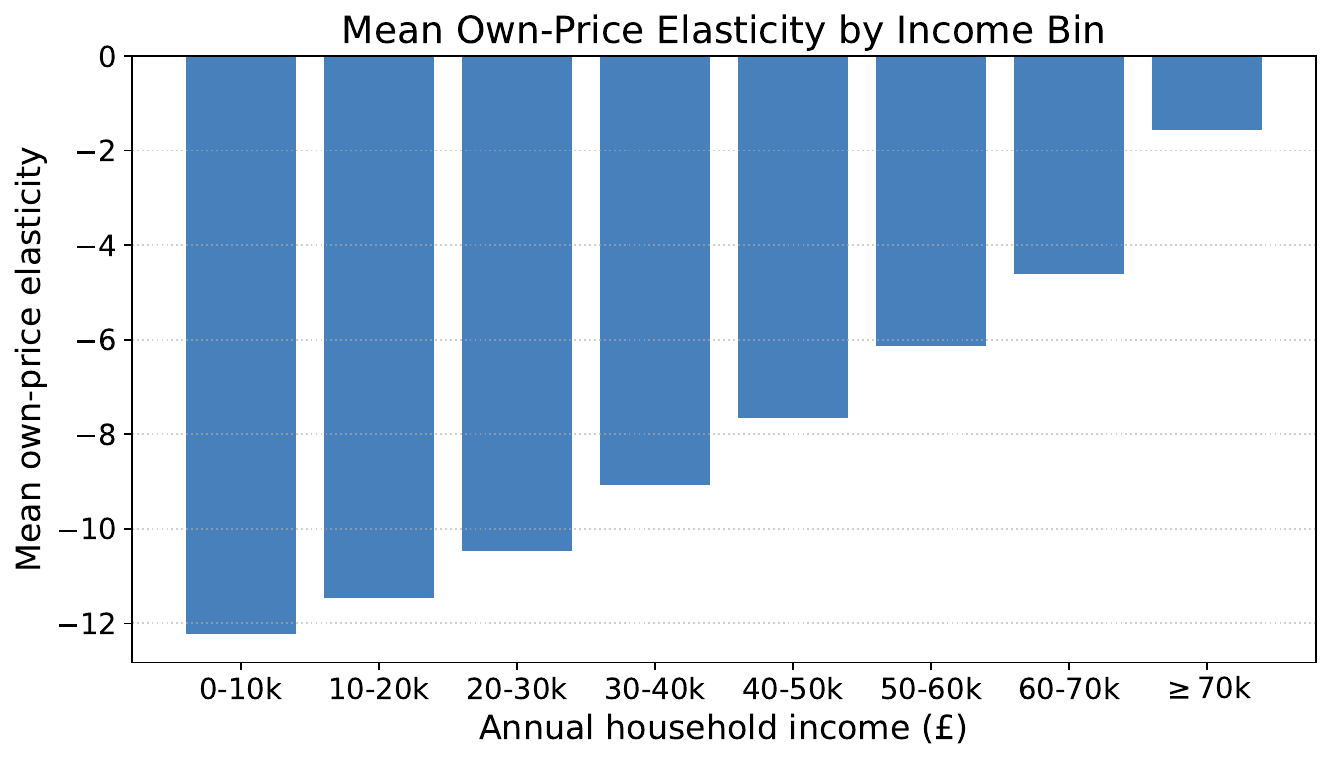}};
  \end{tikzpicture}}
\caption{RDI mean own-price elasticity of beer demand by household income.}
\label{fig:income_mean_elasticity}
\end{figure}

\begin{figure}[!htb]
\centering
\includegraphics[width=0.70\textwidth,trim=0 0 0 23bp,clip]{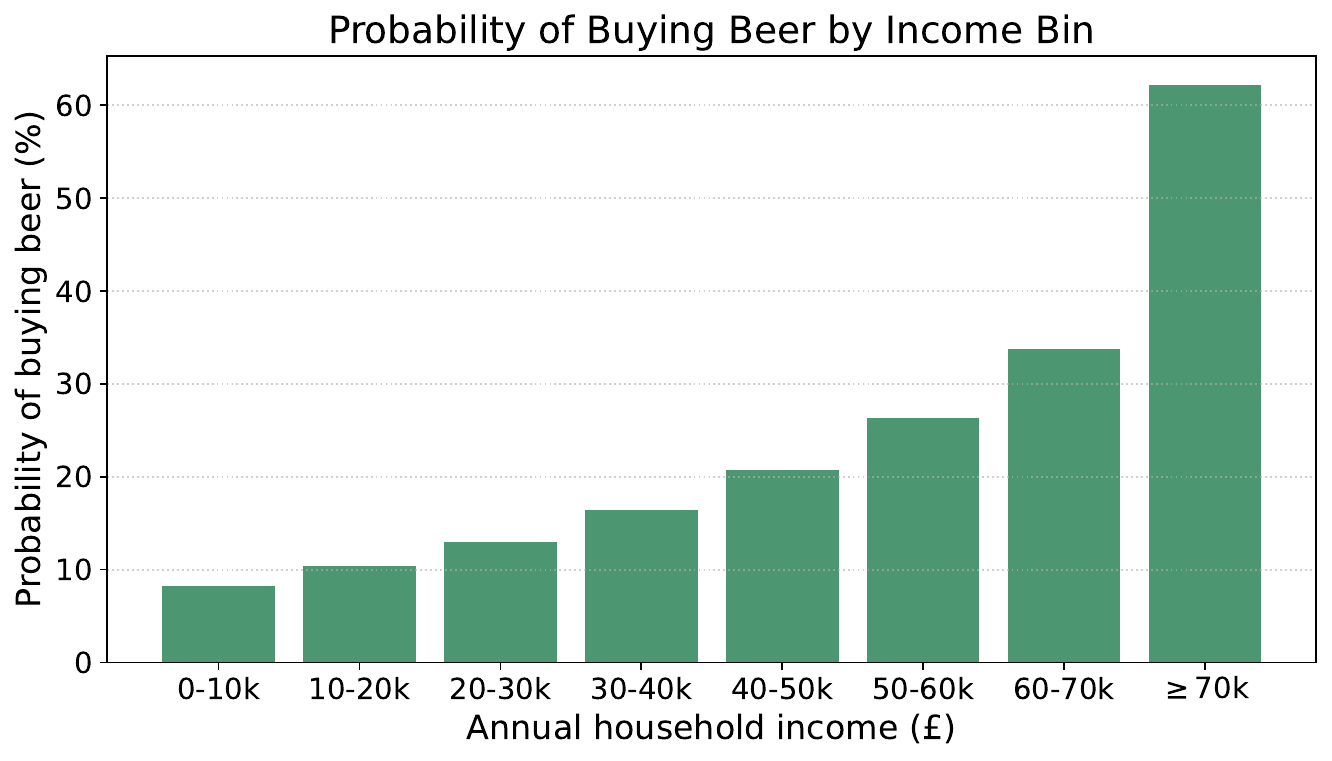}
\caption{RDI predictions of weekly beer purchase probability by household income.}
\label{fig:income_purchase_probability}
\end{figure}

\begin{samepage}
\Cref{fig:income_mean_elasticity,fig:income_purchase_probability} show the income patterns implied by the RDI estimates. The positive price--income interaction, $\widehat\Pi=0.188$, implies that higher-income households are less price sensitive. Mean income-specific own-price elasticities range from about $-12.22$ in the lowest income bin to $-1.57$ in the highest. Predicted beer purchase probabilities rise from 8.3\% to 62.2\% across the same income bins. Consequently, households in the top bin, with annual income of at least \pounds70{,}000, make up 18.1\% of beer-buying households but account for 43.7\% of predicted purchases.
\par
\end{samepage}

\begin{figure}[!htb]
\centering
\includegraphics[width=0.72\textwidth,height=0.48\textheight,keepaspectratio,trim=0 0 0 24bp,clip]{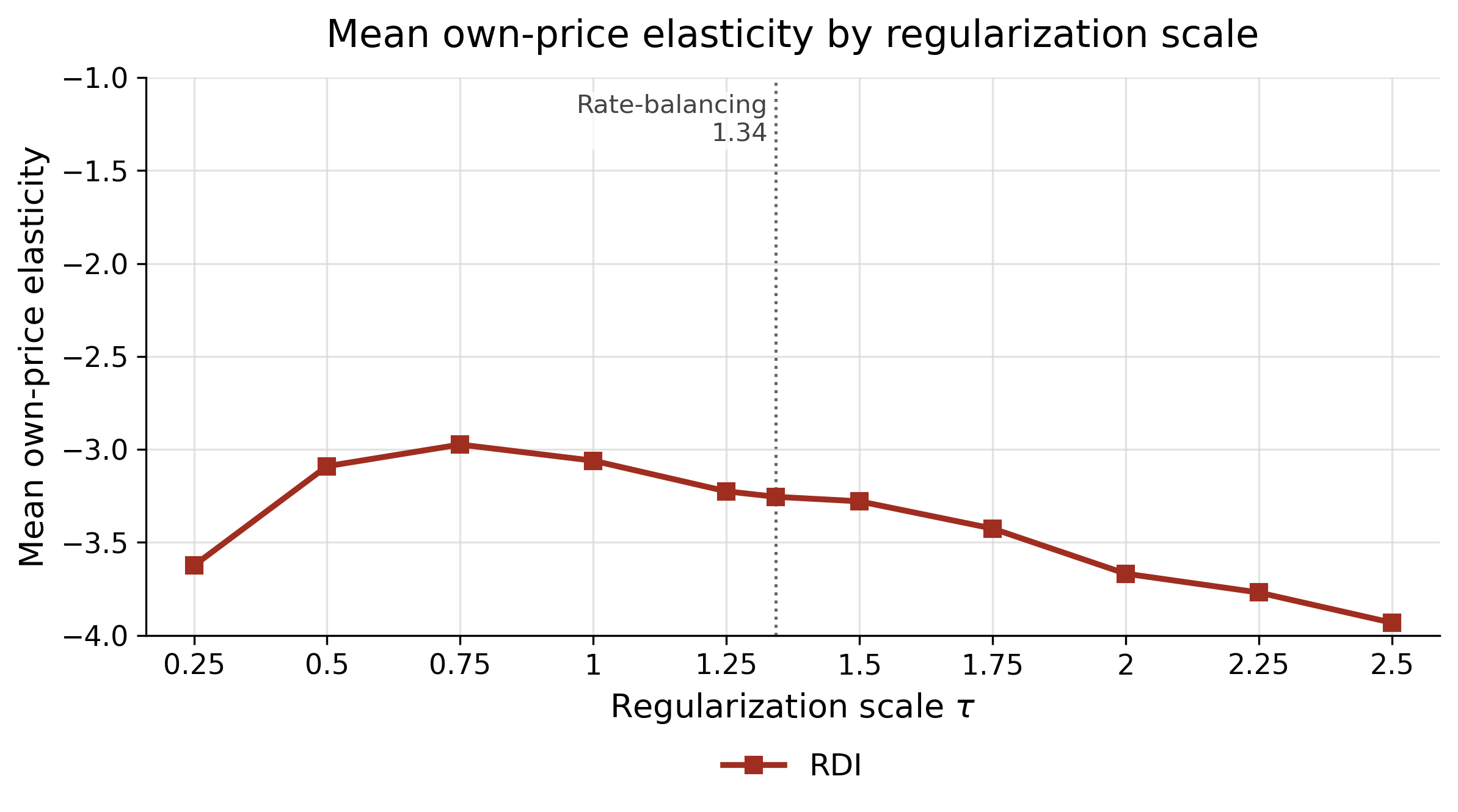}
\caption{Sensitivity of mean own-price elasticity to the regularization scale $\tau$.}
\label{fig:prior_sensitivity_application}
\figurenote{Larger values of $\tau$ imply weaker regularization. The vertical dashed line marks the rate-balancing scale, $\tau=1.343$.}
\end{figure}

\paragraph{Regularization sensitivity.} We evaluate \eqref{eq:mc_rate_balancing_tau} at $J=300$ and $N=1{,}000$ with $\kappa=0.000625$. This gives a common benchmark of $\tau=1.34302$. Larger values of $\tau$ imply weaker regularization. \Cref{fig:prior_sensitivity_application} plots the mean own-price elasticity against $\tau$ over the range $0.25$--$2.5$. The mean moves from $-3.62$ at $\tau=0.25$ to $-2.97$ at $0.75$, then becomes more negative, reaching $-3.93$ at $2.5$. At the rate-balancing scale, the mean is $-3.255$.

\paragraph{Supply-side results.} \Cref{tab:mc_summary_rmle_rank10_pack_orprice_newstart} reports the marginal costs and markup rates recovered from the Bertrand--Nash supply-side inversion. The pooled mean marginal cost is \pounds2.38 per pack, with a median of \pounds1.29. Annual mean marginal costs range from \pounds2.20 to \pounds2.56, and the pooled median markup rate is 32.9\% of price.

\begin{table}[!htb]
\centering
\footnotesize
\caption{Estimated Marginal Costs and Markup Rates}
\label{tab:mc_summary_rmle_rank10_pack_orprice_newstart}
\setlength{\tabcolsep}{3pt}
\begin{tabular*}{\linewidth}{@{\extracolsep{\fill}}l*{10}{c}@{}}
\toprule
 & \multicolumn{5}{c}{Marginal cost (\pounds/pack)} & \multicolumn{5}{c}{Markup rate $(p_{jt}-mc_{jt})/p_{jt}$} \\
\cmidrule(lr){2-6}\cmidrule(l){7-11}
Year & Mean & SD & P5 & Median & P95 & Mean & SD & P5 & Median & P95 \\
\midrule
2015 & 2.198 & 2.105 & 0.602 & 1.393 & 7.203 & 0.337 & 0.062 & 0.269 & 0.317 & 0.452 \\
2016 & 2.224 & 2.439 & 0.601 & 1.259 & 7.659 & 0.350 & 0.070 & 0.261 & 0.331 & 0.485 \\
2017 & 2.467 & 2.718 & 0.612 & 1.325 & 9.212 & 0.336 & 0.068 & 0.218 & 0.323 & 0.455 \\
2018 & 2.564 & 2.987 & 0.590 & 1.264 & 9.739 & 0.336 & 0.073 & 0.184 & 0.332 & 0.442 \\
2019 & 2.470 & 2.843 & 0.573 & 1.248 & 9.702 & 0.340 & 0.073 & 0.184 & 0.336 & 0.442 \\
\midrule
Pooled & 2.383 & 2.638 & 0.594 & 1.287 & 8.738 & 0.340 & 0.069 & 0.216 & 0.329 & 0.457 \\
\bottomrule
\end{tabular*}
\par\smallskip
\begin{minipage}{\linewidth}
\footnotesize
\textbf{Note.} Marginal costs and markup rates are recovered from the RDI demand estimates under Bertrand--Nash pricing. Each observation is a product-week in the London beer panel. P5 and P95 denote the 5th and 95th percentiles.
\end{minipage}
\end{table}

\subsection{Counterfactuals}\label{sec:application_counterfactual}

The alcohol duty is an important source of UK government revenue and is an important mechanism used to curb negative externalities arising from excess alcohol consumption. In addition, since 2018 Scotland has imposed a minimum price per unit of alcohol to further curb alcohol consumption. Using our RDI estimates for London, we compare two policy reforms. The first shifts duty from weaker to stronger beers while holding duty revenue fixed. The second replicates the Scottish minimum price per unit of alcohol while leaving duty rates unchanged.

For each policy, we solve for new Bertrand--Nash equilibrium prices in each weekly market. We hold ownership, product characteristics, preferences, demand shocks, and marginal costs net of duty fixed. We compare predicted purchases under each policy with those at historical prices. Average beer strength is the ratio of total liters of pure alcohol purchased to total liters of beer purchased, expressed as a percentage.

To compute standard errors, we draw 200 demand parameter vectors from a multivariate normal distribution with mean $\widehat\theta_T^{\mathrm R}$ and covariance matrix $\frac{1}{T}\widehat V_T^{\mathrm R}$. For each draw, we repeat the regularized demand inversion, recover marginal costs, and solve for equilibrium prices under the historical duty schedule and under each policy. We hold the five calibrated duty rates and the minimum unit price fixed across draws. The standard error of a difference is the sample standard deviation of the 200 paired differences.

\subsubsection{A Revenue-Neutral Beer Duty Reform}\label{sec:application_duty}

Under HMRC's historical schedule, beer above 2.8\% and up to 7.5\% ABV faced a common duty per liter of pure alcohol: \pounds18.37 in 2015--2016 and \pounds19.08 in 2017--2019. We consider a reform under which this rate rises with beer strength. Let $A$ denote alcohol by volume (ABV) in percentage points. In year $y$, the counterfactual duty is $d_y A$ pounds per liter of pure alcohol, or $\frac{d_y V A^2}{100}$ pounds for a pack containing $V$ liters of beer. Beer at or below 1.2\% ABV remains exempt.

We add the change in duty per pack to marginal cost and choose $d_y$ to match predicted historical duty revenue in each year after firms and households respond to the reform. When several rates yield the same revenue, we choose the one with the smallest average absolute change in duty per pack, weighted by predicted purchases under the historical schedule. The calibrated values of $d_y$ are 4.190 in 2015, 3.624 in 2016, 3.691 in 2017, 5.248 in 2018, and 3.041 in 2019.

\Cref{tab:quadratic_duty} shows the results. In response to the policy reform, households switch to weaker beers in every year. Pooled average ABV falls from 4.41\% to 4.24\%, while beer purchases rise from 0.472 to 0.550 liters per household-week. The increase in volume more than offsets the decline in strength, raising estimated pure alcohol purchases from 20.84 to 23.36 ml. All three changes are statistically significant. If negative social costs from alcohol consumption depend only on total consumption, the reform is counterproductive in reducing alcohol consumption.

\begin{table}[!htb]
\centering
\normalsize
\caption{Effects of the Revenue-Neutral Beer Duty Reform}
\label{tab:quadratic_duty}
\begin{tabular*}{\linewidth}{@{\extracolsep{\fill}}lcccc@{}}
\toprule
Outcome & Historical & Reform & Change & SE \\
\midrule
Consumer surplus & 1.110 & 1.148 & $\phantom{-}0.038$ & 0.009 \\
Profit & 0.283 & 0.291 & $\phantom{-}0.007$ & 0.005 \\
Duty revenue & 0.391 & 0.391 & $\phantom{-}0.000$ & 0.009 \\
Total surplus & 1.785 & 1.830 & $\phantom{-}0.045$ & 0.014 \\
Beer (liters) & 0.472 & 0.550 & $\phantom{-}0.078$ & 0.020 \\
Pure alcohol (ml) & 20.841 & 23.357 & $\phantom{-}2.516$ & 0.756 \\
Average ABV (\%) & 4.414 & 4.245 & $-0.170$ & 0.021 \\
\bottomrule
\end{tabular*}
\par\smallskip
\begin{minipage}{\linewidth}
\footnotesize
\textbf{Note.} Pooled RDI estimates, 2015--2019. Amounts (in pounds) and purchases are per household-week. Total surplus sums consumer surplus, profit and duty revenue excluding VAT. ABV is volume-weighted. Changes use unrounded values and are in percentage points for ABV. SE is the standard error of the change from 200 joint draws of demand parameters.
\end{minipage}
\end{table}

Consumer surplus rises by \pounds0.0376 per household-week and estimated profit rises by \pounds0.0075 per household-week. With duty revenue unchanged, the two gains sum to a 2.5\% increase in total surplus. The increases in consumer surplus and total surplus are statistically significant.

\subsubsection{Minimum Unit Pricing}\label{sec:application_minimum_price}

We next consider imposition of a minimum price of 65 pence per unit of alcohol (one unit equals 10 ml) in each year of the London sample, keeping the historical duty schedule in place. This policy mimics the policy in Scotland that raised the minimum price to 65 pence per unit on September 30, 2024.\footnote{See the \href{https://www.gov.scot/news/minimum-unit-price-rises/}{Scottish Government announcement}.} A pack of $V$ liters at $A$\% ABV therefore contains $VA$ units. Firms choose prices subject to $p_{jt}\geq 0.65 VA$ in pounds per pack. For example, the minimum price for four 440~ml cans of 5\% beer is \pounds5.72.

Note that, because of the relatively high minimum price, this reform is much more radical than the revenue neutral duty reform. The historical price, observed or imputed, falls below the minimum in 53,094 of the 80,392 product-week cells. We observe no purchases in 33,798 of these cells and under the RDI estimates, these zero cells account for 7.1\% of predicted pack sales below the minimum.

As a result of the reform, we predict the minimum price to bind in 63.9\% of product-week cells and that prices rise 38.9\% on average, weighted by predicted market shares. Households respond by buying fewer packs and switching to smaller packs (\Cref{tab:minimum_price}). The number of packs purchased falls by 16.3\%, while average pack volume falls by 45.6\%, from 1.84 to 1.00 liters. Together, these changes reduce beer purchases by 54.4\%. Average ABV rises from 4.41\% to 4.59\%, but pure alcohol purchases fall from 20.84 to 9.88 ml per household-week.

\begin{table}[!htb]
\centering
\normalsize
\caption{Effects of Minimum Unit Pricing at 65 Pence}
\label{tab:minimum_price}
\begin{tabular*}{\linewidth}{@{\extracolsep{\fill}}lcccc@{}}
\toprule
Outcome & Historical & Minimum price & Change & SE \\
\midrule
Consumer surplus & 1.110 & 0.894 & $-0.217$ & 0.012 \\
Profit & 0.283 & 0.307 & $\phantom{-}0.023$ & 0.011 \\
Duty revenue & 0.391 & 0.185 & $-0.206$ & 0.023 \\
Total surplus & 1.785 & 1.385 & $-0.399$ & 0.023 \\
Beer (liters) & 0.472 & 0.215 & $-0.257$ & 0.027 \\
Pure alcohol (ml) & 20.841 & 9.883 & $-10.958$ & 1.191 \\
Average ABV (\%) & 4.414 & 4.593 & $\phantom{-}0.179$ & 0.014 \\
Packs purchased & 0.257 & 0.215 & $-0.042$ & 0.004 \\
Liters per pack & 1.836 & 0.999 & $-0.836$ & 0.093 \\
Expenditure & 0.916 & 0.679 & $-0.237$ & 0.059 \\
\bottomrule
\end{tabular*}
\par\smallskip
\begin{minipage}{\linewidth}
\footnotesize
\textbf{Note.} Pooled RDI estimates, 2015--2019. Amounts (in pounds) and purchases are per household-week. Total surplus sums consumer surplus, profit and duty revenue excluding VAT. ABV is volume-weighted. Changes use unrounded values and are in percentage points for ABV. SE is the standard error of the change from 200 joint draws of demand parameters. One unit is 10 ml of pure alcohol. The historical duty schedule applies throughout.
\end{minipage}
\end{table}

Consumer surplus falls by \pounds0.217 per household-week. The fall in purchases reduces duty revenue by \pounds0.206 per household-week. Estimated profit rises by \pounds0.023. Total surplus falls by 22.4\%. The policy reduces alcohol consumption from beer substantially at the cost of a large drop in tax revenue and a large drop in consumer surplus. Holding consumption of other alcoholic beverages and on-trade beer fixed, the policy yields a net social gain if the external cost of alcohol consumption exceeds 36.4 pence per unit.

\subsubsection{Policy Comparison}\label{sec:application_policy_comparison}

\begin{figure}[htbp]
\centering
\includegraphics[width=0.93\textwidth]{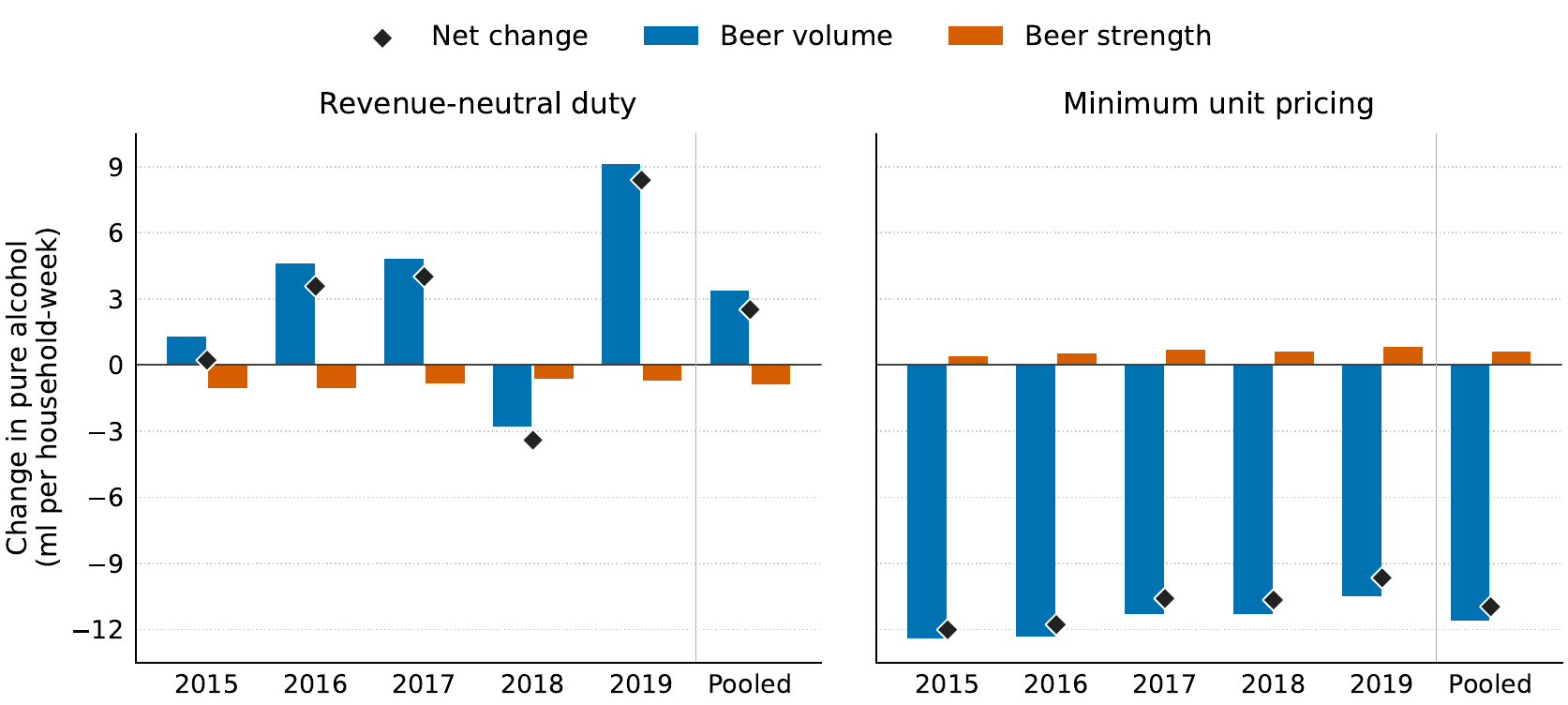}
\caption{Changes in pure alcohol purchases under both reforms.}
\label{fig:quadratic_alcohol}
\figurenote{Bars decompose the change into beer volume and strength effects, holding the other factor at its mean across equilibria. Diamonds show the net change in ml per household-week.}
\end{figure}

Under both policies, the change in beer volume more than offsets the change in strength (\Cref{fig:quadratic_alcohol}). Under the duty reform, the switch to weaker beers reduces pure alcohol purchases by 0.87 ml per household-week, while the increase in volume adds 3.38 ml. Under minimum unit pricing, the fall in volume reduces pure alcohol purchases by 11.57 ml, while the switch to stronger beers adds 0.61 ml.

Under minimum unit pricing, households buy 13.47 ml less pure alcohol per week than under the duty reform (standard error 1.69 ml). Consumer surplus is \pounds0.254 lower per household-week and duty revenue is \pounds0.206 lower.

\newpage
\section{Conclusion} \label{sec:conclusion}

Regularized demand inversion provides finite estimates of product-market demand shocks by maximizing a penalized multinomial log-likelihood. The procedure is computationally fast and accommodates sampling zeros. Our finite-sample recovery bounds yield a rate-balancing choice of the penalty parameter. We show that the resulting GMM estimator is consistent and first-order asymptotically equivalent to the feasible BLP estimator. Monte Carlo simulations show substantial reductions in parameter estimation error relative to GLS when sampling zeros are prevalent.

Our application to the London beer market shows that the treatment of sampling zeros matters even for products with positive observed shares. Across the same 26,701 product-weeks with positive sales, the estimated mean own-price elasticity is $-1.28$ when zeros are excluded from estimation and $-3.28$ when they are retained using RDI. Thus, the treatment of sampling zeros can substantially affect estimated demand even for products with positive observed sales.

\clearpage
\appendix
\section{Proofs}\label{sec:proofs}

We first establish pointwise existence and uniqueness. We then derive bounds on the derivatives of log shares and use these bounds to establish the stability of demand inversion with respect to changes in shares and regularization. Combining these results with concentration inequalities for observed shares yields the finite-sample recovery bound and uniform convergence. Finally, we use uniform bounds on the difference between the regularized and BLP moments to establish the GMM results.

\subsection{Proofs in \texorpdfstring{\Cref{sec:model}}{Section \ref*{sec:model}}}

\begin{proof}[\textbf{Proof of \Cref{prop:regularized_inverse_well_defined}}]
Fix $(x,\theta)$. For every \(s\in\Delta^J\), $-L_s^{\mathrm R}$ is continuous and coercive because $-L_s^{\mathrm R}(x,\xi;\theta,\lambda_{N,J})\geq \frac{\lambda_{N,J}}{2}\|\xi\|_2^2$. Hence \(\mathcal A_N(x,\theta,s)\) is nonempty and compact.

Now let \(s\in\operatorname{int}(\Delta^J)\), write \(\xi^*=\xi^{\mathrm{BLP}}(x,\theta,s)\), and suppress \((x,\theta)\). Then $\xi^*$ is the unique global maximizer of $L_s$. The nonsingular inside-share Jacobian and global injectivity give a unique continuous inverse near \(s\). For any sequence $(\xi_n)$ such that $L_s(\xi_n)\to L_s(\xi^*)$, Pinsker's inequality gives $\sigma(\xi_n)\to s$, and continuity of the inverse then gives $\xi_n\to\xi^*$. Thus, for every $r>0$,
\begin{equation}\label{eq:derived_global_separation}
 L_s(\xi^*)-\sup_{\|\xi-\xi^*\|_\infty\geq r}L_s(\xi)>0.
\end{equation}

At $\xi^*$, differentiation using $\sigma(\xi^*)=s$ and $\sum_{j\in\mathcal J}\sigma_j(\xi)=1$ gives
\begin{equation}\label{eq:information_identity_new}
 -\partial_{\xi\xi'}^2L_s(\xi^*) =\left[\partial_\xi\sigma(\xi^*)\right]^{\mathsf T} \operatorname{diag}(s_0^{-1},\ldots,s_J^{-1})
\partial_\xi\sigma(\xi^*).
\end{equation}
The matrix is positive definite because the inside-share Jacobian is nonsingular. By continuity, the likelihood Hessian remains negative definite on a closed sup-norm ball of some radius $r>0$ around $\xi^*$. Therefore, $L_s^{\mathrm R}$ is strictly concave on this ball.

For any \(\widetilde\xi\in\mathcal A_N(x,\theta,s)\), we have $0\leq L_s(\xi^*)-L_s(\widetilde\xi) \leq\frac{\lambda_{N,J}}{2}\|\xi^*\|_2^2$. For sufficiently small \(\lambda_{N,J}>0\), \eqref{eq:derived_global_separation} implies \(\|\widetilde\xi-\xi^*\|_\infty<r\), so strict concavity gives uniqueness.

For nearby \(\theta\), global maximizers remain in this ball by continuity and the quadratic penalty. The implicit-function theorem then gives local continuous differentiability in \(\theta\).
\end{proof}

\begin{lemma}\label{lem:log_share_scores}
Suppose Assumptions~\ref{ass:market_shares}--\ref{ass:market_share_surjectivity} and \ref{ass:uniform_inverse_regularity:information} hold. There is a constant $C_0\geq C_\star$, depending only on $c,C,c_0,C_\star,r_0$, such that
\[
 \max_{k\in\mathcal J_+}\sum_{j\in\mathcal J_+}
 |\partial_{\xi_k}\log\sigma_j(x,\xi;\theta)|\leq C_0,\qquad
 \max_{k\in\mathcal J_+}|\partial_{\xi_k}\log\sigma_0(x,\xi;\theta)|
 \leq\frac{C_0}{J}
\]
uniformly over $x\in\mathcal X_J$, $s\in\mathcal S_J^+$, $\theta\in\Theta$, and $\|\xi-\xi^{\mathrm{BLP}}(x,\theta,s)\|_\infty\leq r_0$.
\end{lemma}

\begin{proof}
Fix $(x,s,\theta)$, write $\xi^*=\xi^{\mathrm{BLP}}(x,\theta,s)$ and suppress $(x,\theta)$. In this proof $\widetilde C$ denotes a positive constant that may increase between inequalities and depends only on $c,C,c_0,C_\star,r_0$.

\textbf{Step 1. Perturbing the share vector.} Starting from $s$, reduce one share by $\eta/J$ and increase another by the same amount, staying in $\mathcal S_J^+$. Let $s(u)$ linearly interpolate the two share vectors, $0 \leq u \leq 1$. Its BLP inverse $\xi(u)$ is continuously differentiable by the inverse-function theorem. Differentiating $\sigma(\xi(u))=s(u)$ and using \eqref{eq:information_identity_new} gives
\[
 \frac{\|\xi'(u)\|_2^2}{C_\star J}
 \leq\xi'(u)^{\mathsf T}H_{s(u)}(\xi(u))\xi'(u)
 =\sum_{j\in\mathcal J}\frac{s_j'(u)^2}{s_j(u)}
 \leq\frac{4\eta^2}{J\min\{c,c_0\}}.
\]
The first inequality follows from \Cref{ass:uniform_inverse_regularity:information} and symmetry. Taking square roots and integrating gives $\|\xi(1)-\xi^*\|_\infty\leq\int_0^1\|\xi'(u)\|_2\,du\leq\widetilde C\eta$.

\textbf{Step 2. Bounding directional derivatives.} Fix $k\in\mathcal J_+$ and $\|v\|_\infty=1$. Write $g_j(w)=\partial_{\xi_k}\log\sigma_j(\xi^*+wv)$ for $j\in\mathcal J$. For $|w|<r_0$, choose $\eta=a(r_0-|w|)$ with $a>0$ small enough that $\widetilde C a<1$ and $ar_0\leq\min\{c/4,1/8\}$. Then $\xi^*+wv$ lies strictly within $r_0$ of both inverses. For either fixed share vector $s'$, \Cref{ass:uniform_inverse_regularity:information} gives
\[
 \left|\sum_{j\in\mathcal J}s'_jg_j''(w)\right|
 =\left|\frac{d}{dw}\left[H_{s'}(\xi^*+wv)v\right]_k\right|
 \leq\frac{C_\star}{J}.
\]
Subtracting the two weighted sums gives $|g_i''(w)-g_j''(w)|\leq \frac{2C_\star}\eta$ for a transfer between $i$ and $j$.

For each inside product $j$, transfer $\eta/J$ from $j$ to the outside option if $Js_j\geq c/2+\eta$. Otherwise $j$ can receive $\eta/J$ since $Js_j+\eta<c/2+2\eta\leq c<2C$. Transfer this amount from the outside option if $s_0\geq c_0/2+\eta/J$.

If neither share can fall by $\eta/J$, the largest inside share satisfies $Js_\ell\geq1-s_0>1-c_0/2-\eta/J>c/2+\eta$ since $c+c_0\leq1$ and $\eta\leq1/8$. Thus $\ell\ne j$. Compare two transfers from $\ell$, one to $j$ and one to the outside option, each starting at $s$. By the triangle inequality, $|g_j''(w)-g_0''(w)|\leq4C_\star/\eta$ in all cases. Combining this with the weighted sum at $s$ gives $\max_{j\in\mathcal J}|g_j''(w)|\leq\frac{\widetilde C}{r_0-|w|}$.

\textbf{Step 3. The own derivative at the inverse.} Let $M=\partial_{\xi_k}\log\sigma_k(\xi^*)$. Take $v$ to be the $k$th unit vector and $h=\frac{r_0}2$. By \Cref{ass:connected_substitutes} and $\sum_j\sigma_j=1$, $g_k(w)\geq0$. Since $|g_k''|$ is bounded on $[0,h]$, linear interpolation between $g_k(0)=M$ and $g_k(h)\geq0$ gives $g_k(w)\geq(1-\frac wh)M-\widetilde C$ there. Write $\Delta_j=\log\sigma_j(\xi^*+hv)-\log s_j$. Integrating gives $\Delta_k=\int_0^h g_k(w)\,dw\geq\frac{hM}2-\widetilde C$.

At $\xi^*$, $\sum_{j\ne k}s_j|g_j(0)|=s_kM$ by substitution. Equation~\eqref{eq:information_identity_new} therefore gives
\[
 [H_s(\xi^*)]_{kk}=\sum_{j\in\mathcal J}s_jg_j(0)^2
 \leq s_kM^2+\frac{(s_kM)^2}{\min_{j\in\mathcal J}s_j}
 \leq\frac{\widetilde C M^2}{J}.
\]
Since $\partial_\xi L_s(\xi^*)=0$, Taylor's theorem and \Cref{ass:uniform_inverse_regularity:information} imply
\[
 \frac{c}{2J}\left(\exp(\Delta_k)-1-\Delta_k\right)
 \leq\sum_{j\in\mathcal J}s_j\left(\exp(\Delta_j)-1-\Delta_j\right)
 =L_s(\xi^*)-L_s(\xi^*+hv)
 \leq\frac{\widetilde C(1+M^2)}{J}.
\]
The equality uses $\sum_j s_j\exp(\Delta_j)=1$. After multiplying by $J$, the left-hand side grows at least exponentially in $M$ for large $M$, while the upper bound is quadratic. Thus $M\leq\widetilde C$.

\textbf{Step 4. Bounds throughout the neighborhood.} For any $\|v\|_\infty=1$ and $0\leq w<r_0$, Taylor expansion in both directions gives
\[
 0\leq g_k(w)\leq g_k(w)+g_k(-w)
 \leq 2M+2\widetilde C\int_0^w\frac{w-u}{r_0-u}\,du
 \leq 2M+2\widetilde C r_0.
\]
Continuity gives the same bound at $r_0$. Since $g_j(w)\leq0$ for $j\ne k$, $\sum_j s_jg_j(w)\leq s_kg_k(w)\leq\frac{\widetilde C}J$. The weighted sum vanishes at zero and its second derivative is bounded by $\frac{C_\star}J$. Expanding in both directions again gives $|\sum_j s_j(g_j(w)+g_j(-w))|\leq \frac{C_\star w^2}J$. Thus $\sum_j s_jg_j(w)\geq-\frac{\widetilde C}J$ and
\[
 \sum_{j\ne k}s_j|g_j(w)|=s_kg_k(w)-\sum_{j\in\mathcal J}s_jg_j(w)\leq\frac{\widetilde C}{J}.
\]
Use $s_j\geq \frac c{2J}$ for inside products and $s_0\geq \frac{c_0}2$ for the outside option.
\end{proof}

\begin{lemma}\label{lem:inverse_share_lipschitz}
Suppose Assumptions~\ref{ass:market_shares}--\ref{ass:market_share_surjectivity} and \ref{ass:uniform_inverse_regularity:information} hold. Uniformly over $x\in\mathcal X_J$, $s,s'\in\mathcal S_J^+$, and $\theta\in\Theta$,
\[
\|\xi^{\mathrm{BLP}}(x,\theta,s')-\xi^{\mathrm{BLP}}(x,\theta,s)\|_\infty
\leq C_\star C_0\left(J\max_{j\in\mathcal J_+}|s'_j-s_j|+|s'_0-s_0|\right).
\]
\end{lemma}

\begin{proof}
The set $\mathcal S_J^+$ is convex, so $s(u)=s+u(s'-s)$ belongs to it for $0\leq u\leq1$. Differentiating the likelihood first-order condition (FOC) at $\xi^{\mathrm{BLP}}(x,\theta,s(u))$ with respect to $u$ gives
\[
H_{s(u)}\!\left(x,\xi^{\mathrm{BLP}}(x,\theta,s(u));\theta\right)
\frac{d}{du}\xi^{\mathrm{BLP}}(x,\theta,s(u))
=\sum_{j\in\mathcal J}(s'_j-s_j)\partial_\xi\log\sigma_j\!\left(x,\xi^{\mathrm{BLP}}(x,\theta,s(u));\theta\right).
\]
By \Cref{lem:log_share_scores}, the maximum norm of the right-hand side (RHS) is at most $C_0\bigl(\max_{j\in\mathcal J_+}|s'_j-s_j|+\frac{|s'_0-s_0|}{J}\bigr)$. Multiply by the inverse information matrix, whose maximum-row-sum norm is at most $C_\star J$, and integrate from $u=0$ to $u=1$.
\end{proof}

\begin{lemma}\label{lem:local_regularized_inverse}
Suppose Assumptions~\ref{ass:market_shares}--\ref{ass:market_share_surjectivity}, \ref{ass:uniform_inverse_regularity:envelope}--\ref{ass:uniform_inverse_regularity:information}, and \ref{ass:finite_sample_tuning} hold. For \(x\in\mathcal X_J\), \(s\in\mathcal S_J^+\), and \(\theta\in\Theta\), let $\mathcal B=\{\xi\in\mathbb R^J:\|\xi-\xi^{\mathrm{BLP}}(x,\theta,s)\|_\infty\leq r_0\}$. The equation $\partial_\xi L_s^{\mathrm R}(x,\xi;\theta,\lambda_{N,J})=0$ has a unique solution $\xi_L\in\mathcal B$, which uniquely maximizes $L_s^{\mathrm R}$ on $\mathcal B$ and satisfies
\begin{equation}\label{eq:local_penalty_displacement}
\|\xi_L-\xi^{\mathrm{BLP}}(x,\theta,s)\|_\infty
\leq 2C_\star^2J\log J\lambda_{N,J}\leq\frac{r_0}{2}.
\end{equation}
For $\xi\in\mathcal B$,
\begin{equation}\label{eq:local_regularized_information_inverse}
H_s(x,\xi;\theta)\succeq\frac{1}{2C_\star J}I_J,
\qquad
\left\|\left(H_s(x,\xi;\theta)+\lambda_{N,J}I_J\right)^{-1}\right\|_\infty
\leq2C_\star J.
\end{equation}
Under Assumption~\ref{ass:uniform_inverse_regularity:separation}, $\xi_L$ is also the unique maximizer of $L_s^{\mathrm R}$ on $\mathbb R^J$.
\end{lemma}

\begin{proof}
Fix $(x,s,\theta)$ and write $\xi^*=\xi^{\mathrm{BLP}}(x,\theta,s)$. By \eqref{eq:information_identity_new}, $H_s(\xi^*)$ is symmetric and positive definite, so $\frac{1}{\lambda_{\min}(H_s(\xi^*))}=\|H_s(\xi^*)^{-1}\|_2\leq\|H_s(\xi^*)^{-1}\|_\infty\leq C_\star J$. The Hessian-Lipschitz bound and $r_0<\frac{1}{4C_\star^2}$ give the first inequality in \eqref{eq:local_regularized_information_inverse} throughout $\mathcal B$.

Define the map
\[
\Phi(\xi)=\xi+H_s(\xi^*)^{-1}\left(\partial_\xi L_s(x,\xi;\theta)-\lambda_{N,J}\xi\right).
\]
Since $H_s(\xi^*)$ is invertible, $\Phi(\xi)=\xi$ if and only if $\partial_\xi L_s^{\mathrm R}(x,\xi;\theta,\lambda_{N,J})=0$.

The Jacobian is $\partial_\xi\Phi(\xi)=-H_s(\xi^*)^{-1}(H_s(\xi)-H_s(\xi^*)+\lambda_{N,J}I_J)$. By \Cref{ass:finite_sample_tuning}, for $\xi\in\mathcal B$, $\|\partial_\xi\Phi(\xi)\|_\infty\leq C_\star^2r_0+C_\star J\lambda_{N,J}<\frac12$. For any $\xi,\xi'\in\mathcal B$, $\xi'+u(\xi-\xi')\in\mathcal B$ for $0\leq u\leq1$. Integrating the Jacobian along $u$ gives
\[
\|\Phi(\xi)-\Phi(\xi')\|_\infty=\left\|\int_0^1\partial_\xi\Phi\bigl(\xi'+u(\xi-\xi')\bigr)(\xi-\xi')\,du\right\|_\infty\leq\frac12\|\xi-\xi'\|_\infty,
\]
so $\Phi$ is a contraction.

Since $\partial_\xi L_s(x,\xi^*;\theta)=0$, $\|\Phi(\xi^*)-\xi^*\|_\infty\leq C_\star^2J\log J\lambda_{N,J}\leq \frac{r_0}{4}$. For $\xi\in\mathcal B$,
\[
\|\Phi(\xi)-\xi^*\|_\infty\leq\tfrac12\|\xi-\xi^*\|_\infty+C_\star^2J\log J\lambda_{N,J}\leq \frac{3r_0}{4}.
\]
Thus $\Phi$ maps $\mathcal B$ into itself. Banach's fixed-point theorem gives a unique fixed point $\xi_L$, which maximizes $L_s^{\mathrm R}$ on $\mathcal B$ by strict concavity. Setting $\xi=\xi_L$ in the first inequality gives \eqref{eq:local_penalty_displacement}.

Since $H_s(\xi)+\lambda_{N,J}I_J=H_s(\xi^*)(I_J-\partial_\xi\Phi(\xi))$, the Neumann series gives
\[
\left\|\left(H_s(\xi)+\lambda_{N,J}I_J\right)^{-1}\right\|_\infty\leq\frac{\|H_s(\xi^*)^{-1}\|_\infty}{1-\|\partial_\xi\Phi(\xi)\|_\infty}\leq2C_\star J.
\]
Under \Cref{ass:uniform_inverse_regularity:separation}, $\xi_L$ is also the unique global maximizer.
\end{proof}

\begin{proof}[\textbf{Proof of \Cref{lem:log_concavity_global_separation}}]
By \Cref{prop:regularized_inverse_well_defined}, a maximizer exists. Since each log-share is concave, the quadratic penalty makes $L_s^{\mathrm R}$ $\lambda_{N,J}$-strongly concave, so the maximizer is unique.

For \Cref{ass:uniform_inverse_regularity:separation}, let $s\in\mathcal S_J^+$. The point $\xi_L$ in \Cref{lem:local_regularized_inverse} solves the FOC and is therefore the global maximizer. By \eqref{eq:local_penalty_displacement}, $\|\xi-\xi_L\|_\infty\geq\frac{r_0}{2}$ whenever $\|\xi-\xi^{\mathrm{BLP}}(x,\theta,s)\|_\infty\geq r_0$. Strong concavity gives
\[
L_s^{\mathrm R}(x,\xi_L;\theta,\lambda_{N,J})-L_s^{\mathrm R}(x,\xi;\theta,\lambda_{N,J})
\geq\frac{\lambda_{N,J}}2\|\xi-\xi_L\|_2^2
\geq\frac{\lambda_{N,J}r_0^2}{8}.
\]
This bound is uniform in $(x,s,\theta)$.
\end{proof}

\begin{lemma}\label{lem:share_sampling_error}
Let $s^0\in\mathcal S_J$ and $Q\sim\operatorname{Multinomial}(N;s^0)$. Define $D_N:=J\max_{j\in\mathcal J_+}|\hat s_j-s_j^0|+|\hat s_0-s_0^0|$. There is a constant $C_1>0$, depending only on $C$, such that
\begin{equation}\label{eq:DN_moment}
 \mathbb E[D_N^2\mid N,s^0] \leq C_1\left(\frac{J\log J}{N} +\frac{J^2\log^2J}{N^2}\right).
\end{equation}
Moreover,
\begin{equation}\label{eq:positive_share_probability}
\sup_{s^0\in\mathcal S_J}\Pr(\hat s\notin\mathcal S_J^+\mid N,s^0)
\leq2J\exp\!\left(-\frac{cN}{12J}\right)
     +2\exp\!\left(-\frac{c_0N}{12}\right).
\end{equation}
\end{lemma}

\begin{proof}
Each $N\hat s_j$ is binomial with success probability $s_j^0$. For $j\in\mathcal J_+$, $s_j^0\leq\frac CJ$, so $\operatorname{Var}(\hat s_j\mid N,s^0)=\frac{s_j^0(1-s_j^0)}{N}\leq\frac{C}{NJ}$. Bernstein's inequality and a union bound over the inside products give, for $u\geq0$,
\[
\Pr\!\left(J\max_{j\in\mathcal J_+}|\hat s_j-s_j^0|>\sqrt{\frac{2CJ(\log J+u)}{N}}+\frac{2J(\log J+u)}{3N}\;\middle|\;N,s^0\right)\leq2\exp(-u).
\]
Integrating this bound gives
\[
\mathbb E\!\left[\left(J\max_{j\in\mathcal J_+}|\hat s_j-s_j^0|\right)^2\;\middle|\;N,s^0\right]\leq\frac{4CJ}{N}(\log J+2)+\frac{8J^2}{9N^2}(\log J+2)^2.
\]
The RHS is at most $C_1(\frac{J\log J}{N}+\frac{J^2\log^2J}{N^2})$. Also, $\mathbb E[(\hat s_0-s_0^0)^2\mid N,s^0]=\frac{s_0^0(1-s_0^0)}{N}\leq\frac{1}{4N}$. Combining these bounds and increasing $C_1$ if necessary gives \eqref{eq:DN_moment}.

The multiplicative Chernoff bound gives
\[
\Pr\!\left(\left|\frac{\hat s_j}{s_j^0}-1\right|>\frac12\;\middle|\;N,s^0\right)\leq2\exp\!\left(-\frac{Ns_j^0}{12}\right),\qquad j\in\mathcal J.
\]
If $\left|\frac{\hat s_j}{s_j^0}-1\right|\leq\frac12$ for every $j\in\mathcal J$, then $\hat s\in\mathcal S_J^+$. A union bound, $s_j^0\geq\frac cJ$ for inside products, and $s_0^0\geq c_0$ give \eqref{eq:positive_share_probability}.
\end{proof}

\begin{proof}[\textbf{Proof of \Cref{thm:finite_sample_regularized_inverse_recovery}}]
Fix $s^0\in\mathcal S_J$ and condition on $(N,s^0)$ throughout. Suppress $(x,\theta)$ and write $\xi^*=\xi^{\mathrm{BLP}}(s^0)$. The bounds hold uniformly over $x,\theta$ and $\widetilde\xi\in\mathcal A_N(x,\theta,\hat s)$.

\textbf{Shares inside the regularity region.} For $s\in\mathcal S_J^+$, let $s(u)=(1-u)s^0+us$ and $\xi(u)=\xi^{\mathrm{BLP}}(s(u))$. Differentiating $\sigma_j(\xi(u))=s_j(u)$ and using \eqref{eq:information_identity_new} gives
\[
 \xi'(u)^{\mathsf T}H_{s(u)}(\xi(u))\xi'(u)
 =\sum_{j\in\mathcal J}\frac{(s_j-s_j^0)^2}{s_j(u)}.
\]
The smallest eigenvalue of $H_{s(u)}(\xi(u))$ is at least $\frac1{C_\star J}$ by \Cref{ass:uniform_inverse_regularity:information}. Since $s_j(u)\geq(1-u)s_j^0$ and $\int_0^1(1-u)^{-1/2}du=2$, integration gives
\[
 \frac1J\|\xi^{\mathrm{BLP}}(s)-\xi^*\|_2^2
 \leq 4C_\star\sum_{j\in\mathcal J}\frac{(s_j-s_j^0)^2}{s_j^0}.
\]
On $\hat s\in\mathcal S_J^+$, take $s=\hat s$, so $\xi(1)=\xi^{\mathrm{BLP}}(\hat s)$. By \Cref{ass:uniform_inverse_regularity:separation}, every global maximizer $\widetilde\xi$ lies within sup-norm distance $r_0$ of $\xi(1)$. Throughout this ball, \Cref{ass:uniform_inverse_regularity:information} and symmetry imply that the smallest eigenvalue of $H_{\hat s}$ is at least $\frac{1}{C_\star J}-\frac{C_\star r_0}{J}\geq\frac{1}{2C_\star J}$. Subtracting the FOCs at $\widetilde\xi$ and $\xi(1)$ gives
\[
 \left(\int_0^1 H_{\hat s}\bigl(\xi(1)+u(\widetilde\xi-\xi(1))\bigr)\,du+\lambda_{N,J}I_J\right)
 (\widetilde\xi-\xi(1))=-\lambda_{N,J}\xi(1).
\]
The path in the integral stays in the ball. Hence, by \Cref{ass:uniform_inverse_regularity:envelope},
\[
 \frac{\|\widetilde\xi-\xi(1)\|_2}{\sqrt J}
 \leq\frac{\lambda_{N,J}}{\frac{1}{2C_\star J}+\lambda_{N,J}}\frac{\|\xi(1)\|_2}{\sqrt J}
 \leq 2C_\star^2J\lambda_{N,J}\log J.
\]
The triangle inequality gives the first two terms since $\mathbb E\sum_{j\in\mathcal J}\frac{(\hat s_j-s_j^0)^2}{s_j^0} =\frac1N\sum_{j\in\mathcal J}(1-s_j^0)=\frac JN$.

\textbf{Shares outside the regularity region.} When $\hat s\notin\mathcal S_J^+$, the BLP inverse may be undefined and the local curvature bound need not apply. We therefore construct a nearby $r\in\mathcal S_J^+$ whose inverse satisfies the uniform envelope bound and whose expected likelihood loss relative to $\hat s$ is small.

Let $q_j$ be $\hat s_j$ truncated to $[s_j^0/2,2s_j^0]$ and let $a=\sum_{j\in\mathcal J}q_j$. If $a>1$, take the convex combination of $q$ and $s^0/2$ whose entries sum to one. If $a<1$, use $2s^0$ in place of $s^0/2$. Denote the resulting vector by $r$, with $r=q$ if $a=1$. Then $s_j^0/2\leq r_j\leq2s_j^0$, so $r\in\mathcal S_J^+$. The weight on the second vector is at most $2|a-1|$, giving $|r_j-q_j|\leq3s_j^0|a-1|$.

Write $\operatorname{KL}(\hat s\|r)=\sum_{j:\hat s_j>0}\hat s_j\log(\hat s_j/r_j)$. Since $(a-1)^2\leq\sum_j(q_j-\hat s_j)^2/s_j^0$ by Cauchy--Schwarz, $\log u\leq u-1$ gives
\[
 \operatorname{KL}(\hat s\|r)\leq\sum_{j\in\mathcal J}\frac{(\hat s_j-r_j)^2}{r_j}
 \leq40\sum_{j\in\mathcal J}\frac{(\hat s_j-q_j)^2}{s_j^0}.
\]
The summand vanishes when $\hat s_j\in[s_j^0/2,2s_j^0]$. The probability of leaving this interval is at most $2\exp(-Ns_j^0/8)$ by the binomial Chernoff bounds. For $Ns_j^0\geq1$, the binomial fourth central moment satisfies $\mathbb E[(\hat s_j-s_j^0)^4]\leq 3(s_j^0/N)^2+s_j^0/N^3\leq4(s_j^0/N)^2$. Cauchy--Schwarz therefore gives $\mathbb E\!\left[\frac{(\hat s_j-q_j)^2}{s_j^0}\right] \leq\frac{3}{N}\exp\!\left(-\frac{Ns_j^0}{16}\right)$. For $Ns_j^0<1$ the same bound follows from $\mathbb E[(\hat s_j-s_j^0)^2]\leq s_j^0/N$. Summing over $j$ and using $s_j^0\geq16\kappa/J$ gives $\mathbb E[\operatorname{KL}(\hat s\|r)]\leq\frac{120(J+1)}{N}\exp(-\kappa N/J)$.

By optimality of $\widetilde\xi$ and $L_{\hat s}(\widetilde\xi)\leq\sum_{j:\hat s_j>0}\hat s_j\log\hat s_j$,
\[
 \frac1J\|\widetilde\xi-\xi^*\|_2^2
 \leq\frac2J\left(\|\xi^*\|_2^2+\|\xi^{\mathrm{BLP}}(r)\|_2^2\right)
 +\frac{4}{J\lambda_{N,J}}\operatorname{KL}(\hat s\|r).
\]
Both squared norms are at most $JC_\star^2\log^2 J$ by \Cref{ass:uniform_inverse_regularity:envelope}. A union bound gives $\Pr(\hat s\notin\mathcal S_J^+)\leq\min\{1,2(J+1)\exp(-\kappa N/J)\}$. Multiplying the last display by $\mathbf1\{\hat s\notin\mathcal S_J^+\}$ and taking expectations gives the last two terms. The bounds depend only on $\hat s$ and $s^0$, so they hold after taking the supremum over $x,\theta,\widetilde\xi$ before expectation. This supremum is measurable because $\hat s$ has finite support conditional on $(N,s^0)$.
\end{proof}

\subsection{Proofs in \texorpdfstring{\Cref{sec:large_sample}}{Section \ref*{sec:large_sample}}}\label{app:large_sample_proofs}

\begin{proof}[\textbf{Proof of \Cref{cor:regularized_inverse_rate}}]
By \Cref{ass:inverse_consistency_rates}, $J(1+\log J)\lambda_{N,J}\to0$, so \Cref{ass:finite_sample_tuning} holds eventually. By \eqref{eq:positive_share_probability}, $\hat s\in\mathcal S_J^+$ with probability approaching one uniformly in $s^0$. On this event, \Cref{lem:local_regularized_inverse} gives uniqueness for all $(x,\theta)$. By \Cref{lem:inverse_share_lipschitz} and \eqref{eq:local_penalty_displacement}, the sup-norm error is at most $C_\star C_0D_N+2C_\star^2J\log J\lambda_{N,J}$. The rate follows from \eqref{eq:DN_moment}, Markov's inequality and \Cref{ass:inverse_consistency_rates}.
\end{proof}

\begin{lemma}\label{lem:uniform_share_event}
Under Assumptions~\ref{ass:large_product_array:sampling}, \ref{ass:large_product_array:design_coverage}--\ref{ass:large_product_array:rate}, and \ref{ass:large_sample_model},
\[
\begin{aligned}
 \Pr(\mathcal E_T^c)\leq{}&
 \Pr\!\left(s_t^0\notin\mathcal S_{J_t}\text{ for some }t\leq T\right)\\
 &+2TJ_{\max,T}\exp\!\left(-\frac{cN_{\min,T}}{12J_{\max,T}}\right)
 +2T\exp\!\left(-\frac{c_0N_{\min,T}}{12}\right)\longrightarrow0.
\end{aligned}
\]
\end{lemma}

\begin{proof}
For $s_t^0\in\mathcal S_{J_t}$, \eqref{eq:positive_share_probability} in \Cref{lem:share_sampling_error} bounds $\Pr(\hat s_t\notin\mathcal S_{J_t}^+\mid s_t^0)$. Taking expectations and a union bound over markets gives the result.
\end{proof}

\begin{lemma}\label{lem:regularized_gmm_approximation}
Suppose Assumptions~\ref{ass:large_product_array}--\ref{ass:regularization_sequence} hold. For all sufficiently large $T$, on $\mathcal E_T$, uniformly over $t\leq T$ and $\theta\in\Theta$,
\[
 \|\xi_{N_t}^{\mathrm R}(x_t,\theta,\hat s_t)
       -\xi^{\mathrm{BLP}}(x_t,\theta,\hat s_t)\|_\infty
 \leq 2C_\star^2J_t\log J_t\lambda_{N_t,J_t}.
\]
Moreover,
\[
 \sup_{\theta\in\Theta}\|G_T^{\mathrm R}(\theta)-G_T^{\mathrm{BLP}}(\theta)\|_2
 =
 \begin{cases}
 O_p\!\left(\frac{J_{\max,T}\log J_{\max,T}}{N_{\min,T}}\right)
 &\text{under Assumption~\ref{ass:regularization_sequence:baseline}},\\[4pt]
 o_p(T^{-1/2})
 &\text{under Assumption~\ref{ass:regularization_sequence:balanced}}.
 \end{cases}
\]
\end{lemma}

\begin{proof}
Under \Cref{ass:regularization_sequence:baseline}, $\max_t J_t\log J_t\,\lambda_{N_t,J_t}\leq C_\lambda\frac{J_{\max,T}\log J_{\max,T}}{N_{\min,T}}=o(1)$. For the market-specific choice in \Cref{ass:regularization_sequence:balanced}, \eqref{eq:rate_balancing_scale} gives
\[
 N_t\lambda_{N_t,J_t}\leq C_\lambda\left(\frac{N_t}{J_t\log J_t}\right)^{2/3}
 \exp\!\left(-\frac{\kappa N_t}{3J_t}\right)
 \leq\widetilde C\exp\!\left(-\frac{\kappa N_{\min,T}}{6J_{\max,T}}\right)
 =o(T^{-1/2}).
\]
The second inequality uses boundedness of $u^{2/3}\exp(-\kappa u/6)$ for $u>0$. The same argument applies to $N_t\lambda_{N_t,J_t}=\bar N\lambda^\star_{\bar N,\bar J}$ since $\frac{\bar N}{\bar J}\geq\frac{N_{\min,T}}{J_{\max,T}}$. By \Cref{ass:large_product_array:rate}, $\log T=o(N_{\min,T}/J_{\max,T})$, so the exponential bound is $o(T^{-1/2})$ for any fixed $\kappa>0$. The same assumption gives $\max_t J_t\log J_t/N_t=o(1)$. Thus $\max_t J_t\log J_t\,\lambda_{N_t,J_t}=o(T^{-1/2})$ under the rate-balancing scale.

In both cases, \Cref{ass:finite_sample_tuning} holds in every market for all sufficiently large $T$. On $\mathcal E_T$, \Cref{lem:local_regularized_inverse} gives the first bound. Multiplying by the instruments and summing gives
\[
 \sup_{\theta\in\Theta}\|G_T^{\mathrm R}(\theta)-G_T^{\mathrm{BLP}}(\theta)\|_2
 \leq 2C_\star^2\left(\frac1{M_T}\sum_{t=1}^T\sum_{j\in\mathcal J_{t,+}}\|z_{jt}\|_2\right)
 \max_{t\leq T}J_t\log J_t\lambda_{N_t,J_t}.
\]
The average instrument norm is $O_p(1)$ by \Cref{ass:large_product_array:instruments} and Markov's inequality. The bounds hold with probability approaching one by \Cref{lem:uniform_share_event}.
\end{proof}

For the next two proofs, write $Q_T(\theta)=G_T^{\mathrm{BLP}}(\theta)^{\mathsf T}W_TG_T^{\mathrm{BLP}}(\theta)$. The triangle inequality gives
\begin{equation}\label{eq:gmm_norm_comparison}
 \sup_{\theta\in\Theta}\left|\|W_T^{1/2}G_T^{\mathrm R}(\theta)\|_2-\sqrt{Q_T(\theta)}\right|
 \leq\|W_T^{1/2}\|_2\sup_{\theta\in\Theta}
 \|G_T^{\mathrm R}(\theta)-G_T^{\mathrm{BLP}}(\theta)\|_2.
\end{equation}

\begin{proof}[\textbf{Proof of \Cref{thm:regularized_gmm_consistency}}]
By \eqref{eq:gmm_norm_comparison}, \Cref{lem:regularized_gmm_approximation} and \Cref{ass:blp_an:weights,ass:blp_an:uniform_convergence}, both weighted moment norms converge uniformly in probability to $\sqrt Q$. With probability tending to one, each estimator minimizes its norm on $\Theta$ since $\Pr(\mathcal E_T)\to1$. Compactness of $\Theta$, continuity of $\sqrt Q$ and \Cref{ass:blp_an:identification} therefore imply consistency of any measurable selections by Theorem~2.1 of \citet{newey1994large}.
\end{proof}

\begin{proof}[\textbf{Proof of \Cref{thm:regularized_gmm_normality}}]
We compare the two GMM objective functions. The argument requires differentiability only of the feasible BLP moments. Under either rate in the theorem, \Cref{lem:regularized_gmm_approximation} and \Cref{ass:blp_an:weights} imply that the RHS of \eqref{eq:gmm_norm_comparison} is $o_p(T^{-1/2})$. Since $\widehat\theta_T^{\mathrm R}$ minimizes the regularized GMM objective,
\[
 0\leq\sqrt{Q_T(\widehat\theta_T^{\mathrm R})}
 -\sqrt{Q_T(\widehat\theta_T^{\mathrm{BLP}})}
 \leq 2\sup_{\theta\in\Theta}\left|\|W_T^{1/2}G_T^{\mathrm R}(\theta)\|_2-\sqrt{Q_T(\theta)}\right|.
\]
By \Cref{ass:blp_an:weights,ass:blp_an:jacobian}, $Q_T(\widehat\theta_T^{\mathrm{BLP}})\leq Q_T(\theta_0)=O_p(T^{-1})$. Hence both square roots are $O_p(T^{-1/2})$. Multiplying their difference by their sum gives $Q_T(\widehat\theta_T^{\mathrm R})-Q_T(\widehat\theta_T^{\mathrm{BLP}})=o_p(T^{-1})$.

Let $\Delta_T=\widehat\theta_T^{\mathrm R}-\widehat\theta_T^{\mathrm{BLP}}$. By consistency, both estimators lie in $\mathcal N_0$ with probability approaching one. Integrating the BLP Jacobian along the line between them gives
\[
 G_T^{\mathrm{BLP}}(\widehat\theta_T^{\mathrm R})-G_T^{\mathrm{BLP}}(\widehat\theta_T^{\mathrm{BLP}})
 =\left[\int_0^1\partial_\theta G_T^{\mathrm{BLP}}(\widehat\theta_T^{\mathrm{BLP}}+u\Delta_T)\,du\right]\Delta_T
 =(\Gamma_0+o_p(1))\Delta_T.
\]
The last equality follows from \Cref{ass:blp_an:jacobian} and continuity of $\Gamma$. The Jacobian at $\widehat\theta_T^{\mathrm{BLP}}$ also converges to $\Gamma_0$. Since $\|G_T^{\mathrm{BLP}}(\widehat\theta_T^{\mathrm{BLP}})\|_2=O_p(T^{-1/2})$, the BLP FOC gives
\[
 \Gamma_0^{\mathsf T}W_TG_T^{\mathrm{BLP}}(\widehat\theta_T^{\mathrm{BLP}})
 =\left(\Gamma_0-\partial_\theta G_T^{\mathrm{BLP}}(\widehat\theta_T^{\mathrm{BLP}})\right)^{\mathsf T}W_TG_T^{\mathrm{BLP}}(\widehat\theta_T^{\mathrm{BLP}})
 =o_p(T^{-1/2}).
\]
Expanding the difference in $Q_T$ therefore gives
\[
 \Delta_T^{\mathsf T}(\Gamma_0^{\mathsf T}W\Gamma_0+o_p(1))\Delta_T
 +o_p(T^{-1/2})\|\Delta_T\|_2=o_p(T^{-1}).
\]
The matrix $\Gamma_0^{\mathsf T}W\Gamma_0$ is positive definite by \Cref{ass:blp_an:weights,ass:blp_an:jacobian}. Multiplying by $T$ and using $2ab\leq a^2+b^2$ to absorb the linear term gives $\sqrt T\|\Delta_T\|_2=o_p(1)$.

Finally, integrating the BLP Jacobian from $\theta_0$ to $\widehat\theta_T^{\mathrm{BLP}}$ gives the same limit $\Gamma_0$ for the integral. Substituting this expansion in the BLP FOC and using $\sqrt T G_T^{\mathrm{BLP}}(\theta_0)=O_p(1)$ yields
\[
 \sqrt T(\widehat\theta_T^{\mathrm{BLP}}-\theta_0)
 =-(\Gamma_0^{\mathsf T}W\Gamma_0)^{-1}\Gamma_0^{\mathsf T}W
 \sqrt T\,G_T^{\mathrm{BLP}}(\theta_0)+o_p(1).
\]
The moment CLT in \Cref{ass:blp_an:jacobian} and first-order equivalence give the stated limit for $\widehat\theta_T^{\mathrm R}$.
\end{proof}

\begin{proof}[\textbf{Proof of \Cref{thm:regularized_gmm_variance}}]
By \Cref{lem:uniform_share_event,thm:regularized_gmm_normality}, with probability approaching one, $\mathcal E_T$ holds and both estimators lie in $\mathcal N_0$. Work on this event. Since the BLP inverse at the fitted shares equals $\widehat\xi_t^{\mathrm R}$, \Cref{lem:regularized_gmm_approximation} gives
\[
 \max_t\|\xi^{\mathrm{BLP}}(x_t,\widehat\theta_T^{\mathrm R},\widehat s_t^{\mathrm R})-\xi^{\mathrm{BLP}}(x_t,\widehat\theta_T^{\mathrm R},\hat s_t)\|_\infty
 \leq 2C_\star^2\max_t J_t\log J_t\,\lambda_{N_t,J_t}=o(T^{-1/2})
\]
under either rate in \Cref{thm:regularized_gmm_normality}. For sufficiently large $T$, this bound is less than $r$. Applying \Cref{ass:variance_estimation:jacobian} with $s=\hat s_t$ and $s'=\widehat s_t^{\mathrm R}$ gives
\[
 \|\widehat\Gamma_T-\partial_\theta G_T^{\mathrm{BLP}}(\widehat\theta_T^{\mathrm R})\|_2
 \leq 2C_\star^2 C_2\left(\frac1{M_T}\sum_{t,j}\|z_{jt}\|_2\right)
 \max_t J_t\log J_t\,\lambda_{N_t,J_t}=o_p(T^{-1/2}),
\]
since the average instrument norm is $O_p(1)$ by \Cref{ass:large_product_array:instruments}. Consistency of $\widehat\theta_T^{\mathrm R}$, \Cref{ass:blp_an:jacobian} and continuity of $\Gamma$ give $\widehat\Gamma_T\xrightarrow{p}\Gamma_0$.

At the observed shares, integrate the BLP Jacobian between the two estimates. The first bound in \Cref{ass:variance_estimation:jacobian} and \Cref{thm:regularized_gmm_normality} give
\[
 \max_{t,j}|\widehat\xi_{jt}^{\mathrm R}-\widehat\xi_{jt}^{\mathrm{BLP}}|
 \leq 2C_\star^2\max_t J_t\log J_t\,\lambda_{N_t,J_t}
 +C_2\|\widehat\theta_T^{\mathrm R}-\widehat\theta_T^{\mathrm{BLP}}\|_2
 =o_p(T^{-1/2}).
\]
Thus
\[
 \frac1{\sqrt T}\sum_t\|h_{t,T}^{\mathrm R}-h_{t,T}^{\mathrm{BLP}}\|_2
 \leq\sqrt T\left(\frac1{M_T}\sum_{t,j}\|z_{jt}\|_2\right)
 \max_{t,j}|\widehat\xi_{jt}^{\mathrm R}-\widehat\xi_{jt}^{\mathrm{BLP}}|=o_p(1).
\]
Under \Cref{ass:variance_estimation:covariance}, $\sqrt{v^{\mathsf T}\widehat\Omega_T^a v}$ is the Euclidean norm of $K_T^{1/2}(v^{\mathsf T}h_{t,T}^a)_{t=1}^T/\sqrt T$. The triangle inequality and $\|K_T^{1/2}e_t\|_2=\sqrt{k_{tt,T}}$ for the $t$th unit vector $e_t$ give, uniformly over $\|v\|_2=1$,
\[
 \left|\sqrt{v^{\mathsf T}\widehat\Omega_T^{\mathrm R}v}-\sqrt{v^{\mathsf T}\widehat\Omega_T^{\mathrm{BLP}}v}\right|
 \leq \frac{\max_t\sqrt{k_{tt,T}}}{\sqrt T}\sum_t\|h_{t,T}^{\mathrm R}-h_{t,T}^{\mathrm{BLP}}\|_2=o_p(1).
\]
Since $\widehat\Omega_T^{\mathrm{BLP}}\xrightarrow{p}\Omega$, squaring gives $\widehat\Omega_T^{\mathrm R}\xrightarrow{p}\Omega$. The convergence of $\widehat V_T^{\mathrm R}$ follows by continuity since $\Gamma_0^{\mathsf T}W\Gamma_0$ is positive definite.

Assign arbitrary measurable values to the feasible BLP benchmark quantities on $\mathcal E_T^c$. Since $\Pr(\mathcal E_T^c)\to0$, the bounds established on $\mathcal E_T$ imply the stated convergence-in-probability conclusions.
\end{proof}

\section*{Acknowledgements}
\noindent This paper benefited from the use of generative AI tools to assist with language editing, \LaTeX{} formatting, computer coding, and checking proofs. All output was carefully reviewed by the authors. All substantive content, results, and any remaining errors are the authors' responsibility.

\noindent The use of Worldpanel by Numerator data does not imply the endorsement of Worldpanel by Numerator in relation to the data interpretation or analysis. All errors are our own.

\setlength{\bibsep}{0pt}
\setcitestyle{authoryear,round}
\singlespacing
\bibliographystyle{restud-local}
\bibliography{reference}

\end{document}


\title{Online Appendix\\[0.4em]\large Regularized Demand Inversion with Sampling Zeros}
\author{Ertian Chen \and Lars Nesheim}
\date{}
\maketitle

\onehalfspacing
\setcounter{equation}{\getrefnumber{eq:gmm_norm_comparison}}
\setcounter{lemma}{\getrefnumber{lem:regularized_gmm_approximation}}
\setcounter{proposition}{\getrefnumber{prop:regularized_inverse_well_defined}}
\appendix
\setcounter{section}{1}
\section{Logit Demand Systems}\label{app:logit_demand_systems}

We consider the following three logit demand systems. The utility adjustments $-\log J$ for logit and $-(1-\rho)\log J$ for nested logit correspond to the full-congestion specification of \citet[pp.~779--780]{ackerberg2005unobserved}. We use the full-congestion normalization to establish uniform bounds as the number of products grows. The Monte Carlo designs and empirical application use the conventional utility normalization. Let $\nu\in\operatorname{supp}(F)\subseteq\mathbb R^R$ denote consumer tastes. We suppress arguments other than $\nu$ in individual probabilities when there is no ambiguity.

\textbf{Simple logit.} The shares are
\begin{gather*}
\sigma_j(x,\xi;\beta)=\frac{\exp(x_j^{\mathsf T}\beta+\xi_j-\log J)}
{1+\sum_{k\in\mathcal J_+}\exp(x_k^{\mathsf T}\beta+\xi_k-\log J)}, \\
\sigma_0(x,\xi;\beta)=\frac{1}{1+\sum_{k\in\mathcal J_+}\exp(x_k^{\mathsf T}\beta+\xi_k-\log J)}.
\end{gather*}

\textbf{Random-coefficients logit.} Normalize $\nu$ so that $\mathbb E\nu=0$ and $\mathbb E[\nu\nu^{\mathsf T}]=I_R$. Individual inside utility is $x_j^{\mathsf T}\beta+x_j^{\mathsf T}\Sigma\nu+\xi_j-\log J+\varepsilon_{ij}$, and outside utility is $\varepsilon_{i0}$. The individual probabilities $\sigma_j(\nu;x,\xi,\theta)$ are given by the simple-logit formulas with $x_j^{\mathsf T}\beta$ replaced by $x_j^{\mathsf T}\beta+x_j^{\mathsf T}\Sigma\nu$, and aggregate shares are $\sigma_j(x,\xi;\theta)=\int\sigma_j(\nu;x,\xi,\theta)dF(\nu)$.

\textbf{Random-coefficients nested logit.} Place all inside goods in a purchase nest and keep the outside option separate. Let $\rho\in[0,\rho_{\max}]$, with $\rho_{\max}<1$, be the nesting parameter. With consumer-specific systematic utility $\delta_j(\nu)=x_j^{\mathsf T}\beta+x_j^{\mathsf T}\Sigma\nu+\xi_j-(1-\rho)\log J$, define
\[
D(\nu)=\sum_{k\in\mathcal J_+}\exp\left(\frac{\delta_k(\nu)}{1-\rho}\right),\quad
\sigma_{j|1}(\nu)=\frac{\exp\left(\frac{\delta_j(\nu)}{1-\rho}\right)}{D(\nu)},\quad
\sigma_{\mathrm{buy}}(\nu)=\frac{D(\nu)^{1-\rho}}{1+D(\nu)^{1-\rho}}.
\]
The individual probabilities are $\sigma_j(\nu)=\sigma_{j|1}(\nu)\sigma_{\mathrm{buy}}(\nu)$ and $\sigma_0(\nu)=1-\sigma_{\mathrm{buy}}(\nu)$, and aggregate shares are their integrals.

We verify the assumptions used in the main text in three steps. First, we derive common bounds on the inverse information matrix and the variation of the likelihood Hessian. Second, we bound the demand inverse and establish global separation for each specification. Finally, we derive the Jacobian bounds needed for variance estimation. With unbounded tastes, the main challenge is to obtain probability bounds that hold uniformly in the number of products.

\subsection{Common results}

The results below include simple and RC logit by setting $\rho=0$. They also apply to finite mixtures with type-specific nesting parameters, since the bounds depend only on $\rho_{\max}$. In the proofs below, $\widetilde C\geq1$ denotes finite upper-bound constants that may increase between inequalities and depend only on the share bounds and model restrictions. We write $D_\xi f(\xi)[w]:=\left.\frac{d}{du}f(\xi+uw)\right|_{u=0}$ for the directional derivative of $f$ in direction $w\in\mathbb R^J$, holding other arguments fixed.

\begin{lemma}\label{lem:logit_information}
For each of the three models, suppose that, at $\xi^{\mathrm{BLP}}(x,\theta,s)$,
\[
\frac{\int\sigma_j(\nu)\sigma_0(\nu)dF(\nu)}{s_j}\geq\eta>0,\qquad j\in\mathcal J_+,
\]
uniformly over $x\in\mathcal X_J$, $s\in\mathcal S_J^+$, and $\theta\in\Theta$. Then the inverse-information bound in \Cref{ass:uniform_inverse_regularity:information} holds.
\end{lemma}

\begin{proof}
Let $D_s$ be the $J\times J$ inside-share Jacobian at $\xi^{\mathrm{BLP}}(x,\theta,s)$ and let $s_+=(s_1,\ldots,s_J)^{\mathsf T}$. Differentiation of individual nested-logit probabilities gives
\begin{equation}\label{eq:logit_individual_derivatives}
\begin{gathered}
\partial_{\xi_k}\sigma_j(\nu)
=\sigma_j(\nu)\left(\frac{\mathbf1(j=k)}{1-\rho}
-\left(\frac{\rho}{1-\rho}+\sigma_{\mathrm{buy}}(\nu)\right)\sigma_{k|1}(\nu)\right),
\\
\partial_{\xi_k}\sigma_0(\nu)=-\sigma_0(\nu)\sigma_k(\nu).
\end{gathered}
\end{equation}
The inside Jacobian is symmetric, its off-diagonal entries are nonpositive, and its $j$th row sum is $\int\sigma_j(\nu)\sigma_0(\nu)dF(\nu)$. Since $s\in\mathcal S_J^+$, its diagonal-dominance margin satisfies
\[
 (D_s)_{jj}-\sum_{k\ne j}|(D_s)_{jk}|
 =\int\sigma_j(\nu)\sigma_0(\nu)dF(\nu)
 \geq\eta s_j\geq\frac{\eta c}{2J}.
\]
For any \(w\in\mathbb R^J\), choose \(j\) such that \(|w_j|=\|w\|_\infty\). Then
\[
\|D_sw\|_\infty
\geq
\left((D_s)_{jj}-\sum_{k\ne j}|(D_s)_{jk}|\right)\|w\|_\infty
\geq\frac{\eta c}{2J}\|w\|_\infty.
\]
Hence \(D_s\) is nonsingular and \(\|D_s^{-1}\|_\infty\leq\frac{2J}{\eta c}\).

Define $\Omega(s)=\operatorname{diag}(s_+)-s_+s_+^{\mathsf T}$. Equation~\eqref{eq:information_identity_new} gives
\[
H_s=D_s^{\mathsf T}\Omega(s)^{-1}D_s,\qquad
\Omega(s)^{-1}=\operatorname{diag}(s_+)^{-1}+\frac1{s_0}\mathbf1_J\mathbf1_J^{\mathsf T}.
\]
Since $D_s$ is symmetric and $\|\Omega(s)\|_\infty\leq2\max_{j\in\mathcal J_+}s_j\leq\frac{4C}{J}$, we have
\[
\|H_s^{-1}\|_\infty
=\|D_s^{-1}\Omega(s)D_s^{-1}\|_\infty
\leq\frac{16C}{\eta^2c^2}J.
\]
\end{proof}

\begin{lemma}\label{lem:logit_local_derivatives}
For each of the three models, the Hessian-Lipschitz bound in \Cref{ass:uniform_inverse_regularity:information} holds. For nested logit the constant may depend on $\rho_{\max}$.
\end{lemma}

\begin{proof}
Take $0<r_0\leq1$. Equation~\eqref{eq:logit_individual_derivatives} and $\sum_{k\in\mathcal J_+}\sigma_{k|1}(\nu)=1$ give
\[
 \sum_{k\in\mathcal J_+}|\partial_{\xi_k}\log\sigma_j(\nu)|
 \leq\frac{2}{1-\rho_{\max}},\qquad j\in\mathcal J.
\]
For $\|\xi-\xi^{\mathrm{BLP}}(x,\theta,s)\|_\infty\leq r_0$, let $\xi(u)=\xi^{\mathrm{BLP}}(x,\theta,s)+u(\xi-\xi^{\mathrm{BLP}}(x,\theta,s))$, $0\leq u\leq1$. Integrating along this path gives
\[
\begin{aligned}
 \left|\log\frac{\sigma_j(\nu;x,\xi,\theta)}
 {\sigma_j(\nu;x,\xi^{\mathrm{BLP}}(x,\theta,s),\theta)}\right|
 &\leq\int_0^1\sum_{k\in\mathcal J_+}
 |\partial_{\xi_k}\log\sigma_j(\nu;x,\xi(u),\theta)|
 |\xi_k-\xi_k^{\mathrm{BLP}}(x,\theta,s)|\,du
 \\
 &\leq\frac{2r_0}{1-\rho_{\max}}.
\end{aligned}
\]
Exponentiating and integrating against $F$, using the definition of $\xi^{\mathrm{BLP}}(x,\theta,s)$, yields
\begin{equation}\label{eq:logit_local_probability_comparison}
\widetilde C^{-1}s_j\leq\sigma_j(x,\xi;\theta)\leq\widetilde C s_j,\qquad j\in\mathcal J.
\end{equation}

Write $h_{jk}(\nu)=\partial_{\xi_k}\log\sigma_j(\nu)$, obtained from \eqref{eq:logit_individual_derivatives}. For $\|w\|_\infty\leq1$,
\[
D_\xi\sigma_{k|1}[w]
=\frac{\sigma_{k|1}}{1-\rho}\left(w_k-\sum_{\ell\in\mathcal J_+}\sigma_{\ell|1}w_\ell\right),
\qquad
D_\xi\sigma_{\mathrm{buy}}[w]
=\sigma_{\mathrm{buy}}\sigma_0\sum_{\ell\in\mathcal J_+}\sigma_{\ell|1}w_\ell.
\]
The product rule, together with $\sum_{\ell\in\mathcal J_+}|\partial_{\xi_\ell}\sigma_{k|1}|\leq\frac{2\sigma_{k|1}}{1-\rho}$ and $\sum_{\ell\in\mathcal J_+}|\partial_{\xi_\ell}\sigma_{\mathrm{buy}}|\leq\sigma_{\mathrm{buy}}$, gives
\[
|h_{jk}|+\sum_{\ell\in\mathcal J_+}\left(
|\partial_{\xi_\ell}h_{jk}|+
|D_\xi\partial_{\xi_\ell}h_{jk}[w]|
\right)
\leq\widetilde C(\mathbf1(j=k)+\sigma_{k|1}),\qquad j\in\mathcal J_+.
\]
For $j=0$, the RHS is $\widetilde C\sigma_k$.

Let $\mathbb E_j$ denote integration against $\frac{\sigma_j(\nu)}{\sigma_j(x,\xi;\theta)}dF(\nu)$. Equation~\eqref{eq:logit_local_probability_comparison} implies
\[
\sum_{j\in\mathcal J_+}s_j\mathbb E_j\sigma_{k|1}
\leq\widetilde C\int\sigma_{\mathrm{buy}}(\nu)\sigma_{k|1}(\nu)dF(\nu)
=\widetilde C\sigma_k(x,\xi;\theta)\leq\frac{2C\widetilde C^2}{J},
\quad
s_0\mathbb E_0\sigma_k\leq\frac{2C\widetilde C^2}{J}.
\]

To account for the dependence of the weights on $\xi$, write $\dot f=D_\xi f[w]$, $a=D_\xi\log\sigma_j(\nu)[w]$ and $f^\circ=f-\mathbb E_j f$. Differentiating the normalized weights gives
\[
 D_\xi(\mathbb E_j f)[w]=\mathbb E_j\dot f+\operatorname{Cov}_j(f,a).
\]
Applying this identity to $\mathbb E_j(fg)-\mathbb E_j f\,\mathbb E_j g$ yields
\[
 D_\xi\operatorname{Cov}_j(f,g)[w]
 =\operatorname{Cov}_j(\dot f,g)+\operatorname{Cov}_j(f,\dot g)
 +\mathbb E_j[f^\circ g^\circ a^\circ].
\]
The bounds above justify differentiation under the integral for the functions used below. Since $\partial_{\xi_k}\log\sigma_j(x,\xi;\theta)=\mathbb E_j h_{jk}$, we have
\[
\partial_{\xi_\ell\xi_k}^2\log\sigma_j(x,\xi;\theta)=\mathbb E_j\partial_{\xi_\ell}h_{jk}+\operatorname{Cov}_j(h_{jk},h_{j\ell}).
\]

Set $b_{jk}=\mathbf1(j=k)+\sigma_{k|1}(\nu)$ for inside goods and $b_{0k}=\sigma_k(\nu)$. Since $\|w\|_\infty\leq1$, the individual derivative bounds imply
\[
 |h_{jk}|+|\dot h_{jk}|\leq\widetilde C b_{jk},\qquad
 |a|+\sum_{\ell\in\mathcal J_+}(|h_{j\ell}|+|\dot h_{j\ell}|)\leq\widetilde C.
\]
These bounds hold pointwise in $\nu$. Centering at most doubles the second bound. Thus, for example,
\[
 \sum_{\ell\in\mathcal J_+}
 \left|\mathbb E_j[h_{jk}^\circ h_{j\ell}^\circ a^\circ]\right|
 \leq\widetilde C\mathbb E_j|h_{jk}^\circ|
 \leq\widetilde C\mathbb E_j b_{jk}.
\]
The same argument bounds the sums of absolute covariances involving $h_{jk},h_{j\ell}$ or their directional derivatives. For the expectation term, $|a^\circ|\leq\widetilde C$ and the individual bounds on $\partial_{\xi_\ell}h_{jk}$ and its directional derivative give
\[
 \sum_{\ell\in\mathcal J_+}\left(
 |\mathbb E_j\partial_{\xi_\ell}h_{jk}|+
 |D_\xi(\mathbb E_j\partial_{\xi_\ell}h_{jk})[w]|
 \right)\leq\widetilde C\mathbb E_j b_{jk}.
\]
Combining these bounds gives, for every $j\in\mathcal J$,
\[
\sum_{\ell\in\mathcal J_+}\left(
|\partial_{\xi_\ell\xi_k}^2\log\sigma_j(x,\xi;\theta)|
+|D_\xi\partial_{\xi_\ell\xi_k}^2\log\sigma_j(x,\xi;\theta)[w]|
\right)
\leq\widetilde C\mathbb E_j b_{jk}.
\]
Since $H_s=-\sum_{j\in\mathcal J}s_j\partial_{\xi\xi'}^2\log\sigma_j$, the triangle inequality and the preceding bounds give
\[
\begin{aligned}
\|D_\xi H_s[w]\|_\infty \leq\widetilde C\max_{k\in\mathcal J_+}
\left(s_k+\sum_{j\in\mathcal J_+}s_j\mathbb E_j\sigma_{k|1}
+s_0\mathbb E_0\sigma_k\right) \leq\frac{2C\widetilde C+4C\widetilde C^3}{J}.
\end{aligned}
\]
For $\xi,\xi'$ in the same ball, $\xi'+u(\xi-\xi')$ remains in that ball for $0\leq u\leq1$. Note that
\[
H_s(x,\xi;\theta)-H_s(x,\xi';\theta)
=\int_0^1 D_\xi H_s(x,\xi'+u(\xi-\xi');\theta)[\xi-\xi']\,du.
\]
For $\xi\ne\xi'$, take $w=\frac{\xi-\xi'}{\|\xi-\xi'\|_\infty}$. Then $\|w\|_\infty=1$ and $D_\xi H_s[\xi-\xi']=\|\xi-\xi'\|_\infty D_\xi H_s[w]$. Taking norms in the integral yields
\[
\begin{aligned}
\|H_s(x,\xi;\theta)-H_s(x,\xi';\theta)\|_\infty
&\leq\|\xi-\xi'\|_\infty\int_0^1\|D_\xi H_s(x,\xi'+u(\xi-\xi');\theta)[w]\|_\infty\,du\\
&\leq\frac{2C\widetilde C+4C\widetilde C^3}{J}\|\xi-\xi'\|_\infty.
\end{aligned}
\]
\end{proof}

\subsection{Model-specific results}

For each model below, choose a common $C_\star\geq1$ to dominate the derived inverse, derivative, and global recovery bounds, then choose $0<r_0<\frac{1}{4C_\star^2}$.

\subsubsection{Simple logit}\label{app:simple_logit}

\begin{proposition}\label{prop:simple_logit_verification}
Simple logit satisfies Assumptions~\ref{ass:market_shares}--\ref{ass:market_share_surjectivity}. Under Assumptions~\ref{ass:compact_parameter_spaces} and \ref{ass:finite_sample_tuning}, it satisfies Assumption~\ref{ass:uniform_inverse_regularity}, with constants uniform in $J$.
\end{proposition}

\begin{proof}
Assumptions~\ref{ass:market_shares}--\ref{ass:market_share_surjectivity} follow directly from the simple-logit formulas and the explicit inverse
\begin{equation*}
\xi_j^{\mathrm{BLP}}(x,\beta,s)=\log\left(\frac{Js_j}{s_0}\right)-x_j^{\mathsf T}\beta.
\end{equation*}
Under Assumption~\ref{ass:compact_parameter_spaces}, this inverse is uniformly bounded for $s\in\mathcal S_J^+$. Since the outside-overlap ratio is $s_0\geq\frac{c_0}{2}$, Lemmas~\ref{lem:logit_information} and \ref{lem:logit_local_derivatives} give \Cref{ass:uniform_inverse_regularity:information}. Log-concavity of the simple-logit shares and Assumption~\ref{ass:finite_sample_tuning} imply Assumption~\ref{ass:uniform_inverse_regularity:separation} by Lemma~\ref{lem:log_concavity_global_separation}.
\end{proof}

\subsubsection{Random-coefficients logit and nested logit}\label{app:rc_models}

We consider two cases: continuously distributed tastes and a finite mixture of consumer types.

In the continuous case, the coefficient vector is $\beta+\Sigma\nu$, where $\beta\in\mathbb R^K$ and $\Sigma\in\mathbb R^{K\times R}$ are parameters. The distribution $F$ is fixed. Thus $\beta$ is the mean coefficient vector and $\Sigma$ determines its covariance.

Fix $c_x\in(0,1]$ and $\alpha\geq0$. Define
\[
\mathcal D_J:=\left\{x\in\mathcal X^J:
\min_{j\in\mathcal J_+}\frac1J\sum_{k\in\mathcal J_+}
\mathbf1\!\left(\|x_k-x_j\|_2\leq h\sup_{u,v\in\mathcal X}\|u-v\|_2\right)
\geq c_xh^\alpha,\ \forall h\in(0,1]\right\}.
\]
At each fixed relative radius $h$, every product has a positive fraction of products with similar characteristics.

\begin{enumerate}[label=(RC\arabic*)]
\item\label{case:rc_logconcave} \textit{Log-concave tastes.} The distribution $F$ has a log-concave density on a compact convex support, or $\nu\sim\mathcal N(0,I_R)$.
\item\label{case:rc_lognormal} \textit{Lognormal tastes.} Let $Y_1,\ldots,Y_R$ be independent lognormal variables with fixed distributions and positive variances, and set $\nu_k=\frac{Y_k-\mathbb E Y_k}{\sqrt{\operatorname{Var}(Y_k)}}$. We take $\mathcal X_J=\mathcal D_J$, so all bounds below hold uniformly over $x\in\mathcal D_J$.
\item\label{case:rc_latent} \textit{Finite mixture.} There are $M$ types with probabilities $\pi_m\geq0$, where $\pi_M=1-\sum_{m=1}^{M-1}\pi_m$. Type $m$ has coefficient vector $\beta_m\in\mathbb R^K$ and nesting parameter $\rho_m\in[0,\rho_{\max}]$. Write $\sigma_j^{(m)}(x,\xi;\beta_m,\rho_m)$ for its nested-logit probability with utility index $x_j^{\mathsf T}\beta_m+\xi_j-(1-\rho_m)\log J$. Aggregate shares are
\[
\sigma_j(x,\xi;\theta)=\sum_{m=1}^M\pi_m\sigma_j^{(m)}(x,\xi;\beta_m,\rho_m),\qquad j\in\mathcal J.
\]
The parameters are $\pi_1,\ldots,\pi_{M-1}$, the type-specific coefficients $\beta_m$, and the nesting parameters $\rho_m$. For RC logit, set $\rho_m=0$ for every type.
\end{enumerate}

\begin{lemma}\label{lem:rc_probability_moments}
Suppose Assumption~\ref{ass:compact_parameter_spaces} holds and $\mathbb E(1+\|\nu\|_2)^\alpha<\infty$. For RC logit and RC nested logit with continuously distributed tastes and any $\varepsilon\in(0,\frac12)$, there is $C_\varepsilon\geq1$ such that, uniformly over $J$, $x\in\mathcal X^J$, $\theta\in\Theta$, and $\xi$ with $\varepsilon\leq\sigma_0(x,\xi;\theta)\leq1-\varepsilon$,
\begin{equation}\label{eq:rc_probability_lower_bound}
\sigma_j(x,\xi;\theta)\geq\int\sigma_j(\nu)\sigma_0(\nu)dF(\nu)
\geq\frac{\exp\left(\frac{\xi_j}{1-\rho}\right)}{C_\varepsilon J},\qquad j\in\mathcal J_+.
\end{equation}
If also $x\in\mathcal D_J$ and $\min_{j\in\mathcal J_+}J\sigma_j(x,\xi;\theta)\geq\varepsilon$, then
\begin{equation}\label{eq:rc_weighted_probability_bounds}
\frac{\exp\left(\frac{\xi_j}{1-\rho}\right)}{C_\varepsilon J}
\leq\sigma_j(x,\xi;\theta)\leq\frac{C_\varepsilon\exp\left(\frac{\xi_j}{1-\rho}\right)}{J},\qquad
\frac{\int\sigma_j(\nu)\sigma_0(\nu)dF(\nu)}{\sigma_j(x,\xi;\theta)}\geq\frac1{C_\varepsilon}.
\end{equation}
\end{lemma}

\begin{proof}
Set $U=\frac1J\sum_{j\in\mathcal J_+}\exp\left(\frac{\xi_j}{1-\rho}\right)$ and choose $B$ with $\Pr(\|\nu\|_2>B)<\frac\varepsilon2$. On $\|\nu\|_2\leq B$, compactness gives $|x_j^{\mathsf T}\beta+x_j^{\mathsf T}\Sigma\nu|\leq\widetilde C$, and hence $\widetilde C^{-1}U^{1-\rho}\leq D(\nu)^{1-\rho}\leq\widetilde C U^{1-\rho}$. Therefore,
\[
\varepsilon\leq\sigma_0(x,\xi;\theta)\leq\frac\varepsilon2+\frac1{1+\widetilde C^{-1}U^{1-\rho}},\qquad
\varepsilon\leq1-\sigma_0(x,\xi;\theta)\leq\frac\varepsilon2+\widetilde C U^{1-\rho}.
\]
Thus $\widetilde C^{-1}\leq U\leq\widetilde C$. On any fixed bounded taste set, after increasing $\widetilde C$ if necessary,
\[
\frac{\exp\left(\frac{\xi_j}{1-\rho}\right)}{\widetilde C J}
\leq\sigma_j(\nu)\leq\frac{\widetilde C\exp\left(\frac{\xi_j}{1-\rho}\right)}{J},\qquad
\sigma_0(\nu)\geq\frac1{\widetilde C}.
\]
Integrating over $\|\nu\|_2\leq B$ gives \eqref{eq:rc_probability_lower_bound}.

Now let $x\in\mathcal D_J$ and $\min_jJ\sigma_j(x,\xi;\theta)\geq\varepsilon$. For each taste vector $\nu$, we choose the relative radius $h$ so that the random components of utility differ by at most one between product $j$ and every product in its neighborhood. Specifically, set $h=\frac1{1+\|\Sigma\nu\|_2\sup_{u,v\in\mathcal X}\|u-v\|_2}$. By Cauchy--Schwarz, the definition of $\mathcal D_J$ and compactness of $\Theta$,
\[
\frac1J\sum_{k\in\mathcal J_+}\mathbf1\!\left(|(x_k-x_j)^{\mathsf T}\Sigma\nu|\leq1\right)
\geq\frac{c_x}{\left(1+\|\Sigma\nu\|_2\sup_{u,v\in\mathcal X}\|u-v\|_2\right)^\alpha}
\geq\frac1{\widetilde C(1+\|\nu\|_2)^\alpha}.
\]
Choose $j$ minimizing $\xi_j$. For every $k$ satisfying $|(x_k-x_j)^{\mathsf T}\Sigma\nu|\leq1$, $\delta_k(\nu)-\delta_j(\nu)\geq-\widetilde C$, since $\xi_k\geq\xi_j$ and the mean utilities are bounded. Summing the contributions of these products to the denominator of the conditional choice probability gives $\sigma_j(\nu)\leq\sigma_{j|1}(\nu)\leq\frac{\widetilde C(1+\|\nu\|_2)^\alpha}{J}$. Since $\mathbb E(1+\|\nu\|_2)^\alpha<\infty$ and the constant in this bound is independent of $J$, we can choose a single cutoff $B$ for all $J$ such that $\widetilde C\int_{\|\nu\|_2>B}(1+\|\nu\|_2)^\alpha dF(\nu)\leq\frac\varepsilon2$. Thus tastes with $\|\nu\|_2>B$ contribute at most $\varepsilon/(2J)$ to the share of product $j$. Applying the bounded-taste upper bound on $\|\nu\|_2\leq B$ gives
\[
\frac\varepsilon J\leq\sigma_j(x,\xi;\theta)
\leq\frac\varepsilon{2J}+\frac{\widetilde C\exp\left(\frac{\xi_j}{1-\rho}\right)}J.
\]
Hence $\min_j\xi_j\geq-\widetilde C$.

For any inside $j$, the same product count now uses $\xi_k\geq-\widetilde C$ and gives
\[
\sigma_j(\nu)\leq\frac{\widetilde C\exp\left(\frac{\xi_j}{1-\rho}\right)(1+\|\nu\|_2)^\alpha}{J}.
\]
Integrating gives the upper share bound in \eqref{eq:rc_weighted_probability_bounds}. Combining it with \eqref{eq:rc_probability_lower_bound} gives the last inequality.
\end{proof}

\begin{lemma}\label{lem:bounded_taste_inverse}
Under Assumption~\ref{ass:compact_parameter_spaces}, consider case~\ref{case:rc_logconcave} with bounded $\nu$ or case~\ref{case:rc_latent}. For both RC logit and RC nested logit, at $\xi=\xi^{\mathrm{BLP}}(x,\theta,s)$ with $s\in\mathcal S_J^+$,
\[
\|\xi^{\mathrm{BLP}}(x,\theta,s)\|_\infty\leq\widetilde C,\qquad
\inf_\nu\sigma_0(\nu)\geq\frac1{\widetilde C},\qquad
\sup_\nu\max_{j\in\mathcal J_+}\sigma_j(\nu)\leq\frac{\widetilde C}{J}.
\]
For finite mixtures the infimum and supremum are over $m$.
\end{lemma}

\begin{proof}
Compactness and bounded $\nu$ give $|x_j^{\mathsf T}\beta+x_j^{\mathsf T}\Sigma\nu|\leq B<\infty$ uniformly; for finite mixtures, compactness gives $|x_j^{\mathsf T}\beta_m|\leq B$. Evaluate the probabilities at $\xi=\xi^{\mathrm{BLP}}(x,\theta,s)$. For every consumer type, $\xi_j-\xi_k\geq2B$ implies $\sigma_j(\nu)\geq\exp(\xi_j-\xi_k-2B)\sigma_k(\nu)$. Integrating and using $\frac{s_j}{s_k}\leq\frac{4C}{c}$ gives
\[
\max_j\xi_j-\min_j\xi_j\leq2B+\log\left(\frac{4C}{c}\right).
\]
Moreover,
\[
\exp(\min_j\xi_j-B)\leq\frac{\sigma_{\mathrm{buy}}(\nu)}{\sigma_0(\nu)}
\leq\exp(\max_j\xi_j+B).
\]
Since $s_0\geq\frac{c_0}{2}$ and $1-s_0\geq\frac c2$, these inequalities imply
\[
\min_j\xi_j\leq B+\log\left(\frac2{c_0}-1\right),\qquad
\max_j\xi_j\geq\log\left(\frac{c}{2-c}\right)-B.
\]
It follows from these inequalities and the bound on the spread of the shocks that $\|\xi\|_\infty\leq\widetilde C$. Therefore, $\sigma_0(\nu)\geq\frac1{\widetilde C}$, and $\sigma_{j|1}(\nu)\leq\frac{\widetilde C}{J}$.
\end{proof}

\begin{proposition}\label{prop:rc_verification}
Under Assumption~\ref{ass:compact_parameter_spaces}, RC logit and RC nested logit satisfy Assumptions~\ref{ass:market_shares}--\ref{ass:market_share_surjectivity} and \ref{ass:uniform_inverse_regularity:envelope}--\ref{ass:uniform_inverse_regularity:information} in cases~\ref{case:rc_logconcave}--\ref{case:rc_latent}, with $x\in\mathcal D_J$ in case~\ref{case:rc_lognormal}. Under Assumption~\ref{ass:finite_sample_tuning}, Assumption~\ref{ass:uniform_inverse_regularity:separation} also holds.
\end{proposition}

\begin{proof}
RC logit is the case $\rho=0$, or $\rho_m=0$ for every type in a finite mixture. We therefore prove the result for RC nested logit.

\textbf{Existence of the inverse.} The taste distributions have finite moments of every order and $1-\rho\geq1-\rho_{\max}>0$, so differentiation of the share formulas gives Assumption~\ref{ass:market_shares}. Equation~\eqref{eq:logit_individual_derivatives} gives Assumption~\ref{ass:connected_substitutes}. For fixed $J$ and $s\in\operatorname{int}(\Delta^J)$, consider
\[
\int\log(1+D(\nu)^{1-\rho})dF(\nu)-\sum_{j\in\mathcal J_+}s_j\xi_j.
\]
For finite mixtures, replace the integral by $-\sum_m\pi_m\log\sigma_0^{(m)}(x,\xi;\beta_m,\rho_m)$. Its gradient is the inside-share vector minus $s_+$, and its Hessian is positive definite by \eqref{eq:logit_individual_derivatives}. Since $\log(1+D(\nu)^{1-\rho})\geq\max(0,\max_j\delta_j(\nu))$, integrability of the utility indices gives the lower bound
\[
\max(0,\max_j\xi_j)-\sum_{j\in\mathcal J_+}s_j\xi_j-C_J
\geq\min_{j\in\mathcal J}s_j\,\|\xi\|_\infty-C_J,\qquad C_J<\infty.
\]
The function is coercive and strictly convex, so its unique minimizer gives the inverse and hence Assumption~\ref{ass:market_share_surjectivity}.

\textbf{Compact support and finite mixtures.} Lemma~\ref{lem:bounded_taste_inverse} gives the inverse bound and the condition in \Cref{lem:logit_information}.

\textbf{Gaussian and lognormal tastes.} Fix $\varepsilon\in(0,\frac12)$ and consider $\xi$ with $\varepsilon\leq\sigma_0(x,\xi;\theta)\leq1-\varepsilon$. The proof of Lemma~\ref{lem:rc_probability_moments} bounds $\frac1J\sum_j\exp\left(\frac{\xi_j}{1-\rho}\right)$ above and away from zero. For Gaussian tastes, the within-nest formula therefore gives
\[
\sigma_j(\nu)\leq\frac{\widetilde C\exp\left(\frac{\xi_j}{1-\rho}\right)}{J}\exp(\widetilde C(1+\|\nu\|_2)).
\]
Integration and \eqref{eq:rc_probability_lower_bound} give the bounds in \eqref{eq:rc_weighted_probability_bounds}. For lognormal tastes, Lemma~\ref{lem:rc_probability_moments} gives these bounds when $x\in\mathcal D_J$ and $\min_jJ\sigma_j\geq\varepsilon$, since all polynomial taste moments are finite. At $\xi=\xi^{\mathrm{BLP}}(x,\theta,s)$, $s_0\geq\frac{c_0}{2}$, $1-s_0\geq\frac c2$, and $Js_j\geq\frac c2$, so a fixed $\varepsilon$ satisfies all these restrictions. Together with $s_j\leq\frac{2C}{J}$, \eqref{eq:rc_weighted_probability_bounds} gives $\|\xi^{\mathrm{BLP}}(x,\theta,s)\|_\infty\leq\widetilde C$ and the condition in Lemma~\ref{lem:logit_information}.

The inverse bounds give \Cref{ass:uniform_inverse_regularity:envelope}. Lemmas~\ref{lem:logit_information} and \ref{lem:logit_local_derivatives} give \Cref{ass:uniform_inverse_regularity:information} in all three cases.

\textbf{Regularized separation.} In case~\ref{case:rc_logconcave}, $\log D(\nu)$ and $\log(1+D(\nu)^{1-\rho})$ are convex jointly in $(\xi,\nu)$. Hence
\[
\log\sigma_j(\nu)=\frac{\delta_j(\nu)}{1-\rho}-\rho\log D(\nu)-\log(1+D(\nu)^{1-\rho}),\qquad
\log\sigma_0(\nu)=-\log(1+D(\nu)^{1-\rho})
\]
are concave. Integration against the log-concave density preserves log-concavity by \citet{prekopa1973}. Lemma~\ref{lem:log_concavity_global_separation} and Assumption~\ref{ass:finite_sample_tuning} give Assumption~\ref{ass:uniform_inverse_regularity:separation}.

For cases~\ref{case:rc_lognormal}--\ref{case:rc_latent}, take any $\widetilde\xi\in\mathcal A_N(x,\theta,s)$ with $s\in\mathcal S_J^+$. Write $\sigma_j=\sigma_j(x,\widetilde\xi;\theta)$ and evaluate individual probabilities at $\widetilde\xi$. On a fixed bounded set of tastes with positive probability, $x_j^{\mathsf T}\beta+x_j^{\mathsf T}\Sigma\nu$ is uniformly bounded. In the finite mixture, $x_j^{\mathsf T}\beta_m$ is uniformly bounded for every type. Thus at $\xi=0$, each term in the within-nest denominator lies between $\frac1{\widetilde C J}$ and $\frac{\widetilde C}J$. Averaging over consumers gives $\sigma_0(x,0;\theta)\geq\frac1{\widetilde C}$ and $\sigma_j(x,0;\theta)\geq\frac1{\widetilde C J}$ for inside $j$. Comparing likelihood values gives
\[
\sum_{j\in\mathcal J}s_j\log\frac{s_j}{\sigma_j}+\frac{\lambda_{N,J}}2\|\widetilde\xi\|_2^2
\leq\sum_{j\in\mathcal J}s_j\log\frac{s_j}{\sigma_j(x,0;\theta)}\leq\widetilde C.
\]
Grouping the inside choices gives
\[
-s_0\log\sigma_0-(1-s_0)\log(1-\sigma_0)
\leq\sum_{j\in\mathcal J}s_j\log\frac{s_j}{\sigma_j}+\log2\leq\widetilde C.
\]
Since $s_0\geq\frac{c_0}{2}$ and $1-s_0\geq\frac c2$, there is a fixed $\varepsilon>0$ such that $\varepsilon\leq\sigma_0\leq1-\varepsilon$.

Let $\sigma_+=(\sigma_1,\ldots,\sigma_J)^{\mathsf T}$. The inside-share Jacobian is symmetric, with nonpositive off-diagonal entries and row sums $\int\sigma_j(\nu)\sigma_0(\nu)dF(\nu)>0$. Adding up the share derivatives gives the FOC
\begin{equation}\label{eq:rc_regularized_score_identity}
\partial_\xi L_s(x,\widetilde\xi;\theta)
=\partial_\xi\sigma_+(x,\widetilde\xi;\theta)
\left(\frac{s_j}{\sigma_j}-\frac{s_0}{\sigma_0}\right)_{j\in\mathcal J_+}
=\lambda_{N,J}\widetilde\xi.
\end{equation}

In case~\ref{case:rc_lognormal}, the outside-share bounds allow us to apply \eqref{eq:rc_probability_lower_bound} at $\widetilde\xi$. Write $A=\partial_\xi\sigma_+(x,\widetilde\xi;\theta)$ and $a_k=s_k/\sigma_k-s_0/\sigma_0$ for $k\in\mathcal J_+$. Choose $j$ maximizing $a_j$. If $a_j>0$, then $A_{jk}\leq0$ for $k\ne j$ and $a_k\leq a_j$ imply
\[
 \lambda_{N,J}\widetilde\xi_j=(Aa)_j
 \geq a_j\sum_{k\in\mathcal J_+} A_{jk}>0,
\]
where the last inequality uses the positive row sum. Thus $\widetilde\xi_j>0$. Equation~\eqref{eq:rc_probability_lower_bound} then gives $\sigma_j\geq\frac1{\widetilde C J}$, so $\frac{s_j}{\sigma_j}\leq\widetilde C$. If $a_j\leq0$, every inside ratio is bounded by $\frac{s_0}{\sigma_0}\leq\widetilde C$. Since $s_j\geq\frac c{2J}$, all fitted inside shares satisfy $\sigma_j\geq\frac1{\widetilde C J}$.

Lemma~\ref{lem:rc_probability_moments} now gives \eqref{eq:rc_weighted_probability_bounds} at $\widetilde\xi$, taking a smaller fixed $\varepsilon$ if needed. Its upper share bound gives $\widetilde\xi_j\geq-\widetilde C$. Its last inequality also gives
\begin{equation}\label{eq:rc_score_upper_bound}
\partial_{\xi_j}L_s(x,\widetilde\xi;\theta)
\leq\frac{s_j}{1-\rho}-\frac{s_0}{\sigma_0}\int\sigma_j(\nu)\sigma_0(\nu)dF(\nu)
\leq\frac{\widetilde C}J-\frac{\sigma_j}{\widetilde C}.
\end{equation}
If $\widetilde\xi_j\geq0$, the FOC bounds $\sigma_j$ above by $\frac{\widetilde C}J$. The lower share bound in \eqref{eq:rc_weighted_probability_bounds} then bounds $\widetilde\xi_j$ above. Hence $\|\widetilde\xi\|_\infty\leq\widetilde C$.

In case~\ref{case:rc_latent}, comparison with the BLP inverse gives $\|\widetilde\xi\|_2^2\leq\|\xi^{\mathrm{BLP}}(x,\theta,s)\|_2^2\leq\widetilde C J$ by Lemma~\ref{lem:bounded_taste_inverse}. Thus at least $J/2$ coordinates satisfy $|\widetilde\xi_k|\leq\sqrt{2\widetilde C}$. Each contributes at least $1/(\widetilde C J)$ to the within-nest denominator
\[
 D_m=\frac1J\sum_{k\in\mathcal J_+}
 \exp\left(\frac{x_k^{\mathsf T}\beta_m+\widetilde\xi_k}{1-\rho_m}\right).
\]
Hence $D_m$ is bounded away from zero uniformly over types. If $\widetilde\xi_j\leq0$, then $\sigma_{j|1}^{(m)}\leq\widetilde C\exp(\widetilde\xi_j)/J$. By \eqref{eq:logit_individual_derivatives}, for every $k\in\mathcal J$, including the outside option,
\[
 \partial_{\xi_j}\log\sigma_k^{(m)}
 \geq\mathbf1(k=j)-\frac{\widetilde C\exp(\widetilde\xi_j)}J.
\]
For each $k$, the aggregate log-share derivative is the average of these derivatives with weights $\pi_m\sigma_k^{(m)}/\sigma_k$. Multiplying by $s_k$ and summing over $k$ gives
\[
 0\geq\lambda_{N,J}\widetilde\xi_j
 =\partial_{\xi_j}L_s
 \geq\frac{c}{2J}-\frac{\widetilde C\exp(\widetilde\xi_j)}J.
\]
This bounds $\widetilde\xi_j$ below uniformly in $J$.

For the upper bound, since $\sum_m\pi_m\sigma_0^{(m)}=\sigma_0\geq1/\widetilde C$, some type satisfies $\pi_m\sigma_0^{(m)}\geq1/(\widetilde C M)$. With $M$ fixed as $J$ grows, this type's outside probability is bounded away from zero, so $D_m$ is bounded above. Its purchase probability is bounded away from zero by the lower bound on $D_m$. Hence for $\widetilde\xi_j\geq0$,
\[
 \sum_{\ell=1}^M\pi_\ell\sigma_j^{(\ell)}\sigma_0^{(\ell)}
 \geq\pi_m\sigma_0^{(m)}\sigma_{\mathrm{buy}}^{(m)}\sigma_{j|1}^{(m)}
 \geq\frac{\exp(\widetilde\xi_j)}{\widetilde C J}.
\]
The first inequality in \eqref{eq:rc_score_upper_bound}, with $\rho_{\max}$ in place of $\rho$, now gives $0\leq\lambda_{N,J}\widetilde\xi_j\leq\widetilde C/J-\exp(\widetilde\xi_j)/(\widetilde C J)$. Thus $\|\widetilde\xi\|_\infty\leq\widetilde C$. All type-specific outside shares are bounded below and inside shares are of order $1/J$.

In both cases, the inside-share Jacobian has row sums at least $\frac1{\widetilde C J}$. The row argument in Lemma~\ref{lem:logit_information} bounds its inverse by $\widetilde C J$, so \eqref{eq:rc_regularized_score_identity} gives
\[
\max_{j\in\mathcal J_+}\left|\frac{s_j}{\sigma_j}-\frac{s_0}{\sigma_0}\right|
\leq\widetilde C J\lambda_{N,J}\|\widetilde\xi\|_\infty.
\]
Since $\sum_{j\in\mathcal J}\sigma_j\frac{s_j}{\sigma_j}=1$, the same bound, with a larger constant, holds for $\max_{j\in\mathcal J}|\frac{s_j}{\sigma_j}-1|$. With $C_\star$ chosen to cover this bound, Assumption~\ref{ass:finite_sample_tuning} makes it at most $\frac12$. It follows that $2s_j/3\leq\sigma_j\leq2s_j$ for every $j\in\mathcal J$. Thus along the segment $q(u)=s+u(\sigma-s)$, $0\leq u\leq1$,
\[
 \frac{c}{3J}\leq q_j(u)\leq\frac{4C}{J}\quad(j\in\mathcal J_+),
 \qquad q_0(u)\geq\frac{c_0}{3}.
\]
The same inverse bounds apply with these wider fixed share bounds, so the inverse inside-share Jacobian has infinity norm at most $\widetilde C J$ throughout the segment. Since $|\sigma_j-s_j|=\sigma_j|s_j/\sigma_j-1|$, we have $\max_{j\in\mathcal J_+}|\sigma_j-s_j|\leq\widetilde C\lambda_{N,J}\|\widetilde\xi\|_\infty$. Integrating the derivative of the BLP inverse along $q(u)$ yields
\begin{equation}\label{eq:rc_regularized_global_bound}
\|\widetilde\xi-\xi^{\mathrm{BLP}}(x,\theta,s)\|_\infty
\leq\widetilde C J\lambda_{N,J}\|\widetilde\xi\|_\infty
\leq\widetilde C J\lambda_{N,J}.
\end{equation}

With the common $C_\star$ chosen also to dominate these recovery bounds, Assumption~\ref{ass:finite_sample_tuning} places every maximizer within distance $\frac{r_0}2$ of the BLP inverse, where Lemma~\ref{lem:local_regularized_inverse} gives uniqueness. For fixed $N,J$, $(x,s,\theta)$ ranges over a compact set, using $\mathcal D_J$ in case~\ref{case:rc_lognormal}, and $-L_s^{\mathrm R}$ is uniformly coercive. If the gap in Assumption~\ref{ass:uniform_inverse_regularity:separation} had infimum zero, take a convergent parameter sequence and maximizers subject to $\|\xi-\xi^{\mathrm{BLP}}(x,\theta,s)\|_\infty\geq r_0$. Coercivity bounds these maximizers, and continuity gives a limiting global maximizer at distance at least $r_0$ from the limiting inverse. This contradicts the bound $\frac{r_0}2$.
\end{proof}

\subsection{The Demand Inverse Jacobian}

\begin{lemma}\label{lem:logit_inverse_jacobian}
Under \Cref{ass:compact_parameter_spaces}, \Cref{ass:variance_estimation:jacobian} holds for simple logit and for RC logit and RC nested logit in cases~\ref{case:rc_logconcave}--\ref{case:rc_latent}, with $x\in\mathcal D_J$ in case~\ref{case:rc_lognormal}.
\end{lemma}

\begin{proof}
For simple logit, $\partial_\beta\xi_j^{\mathrm{BLP}}(x,\beta,s)=-x_j$ is bounded and independent of $s$.

For RC nested logit, including RC logit at $\rho=0$, fix $s\in\mathcal S_J^+$ and consider $\|\xi-\xi^{\mathrm{BLP}}(x,\theta,s)\|_\infty\leq r_0$. For the inside shares $\sigma_+=(\sigma_1,\ldots,\sigma_J)^{\mathsf T}$, write $A=\partial_\xi\sigma_+(x,\xi;\theta)$ and $P=\partial_\theta\sigma_+(x,\xi;\theta)$. Differentiating $\sigma(x,\xi^{\mathrm{BLP}}(x,\theta,s);\theta)=s$ at fixed $s$ gives
\[
 \partial_\theta\xi^{\mathrm{BLP}}(x,\theta,s)
 =-A^{-1}P\big|_{\xi=\xi^{\mathrm{BLP}}(x,\theta,s)}.
\]

The inverse bound in the proof of \Cref{prop:rc_verification} gives $\|\xi\|_\infty\leq\widetilde C$ throughout the ball. On a bounded set of tastes with positive probability, $\sigma_j(\nu)\geq\frac1{\widetilde C J}$ for every inside product and $\sigma_0(\nu)\geq\frac1{\widetilde C}$. Thus each row sum $\int\sigma_j(\nu)\sigma_0(\nu)dF(\nu)$ is at least $\frac1{\widetilde C J}$. The argument in \Cref{lem:logit_information} gives $\|A^{-1}\|_\infty\leq\widetilde C J$.

For $\|w\|_\infty\leq1$, differentiating \eqref{eq:logit_individual_derivatives} along $w$ and summing over $k$ gives
\[
 \sum_{k\in\mathcal J_+}|D_\xi\partial_{\xi_k}\sigma_j(\nu)[w]|\leq\widetilde C\sigma_j(\nu),\qquad j\in\mathcal J_+,
\]
since $|D_\xi\sigma_{k|1}[w]|\leq\widetilde C\sigma_{k|1}$ and $\sum_k\sigma_{k|1}=1$. Integrating and using \eqref{eq:logit_local_probability_comparison} gives $\|D_\xi A[w]\|_\infty\leq\frac{\widetilde C}{J}$.

For continuous tastes,
\[
 D(\nu)=\frac1J\sum_{k\in\mathcal J_+}\exp\left(\frac{x_k^{\mathsf T}\beta+x_k^{\mathsf T}\Sigma\nu+\xi_k}{1-\rho}\right).
\]
The utility adjustment $-(1-\rho)\log J$ makes $D(\nu)$ an average. Without this adjustment, the log purchase odds would include the additional term $(1-\rho)\log J$, whose derivative with respect to $\rho$ is $-\log J$ and hence unbounded as $J$ grows.

The exponents and their parameter derivatives, including those with respect to $\rho$, are bounded by $\widetilde C(1+\|\nu\|_2)$ in absolute value. Their derivatives along $w$ are bounded. Differentiating $\log D(\nu)$ averages the exponent derivatives with weights $\sigma_{k|1}(\nu)$. Since $|D_\xi\sigma_{k|1}[w]|\leq\widetilde C\sigma_{k|1}$, the parameter derivatives of $\log D(\nu)$ and their derivatives along $w$ are also bounded by $\widetilde C(1+\|\nu\|_2)$. Applying these bounds to $\log\sigma_{j|1}(\nu)$ and the log purchase odds $(1-\rho)\log D(\nu)$ gives
\[
 \|\partial_\theta\sigma_j(\nu)\|_2+\|D_\xi\partial_\theta\sigma_j(\nu)[w]\|_2
 \leq\widetilde C(1+\|\nu\|_2)\sigma_j(\nu),\qquad j\in\mathcal J_+.
\]
In case~\ref{case:rc_logconcave}, the range of the exponents gives $J\sigma_{j|1}(\nu)\leq\exp(\widetilde C(1+\|\nu\|_2))$. In case~\ref{case:rc_lognormal}, the product count in the proof of \Cref{lem:rc_probability_moments} gives $J\sigma_{j|1}(\nu)\leq\widetilde C(1+\|\nu\|_2)^\alpha$. Both bounds are integrable after multiplication by $1+\|\nu\|_2$. Since $\sigma_j(\nu)\leq\sigma_{j|1}(\nu)$ and the number of parameters is fixed, integration gives $\|P\|_\infty+\|D_\xi P[w]\|_\infty\leq\frac{\widetilde C}{J}$.

In case~\ref{case:rc_latent}, compactness gives the same bounds for each type, including derivatives with respect to $\rho_m$. For $m<M$, the derivative with respect to $\pi_m$ is $\sigma_j^{(m)}-\sigma_j^{(M)}$. Each probability and its derivative along $w$ are bounded by $\frac{\widetilde C}{J}$.

Hence $\|A^{-1}P\|_\infty\leq\widetilde C$ and
\[
 \|D_\xi(A^{-1}P)[w]\|_\infty
 \leq\|A^{-1}\|_\infty\left(\|D_\xi P[w]\|_\infty+\|D_\xi A[w]\|_\infty\|A^{-1}P\|_\infty\right)
 \leq\widetilde C.
\]
Integrating between the two BLP inverses gives the Lipschitz bound with $r=r_0$.
\end{proof}

\setlength{\bibsep}{0pt}
\setcitestyle{authoryear,round}
\singlespacing
\bibliographystyle{restud-local}
\bibliography{reference}